\documentclass[11pt]{article}

\usepackage[margin=1in]{geometry}
\usepackage{authblk}

\NewDocumentEnvironment{affiliation}{b}
  {\AddToHookNext{env/affiliation/after}{\affil{#1}}}{}
\usepackage{amsmath,amssymb,amsthm,mathtools}
\usepackage{xcolor}
\usepackage{enumitem}
\usepackage{booktabs,array,longtable}
\usepackage{tikz}
\usetikzlibrary{calc,arrows.meta,decorations.pathreplacing,decorations.markings,positioning,shapes.geometric}
\usepackage{tikz-cd}
\usepackage[hidelinks]{hyperref}
\usepackage[capitalise,nameinlink,noabbrev]{cleveref}

\setlist{nosep}

\newtheorem{theorem}{Theorem}
\newtheorem{proposition}{Proposition}[section]
\newtheorem{lemma}[proposition]{Lemma}
\newtheorem{corollary}[proposition]{Corollary}

\theoremstyle{definition}
\newtheorem{definition}[proposition]{Definition}
\newtheorem{example}[proposition]{Example}

\theoremstyle{remark}

\crefname{theorem}{Theorem}{Theorems}
\Crefname{theorem}{Theorem}{Theorems}
\crefname{fact}{Fact}{Facts}
\Crefname{fact}{Fact}{Facts}
\crefname{problem}{Problem}{Problems}
\Crefname{problem}{Problem}{Problems}
\crefname{conjecture}{Conjecture}{Conjectures}
\Crefname{conjecture}{Conjecture}{Conjectures}
\crefname{example}{Example}{Examples}
\Crefname{example}{Example}{Examples}

\newcommand{\C}{\mathbb{C}}

\newcommand{\Z}{\mathbb{Z}}
\newcommand{\F}{\mathbb{F}}
\newcommand{\cO}{\mathcal{O}}
\newcommand{\cB}{\mathcal{B}}
\newcommand{\cZ}{\mathcal{Z}}
\newcommand{\cH}{\mathcal{H}}
\newcommand{\cK}{\mathcal{K}}
\newcommand{\cR}{\mathcal{R}}

\newcommand{\cF}{\mathcal{F}}
\newcommand{\cA}{\mathcal{A}}
\newcommand{\cC}{\mathcal{C}}
\newcommand{\cD}{\mathcal{D}}

\newcommand{\cL}{\mathcal{L}}

\newcommand{\fA}{\mathfrak{A}}

\newcommand{\EW}{\mathrm{EW}}
\newcommand{\Ad}{\operatorname{Ad}}
\newcommand{\Irr}{\operatorname{Irr}}
\newcommand{\Rep}{\operatorname{Rep}}

\newcommand{\Tr}{\operatorname{Tr}}
\newcommand{\tr}{\operatorname{tr}}
\newcommand{\Hom}{\operatorname{Hom}}

\newcommand{\Aut}{\operatorname{Aut}}

\newcommand{\Ind}{\operatorname{Ind}}
\newcommand{\id}{\mathrm{id}}
\newcommand{\spn}{\operatorname{span}}
\newcommand{\supp}{\operatorname{supp}}

\newcommand{\alg}{\mathrm{alg}}

\newcommand{\gap}{\mathrm{gap}}
\newcommand{\bo}{\bar\otimes}

\newcommand{\ket}[1]{\lvert #1\rangle}
\newcommand{\bra}[1]{\langle #1\rvert}

\newcommand{\IIone}{\mathrm{II}_1}
\newcommand{\IIinf}{\mathrm{II}_\infty}

\hypersetup{pdftitle={Infinite Holographic Codes and Charge Reconstruction},pdfauthor={Daniel Murphy}}
\title{Infinite Holographic Codes and Charge Reconstruction}
\author{Daniel Murphy}
\begin{affiliation}
  Institute for Quantum Information and Matter (IQIM)\\
  California Institute of Technology
\end{affiliation}
\date{}
\begin{document}
\maketitle
\begin{abstract}
We study how bulk charge is encoded in boundary observable algebras in holographic quantum error-correcting codes, using established theory of symmetry sectors. A boundary observer who reconstructs a bulk region can measure its charge, but this measurement differs from measuring the total charge of the boundary region. We identify the algebraic relations that distinguish reconstructed bulk charge and explain how its representation dimensions appear in the associated sector structure. This description remains available for outer group actions, even when the center of the neutral boundary algebra no longer resolves regional charge. Neutral boundary operations balance charged contributions from the reconstructed bulk and the remaining boundary degrees of freedom, giving a relation analogous to Gauss’s law.
In Appendix~\ref{sec:gap}, we treat symmetries and charge reconstruction for unions of disjoint boundary regions.
\end{abstract}

\tableofcontents
\section{Introduction}\label{sec:intro}

Holography provides a setting in which questions about quantum gravity can be studied through a boundary quantum theory. In AdS/CFT \cite{Maldacena1998,GKP1998,Witten1998}, the relation between bulk and boundary observables has a particularly useful interpretation in terms of quantum error correction. Within a suitable semiclassical code subspace, a bulk observable can have representatives on different boundary regions. This redundancy allows bulk information to remain accessible even when part of the boundary is unavailable \cite{ADH2015,DHW2016,JLMS2016,Cotler2019}. Understanding reconstruction therefore involves identifying both the bulk observables accessible to a boundary observer and the algebraic structure of their boundary representatives.

For this discussion, we will label with $\mathcal{H}_b$ be the Hilbert space of bulk states in the code and $\mathcal{H}$ the boundary Hilbert space. An isometry
\[
V:\mathcal{H}_b\longrightarrow\mathcal{H}
\]
encodes the bulk states into the boundary. For a boundary region $A$, we will write $\mathcal{O}_A$ for its associated observable algebra. The bulk wedge associated to some boundary region A will be generally called $w=\operatorname{EW}(A)$, and  has Hilbert space $\mathcal{H}_w$ with associated the associated algebra $\mathcal{B}_w=B(\mathcal{H}_w)$. We consider an embedding
\[
\iota_A:\mathcal{B}_w\longrightarrow\mathcal{O}_A
\]
which preserves products and adjoints and assigns distinct boundary representatives to distinct wedge observables to be a reconstruction if it also satisfies
\[
\iota_A(x)V=Vx,\qquad V^*\iota_A(x)V=x,\qquad x\in\mathcal{B}_w.
\]
An observer with access to $A$ can consequently perform measurements of these bulk observables through their reconstructions in $\mathcal{O}_A$.

The reconstructed wedge algebra generally accounts for only part of the regional boundary algebra. The observables commuting with every reconstructed wedge observable form an algebra, we will denote as the residual algebra. \footnote{One would like to call this the RT algebra, as it contains the subsystems giving RT entropy contributions, however in general codes it also contains localized degrees of freedom which are pure after encoding}
\[
\mathcal{Z}_A=\iota_A(\mathcal{B}_w)'\cap\mathcal{O}_A.
\]
In the type I reconstruction setting considered in this paper, the boundary algebra associated to a region $A$ has a spatial tensor decomposition
\[
\mathcal{O}_A\cong\iota_A(\mathcal{B}_w)\,\bar\otimes\,\mathcal{Z}_A.
\]
The residual algebra describes the regional observables left after separating out the reconstructed wedge. This separation depends explicitly on the reconstruction map, the algebra of two different reconstructions will act identically when restricted to encoded states yet can be very different away from this.

Symmetry makes this distinction physically significant. The relation between bulk symmetries and boundary  symmetries \cite{HO2019a,HO2019b,DCCW2022} motivates asking how an observer identifies bulk charge sectors among the charged observables of a given boundary region. We will study this question in codes carrying an equivariant action of a finite group $G$. Let $v_g$ and $U_g$ be genuine unitary representations on the bulk and boundary Hilbert spaces, satisfying
\[
U_gV=Vv_g.
\]
This identity states that applying the symmetry before encoding gives the same state as applying it afterwards. The global boundary representation induces $\sigma_g=\operatorname{Ad}U_g$. When it preserves a region, its restriction gives the symmetry action on $\mathcal{O}_A$.

It is easy to see that the charge associated to an encoded state in a boundary region differs from the charge associated to its reconstructed wedge. The regional symmetry acts on both the wedge and the residual degrees of freedom, so that measuring the charge of a boundary symmetry the observer is really measuring the fused sector of the bulk charge with the charge of the residual degrees of freedom. An observer measuring total regional charge therefore asks a different question from one measuring the charge of the reconstructed bulk subsystem. Reconstruction gives access to the latter through the boundary representatives of its charge projections.

For a finite regional matrix algebra, choose a genuine regional representation $U_g^A$ implementing $\sigma_g|_{\mathcal{O}_A}$. Its neutral algebra is
\[
\mathcal{O}_A^G
=
\{o\in\mathcal{O}_A\mid U_g^A o(U_g^A)^*=o
\text{ for every }g\in G\}.
\]
This algebra decomposes into  a direct sum of subspaces labelled by the irreducible representations of $G$. The corresponding projections $P_\pi^A$ are central in $\mathcal{O}_A^G$.

Tensor network models provide a concrete setting in which to study these questions \cite{HaPPY2015,Swingle2012,Hayden2016,DMMW2017}. Finite codes make the reconstruction maps and charge measurements explicit. Infinite codes allow further algebraic structures, including regional and residual factors that are not type I. These structures change how symmetry and charge appear in the observable algebras.

Whether or not a symmetry is implemented by a unitary belonging to the algebra itself, tells us when the charge block decomposition of the finite setting fails. We say that an automorphism $\alpha$ of an algebra $M$ is inner when
\[
\alpha(x)=uxu^*,\qquad x\in M,
\]
for a unitary $u\in M$.  Otherwise, it is outer. An outer group action is one for which every non-identity group element acts by an outer automorphism. It turns out that every automorphism of a type I factor is inner. Consequently, any group action on a Type I factor will be inner, and our charge block decomposition survives. Factors which are not of Type I do admit outer automorphisms, although the algebraic type alone does not establish that a particular action is outer.

However, an outer automorphism is generally implemented by some unitary on the representing Hilbert space. To make this more explicit consider the case of $\mathcal{M} \subset B(\mathcal{H})$, non Type I, and some outer automorphism , $\alpha \in Aut(\mathcal{M})$. Generally, there exists some $U_\alpha \in B(\mathcal{H})$ such that $\alpha(x) = U_\alpha xU_\alpha^\dagger \  \ \  \forall x \in \mathcal{M} $ be implemented on a Hilbert space without being inner on the observable algebra. One example of this is a state $\varphi$ invariant under $\alpha$. The GNS construction of $\alpha$ generically is a unitary representation, with $U_\alpha \in B(\mathcal{H}_\varphi)$ implementing $\alpha$ on the representation of $\mathcal{M}$. $U_\alpha$ is not in $\mathcal{M}$ though if $\alpha$ is outer. \cite{TakesakiI}.

It turns out that for an outer group action of a finite group on a factor, the fixed-point algebra is itself a factor. Its center therefore cannot resolve charge into distinct summands. A theory of inclusions instead realizes a notion of charge in this setting. Replacing direct summands are endomorphisms, known as sectors.

Never the less, the projections measuring wedge charge remain bulk observables and retain boundary representatives even when the neutral regional algebra is a factor. A chosen reconstruction identifies the the wedge image and its relative commutant within that same regional algebra. We ask where the charge projections sit relative to these subalgebras, which inclusions reconstruction selects, and how their sector structure describes the bulk charges accessible to the boundary observer.

Throughout, we consider finite symmetry groups and bulk algebras are type I. The algebraic reconstruction results apply to regional algebras satisfying the hypotheses developed in the paper. Their application to an infinite tensor network requires compatible equivariant limits of the finite reconstructions, already for a single region and its complement. Several regions additionally require simultaneous full reconstruction choices, spatial split and additivity, and compatible ancillary embeddings. The network discussion in \cref{app:networks} formulates these conditions and describes how the product-cut construction can be used within such a realization. The network applications are conditional on those limits and configuration assumptions.

\Cref{sec:decoded} introduces the algebraic description of charge.
\Cref{sec:codes} develops reconstruction and its intrinsic support, and
\cref{sec:charge} identifies the charge measurements and sector inclusions
selected by a wedge. \Cref{sec:discussion} summarizes their physical interpretation.
\Cref{app:outer-networks} gives an outerness criterion for symmetries on cut links.
\Cref{app:constructions} gives examples and specifies the additional hypotheses
for a network realization. \Cref{sec:gap} treats the charge of a bulk region that
several boundary pieces can reconstruct jointly. \Cref{app:fixedpoints} collects
the sector and singlet calculations.

\section{The algebraic language of charge}\label{sec:decoded}

\subsection{Finite reconstruction and symmetries}

We begin with a finite holographic code, taking the HaPPY construction as a
model example \cite{HaPPY2015,Kribs2005,BKK2007}. The code is defined by an isometry
$V:\cH_{\mathrm{b}}\to\cH$ which encodes the bulk states in
the boundary Hilbert space. Suppose a boundary region $A$ can reconstruct the
bulk subsystem $w=\EW(A)$, its entanglement wedge. For a finite perfect-tensor code with complementary decoding and the
flat residual state displayed below, a unitary $W_A$ identifies the boundary
region's Hilbert space with a subsystem decomposition and puts a density operator encoded within the boundary region in the form
\begin{equation}
  W_A:\cH_w\otimes\cK_A\otimes\cH_{\gamma_A}\longrightarrow\cH_A,
  \qquad
  W_A^*D_A W_A
  =D_w\otimes\ket{\xi_A}\!\bra{\xi_A}
      \otimes\frac{1_{\gamma_A}}{D_\gamma}.
  \label{eq:finite_decoded_state}
\end{equation}
Here $D_A$ and $D_w$ are the density operators representing the
restrictions of an encoded state to the boundary region and the bulk wedge,
respectively. The first subsystem contains the logical information associated to the wedge,
the second consists of ancillas in some pure fixed pure state determined by the encoding, and the third contains one of a pair of subystems which jointly contain maximally entangled pairs crossing the tensor-network
Ryu--Takayanagi (RT) cut $\gamma_A$ \cite{RT2006}, with
$D_\gamma=\dim\cH_{\gamma_A}$. This is the flatness property of the decoded
code state. It follows from the finite perfect-tensor decoding argument
recalled in \cref{lem:decoding}; it is not an assertion about every quantum
error-correcting code.

The decomposition makes reconstruction especially concrete. Write
$\cB_w=B(\cH_w)$ for the algebra of bulk wedge observables and
$\cO_A=B(\cH_A)$ for the full algebra of the finite boundary region. The
unitary $W_A$ defines the reconstruction map
$\iota_A:\cB_w\to\cO_A$, given by
\[
  \iota_A(x)=W_A(x\otimes1\otimes1)W_A^*,\qquad x\in\cB_w.
\]
In decoded frame, the remaining boundary operators not in $\iota_a(B_w)$, are formed by the
relative commutant. These are the \emph{residual} boundary degrees of freedom, not encoding local bulk observables.
\[
  \cZ_A=\iota_A(\cB_w)'\cap\cO_A
       \cong B(\cK_A\otimes\cH_{\gamma_A}),
  \qquad
  \cO_A\cong\iota_A(\cB_w)\otimes\cZ_A.
\]
We will, lazily, call algebra describing these residual degrees of freedom the residual algebra throughout this paper.
It manifestly acts on the ancillary and cut factors, while the reconstructed wedge
algebra acts on the logical factor. Further, when the reconstructed algebra is a factor, its intersection with the residual algebra consists of scalars.

It is useful to describe reconstruction in the opposite direction as
well. Define the pullback $\alpha_A:\cO_A\to\cB_w$ by
\[
  \alpha_A(y)=V^*yV.
\]
For $y\in\cO_A$, the reconstruction and state factorization above
guarantee that $\alpha_A(y)$ depends only on the wedge and so belongs to
$\cB_w$. It has the same expectation value as $y$ in every encoded state,
although the
pullback need not preserve products of arbitrary boundary operators. The
reconstruction property is $\alpha_A\circ\iota_A=\id_{\cB_w}$. Consequently,
\[
  E_A \coloneqq  \iota_A\circ\alpha_A:\cO_A\longrightarrow\iota_A(\cB_w)
\]
is the conditional expectation onto the reconstructed wedge algebra.
This composition of pullback and reconstruction is the holographic map
of \cite[Theorem~2(a)]{Faulkner2020} in the finite decoded setting. Such a map is a unital positive projection
onto a subalgebra, fixes that subalgebra and is bimodular over it. The
expectations considered in this paper are normal \cite{Tomiyama1957,Takesaki1972}. In decoded coordinates $E_A$ takes a residual
expectation against the fixed state
$\omega_{\xi_A}\otimes\tr_{\gamma_A}$. Here $\omega_{\xi_A}$ is the
vector state of the fixed ancillary vector and $\tr_{\gamma_A}$ is the
normalized trace on the cut matrix algebra. \Cref{sec:codes} will use the corresponding
normal maps in the type I bulk representation of the infinite code.

We now introduce symmetry. Let $G$ be a finite group, and suppose the code
carries genuine unitary representations $U$ on the boundary Hilbert space
and $v$ on the bulk Hilbert space. Compatibility with the encoding means
\[
  U_gV=Vv_g,\qquad g\in G.
\]
We assume the symmetry is localizable on the finite tensor-product systems
under consideration. Thus, for a boundary bipartition $A,A^c$, we are given
regional representations such that
\[
  U_g=U_g^A\otimes U_g^{A^c},
\]
and, for the corresponding bulk wedge partition, we likewise have
$v_g=v_g^w\otimes v_g^{w^c}$.

\subsection{Which charge does a boundary region measure?}

We have described what it means for a boundary region to reconstruct a bulk
subsystem, and what it means for the code to possess a symmetry. We can now ask
how the charge of that bulk subsystem is represented on the boundary. There are
actually two natural measurements we could have in mind. On the one hand, the
region $A$ has its own symmetry representation $U_g^A$, whose charge can be
measured entirely within $A$. On the other hand, $A$ reconstructs the wedge
$w$, and so we can ask whether it can measure the charge of the bulk degrees of
freedom in $w$. These measurements need not agree.

Let us first make the second measurement precise. Because $G$ is finite, the
bulk wedge Hilbert space decomposes into irreducible representations,
\[
  \cH_w \cong \bigoplus_{\pi\in\Irr(G)} \cH_\pi\otimes V_\pi,
  \qquad
  v_g^w=\bigoplus_{\pi\in\Irr(G)}1_{\cH_\pi}\otimes\pi(g).
\]
Here $V_\pi$ carries the irreducible representation $\pi$ and $\cH_\pi$
counts how often it occurs. The projection $P_\pi^w$ onto the corresponding
summand is the observable which asks whether the wedge carries charge $\pi$.
Since $P_\pi^w$ belongs to $\cB_w$,
reconstruction provides a boundary representative $\iota_A(P_\pi^w)$ satisfying
\[
  V^*\iota_A(P_\pi^w)V=P_\pi^w.
\]
Thus the wedge charge can be measured on $A$ by precisely the same
reconstruction that allows us to measure any other wedge observable.

There is one condition we need to impose in order for this representative to be
a \emph{neutral} boundary observable. The mere compatibility $U_gV=Vv_g$
does not determine how the chosen reconstruction acts away from the code
subspace. We therefore choose a unitary decoding map $W_A$ that is
\emph{covariant}, meaning that the action
of $U_g^A$ acts covariantly with the reconstruction defined by $W_A$. In other words,  in the decoded frame the action of $U^A$ separates into the specified wedge
representation and an action on the remaining degrees of freedom according to
\begin{equation}
  W_A^*U_g^A W_A=v_g^w\otimes\delta_A(g),
  \qquad \delta_A(g)\in \mathcal U(\cK_A\otimes\cH_{\gamma_A}).
  \label{eq:finite_decoded_symmetry}
\end{equation}
Here $W_A:\cH_w\otimes\cK_A\otimes\cH_{\gamma_A}\to\cH_A$ is the
unitary decoding map already used above. The operator $\delta_A(g)$
represents the \emph{residual symmetry}. It describes how the symmetry acts
on the part of
$A$ which remains after the wedge has been decoded. Equivalently, in the
boundary algebra we can write
\[
  U_g^A=\iota_A(v_g^w)\,\delta_A(g),
  \qquad \delta_A(g)\in\cZ_A,
\]
where in the second formula we identify the residual operator with its
boundary representative under $W_A$. The two factors commute. Since $U^A$
and $v^w$ are genuine representations, the residual operators also form a
genuine representation of $G$.

Applying symmetry to a region alone can change the entangled pairs across
its cut. After undoing the reconstructed wedge action, $\delta_A(g)$ is
the remaining symmetry which acts, on the residual degrees of freedom. The charges associated to this group action can be interpreted t correspond to those charges localized on the RT surface. They will correspond to those isotypic charge projections for this residual
representation. It is distinguished below from charge of a specified cut
factor; \cref{lem:finitewall,lem:finitecutstats} give the exact formulas.

Using the factorization of $U_g^A$ above and the commutation of its
factors, the reconstructed algebra transforms according to
\[
  U_g^A\iota_A(x)(U_g^A)^*
    =\iota_A\bigl(v_g^w x(v_g^w)^*\bigr),
  \qquad x\in\cB_w.
\]
In particular, every $\iota_A(P_\pi^w)$ commutes with $U_g^A$ and belongs
to the neutral regional algebra $\cO_A^G$. This is essentially the covariance condition. We have therefore obtained a
neutral boundary projection corresponding to the \emph{bulk wedge charge} without making
any reference to the total charge of the boundary region.

Let us now consider that second notion of charge. Since the regional symmetry
is implemented by the finite-dimensional representation $U^A$, its isotypic
projections $P_\tau^A$ also belong to $\cO_A^G$. In fact, they are central in
this algebra. Indeed, if
$\cH_A=\bigoplus_\tau \cL_\tau\otimes V_\tau$, then
$\cO_A^G=\bigoplus_\tau B(\cL_\tau)\otimes1_{V_\tau}$, and the projections
onto its summands generate its centre. This is the familiar finite-dimensional
way of identifying charge by central observables. But by
\eqref{eq:finite_decoded_symmetry}, $P_\tau^A$ measures the charge of the
tensor-product representation $v^w\otimes\delta_A$, not the charge of $v^w$
alone. Put differently, the total regional charge is obtained by \emph{fusing}
the charge of the wedge with that of the residual degrees of freedom.

The residual degrees of freedom themselves have two sources in the decoded
picture. There are fixed pure ancillas in $\cK_A$, and there are halves of
maximally entangled pairs on the RT cut $\gamma_A$. If the covariant map $W_A$
respects this further division, then
\[
  \delta_A(g)=f_A(g)\otimes w_A(g),
  \qquad f_A(g)\ket{\xi_A}=\ket{\xi_A}.
\]
The charge of the full residual system and the charge of the cut are therefore
not literally the same operator. The ancillas are fixed in a symmetry-invariant
state, but $f_A(g)$ need not act trivially on their entire Hilbert space.
On the code's ancilla-reference support, the whole-residual and cut symmetry
representations have the same action; their charge projections consequently
agree there. Away from that support they can differ. Keeping these objects separate will matter when we compare finite regional charge measurements with the infinite-cut description.

We end on a final note. The reconstructed projections of a charge associated to a given region are not necessarily central in the neutral boundary sub-algebra associated to the region.  This distinction becomes sharper in the infinite-dimensional setting which
motivates the rest of the paper. The symmetry on a finite matrix algebra is
always inner, meaning implemented by a unitary in that algebra, and the  charge projections of the algebra provide a set of nontrivial
central observables whenever several irreducible representations occur. For
an infinite cut, however, the residual symmetry may act outerly. Under the
factor hypotheses used later, the neutral regional algebra is then a factor,
so its center no longer carries this charge decomposition. The wedge-charge
projections must still be reconstructable, since they are bulk observables in
$\cB_w$. The question is therefore not whether the charge survives, but
which \emph{relationship between subalgebras} of $\cO_A^G$ identifies the
reconstructed charge when the centre of the full neutral regional algebra
does not.

\begin{example}[Wedge and regional parity with two qubits]
In decoded coordinates, let the first qubit be the wedge and the second
the residual system. Let the generator of $G=\Z_2$ act by $Z\otimes Z$.
The wedge parity projections are $(1\pm Z\otimes1)/2$, and the regional
parity projections are $(1\pm Z\otimes Z)/2$. The neutral operator
$X\otimes X$ commutes with the regional parity projections and exchanges
the two wedge parity projections. Thus the regional parity projections
generate the centre of $\cO_A^G$, while the reconstructed wedge parity
projections are noncentral. The general fusion rule is given in
\cref{prop:finiteflux}.

\end{example}

\subsection{Charged states and sectors for an outer action}

Let us return to the observer who can measure only neutral observables.
In the two-qubit example this observer can measure both $Z\otimes Z$ and
$Z\otimes1$. Only the first of these lies in the centre of the neutral
algebra. Suppose now that a finite group $G$ acts on a factor $B$ by
automorphisms $\eta_g$, and that $\eta_g$ is outer for every $g\ne e$.
This means that no unitary in $B$ implements $\eta_g$ for such a $g$.
The algebra of neutral observables $N=B^G$ is then itself a factor.
What can it mean to speak of a charge when the centre of $N$ consists
only of scalars?

One way to answer this question is to start with a state and ask what
happens when we act on it with a charged operator. Consider a
representation of $B$ in which unitaries $U_g$ implement the action, and
take a unit vector $\Omega$ fixed by every $U_g$. For example, we can
average a normal state over the group and use its GNS representation
with its invariant cyclic vector. Suppose we have operators
$\psi_1,\ldots,\psi_{d_\pi}$ transforming as an irreducible
representation $\pi$ of dimension $d_\pi$. Then
\[
 U_g\psi_j\Omega
   =\eta_g(\psi_j)\Omega
   =\sum_i\psi_i\Omega\,\pi(g)_{ij}.
\]
If these vectors are orthonormal, their span carries one copy of
$\pi$. This gives a direct meaning to the charge of the multiplet.
It also tells us what a neutral measurement can resolve. For $x\in N$,
the matrix with entries $\langle\psi_i\Omega,x\psi_j\Omega\rangle$
commutes with $\pi(g)$ for every $g$. By Schur's lemma it is scalar.
Thus every normalized vector in this copy of $V_\pi$ gives the same
expectation values on $N$.

We would like an algebraic description of this charge that does not
depend on our choice of $\Omega$ or of a basis for the multiplet. For
this purpose we describe a sector by an endomorphism of the neutral
algebra, taken up to unitary equivalence \cite{DHR1971,Longo1989,ILP1998}.
The following fixed-point result supplies the multiplets we need.
When necessary we pass to $\widetilde B=B\bo B(\ell^2)$, with $G$
acting trivially on the extra factor. This allows even a finite
factor to be treated using isometries with orthogonal ranges summing to
the identity. The extra factor is used to represent the sector.

To state the result, write $B_\pi$ for the space of operators transforming
in copies of $\pi$ under $\eta$. It is the range of the linear projection
\[
  \mathsf P_\pi(x)=\frac{d_\pi}{|G|}\sum_{g\in G}
     \overline{\chi_\pi(g)}\,\eta_g(x), \qquad x\in B.
\]
Here $\mathsf P_\pi$ projects onto the linear space of operators transforming in the representation $\pi$.

\begin{proposition}[Outer fixed-point structure]\label{prop:fixedpointfacts}
Let a finite group $G$ act on a factor $B$, and assume $\eta_g$ is outer for every $g\ne e$. Then:
\begin{enumerate}[label=(\roman*)]
\item $B^G$ is a factor, $(B^G)'\cap B=\C1$, and the group average $E_G=|G|^{-1}\sum_g\eta_g$ is the unique normal conditional expectation onto $B^G$, of index $|G|$.
\item Every irreducible operator spectral subspace $B_\pi$ is nonzero.
After a common stabilization by $B(\ell^2)$ with trivial action when needed,
write $\widetilde B$ for the resulting factor, $\widetilde\eta$ for its
action, and $\widetilde N=\widetilde B^G$. For every $\pi\in\Irr(G)$
there are isometries $\psi_1,\ldots,\psi_{d_\pi}\in\widetilde B$ with
\[
 \psi_i^*\psi_j=\delta_{ij}1,\qquad
 \sum_i\psi_i\psi_i^*=1,\qquad
 \widetilde\eta_g(\psi_j)=\sum_i\psi_i\pi(g)_{ij}.
\]
Such a family is a charge-$\pi$ Cuntz multiplet. It defines
$\rho_\pi(x)=\sum_i\psi_i x\psi_i^*$ for $x\in\widetilde N$.
These endomorphisms have irreducible, pairwise inequivalent sectors of
statistical dimension $d(\rho_\pi)=d_\pi$ and obey the fusion rules
of $\Rep(G)$.
\end{enumerate}
\end{proposition}

For part~(ii), an outer group action of the finite group gives faithfulness
and the irreducibility in (i), hence a minimal action in the terminology of
\cite[pp.~48--49, discussion preceding Theorem~3.15]{ILP1998}.
That passage establishes the existence of the multiplets and their sector dimensions when the
fixed-point algebra is infinite, as the common stabilization ensures.
Products of charged multiplets carry tensor-product representations, giving
the stated fusion rules. The index statement in (i) is the standard
finite-group fixed-point formula \cite{Jones1983,Kosaki1986,ILP1998}.

Let us see how the endomorphism in part~(ii) describes the charged
multiplet. For $x\in\widetilde N$ the sum $\sum_i\psi_i x\psi_i^*$
is invariant because transforming both multiplets contracts the two group
matrices to the identity. The relations $\psi_i^*\psi_j=\delta_{ij}1$
make this map multiplicative, and the sum of the range projections makes
it unital. Multiplying its defining expression on the right by $\psi_j$
gives
\[
             \rho_\pi(x)\psi_j=\psi_j x .
\]
This is the intertwining relation. On a vector $\psi_j\Omega$ of the
kind just constructed, measuring $\rho_\pi(x)$ gives the same expectation
value as measuring $x$ in $\Omega$. The equation holds for every $x$ and
every component $j$, so one endomorphism describes how neutral
observables act through the whole multiplet.

Let us present some distinctions between the charged operators $\psi_j$ in
$\widetilde B$ and the neutral intertwiners of the endomorphisms contained in $\tilde{N}$.
Suppose $\phi_j$ is a second multiplet with the same transformation
law and the same isometry relations. Then
\[
 t=\sum_j\phi_j\psi_j^*\in\widetilde N,\qquad
 t\rho_\pi(x)=\rho_\pi^{\phi}(x)t,
 \qquad \rho_\pi^{\phi}(x)=\sum_j\phi_jx\phi_j^* .
\]
The group matrices cancel in $t$, and the isometry relations give
$t^*t=tt^*=1$. Thus changing the multiplet changes the endomorphism by
a neutral unitary equivalence. It is this equivalence class that we
call the sector. Products of multiplets describe combined charges,
which is why composition of these endomorphisms follows the tensor
product rules for the group representations.

\subsection{What does the index measure?}

There are now two inclusions in the discussion. The first is $B^G\subset B$.
Group averaging takes any operator in $B$ to its neutral part and fixes
every operator already in $B^G$. This conditional expectation has
index $|G|$. It sees the action of the whole group, and its value is the
same whichever charge we wish to study.

To single out one charge, take the image of the corresponding
endomorphism. This gives the inclusion
$\rho_\pi(\widetilde N)\subset\widetilde N$. Its index measures the size
of the ambient factor relative to this image. More precisely, for a
finite-index inclusion $N_0\subset M_0$ of factors we write $\Ind(E)$
for the Kosaki index of a specified faithful normal conditional
expectation $E:M_0\to N_0$. Minimizing this index over the expectations
gives the minimal index $[M_0:N_0]_0$ \cite{Kosaki1986,Hiai1988}.
For type $\IIone$ factors the index of the trace-preserving expectation
is the Jones index \cite{Jones1983,PimsnerPopa1986}.

The statistical dimension $d(\rho)$ assigns a size to a sector that is
compatible with combining charges. It is additive on direct sums, multiplicative
under composition, and equal to one for the identity sector. For the
finite-group sectors above it is the ordinary dimension of the
irreducible representation, $d(\rho_\pi)=\dim V_\pi$. Longo's
index--statistics relation gives a way to read that same number from
the two algebras \cite{Longo1989},
\[
       [\widetilde N:\rho_\pi(\widetilde N)]_0
          = d(\rho_\pi)^2 = d_\pi^2 .
\]
For example, an outer action of $S_3$ gives a fixed-point inclusion of
index six. The sector for the two-dimensional irreducible representation
gives an inclusion of index four. The trivial and sign representations
each give an automorphism, so both images are the whole neutral factor
and both indices are one. These are inequivalent sectors. The index
recovers the dimension of a charge, while its transformation law
supplies the label.

We can now state the question for the code more precisely. A bulk
charge measurement selects the $\pi$ block of the reconstructed wedge.
Within that block, which inclusion of neutral boundary observables
represents its sector? In \Cref{sec:charge} we identify the
inclusion selected by the reconstruction and give an isomorphism, after
common stabilization, from that inclusion to
$\rho_\pi(\widetilde N)\subset\widetilde N$ for the residual action.
This identifies the sector dimension associated with each reconstructed
wedge-charge projection.

\section{Holographic reconstruction, symmetry and intrinsic support}\label{sec:codes}

In the finite code of \Cref{sec:decoded}, regional reconstruction
identified a copy of the bulk wedge algebra inside the boundary region
and separated it from the residual observables. We now develop this description
in the operator algebraic setting used for the infinite code. The bulk
algebras will remain type I, while the residual algebras can include the
tracial factors associated with infinite cuts. Infinite-dimensional
operator-algebra reconstruction has been studied in \cite{KangKolchmeyer2018,Petz1986}; explicit tensor-network and infinite HaPPY
constructions appear in \cite{KangKolchmeyer2019,GesteauKang2020, CGJMS2025}.
Here we retain the type I bulk representation specified below and examine
the inclusions and charge measurements selected by its reconstruction.

There is an additional question to address before using these algebras to
study charge. Reconstruction specifies how a boundary operator acts on
encoded states, but it need not specify its action on the rest of the
boundary Hilbert space. We will explain this freedom and its effect on
covariance, then identify the intrinsic support on which reconstruction is
uniquely determined. This gives a canonical description for a single region.
We then ask when a symmetry of the regional observables can be implemented
by a unitary in the region that also preserves the code.

\subsection{Reconstruction of bulk operators and the residual algebra}\label{sec:codes:net}

We first specify the representation of the bulk system. Let the bulk sites
be countable, with finite dimensional Hilbert spaces $\cH_s$, and choose a
unit reference vector $\Omega_s$ at each site. Starting from their product,
we form vectors in which only finitely many sites differ from their reference
vectors. Completing the linear span of these vectors gives the incomplete
infinite tensor product
\[
 \cH_b=\bigotimes_s^{\Omega_s}\cH_s,
 \qquad \Omega_b=\bigotimes_s\Omega_s.
\]
This is von Neumann's infinite tensor product construction relative to the
reference sequence \cite{vonNeumann1939}. That sequence selects a
representation of the infinite system, . All bulk states below
are normal states in this chosen representation.

For a bulk region $a$, the reference sequence also defines the two regional
Hilbert spaces and the factorization
\[
 \cH_b=\cH_a\otimes\cH_{a^c},
 \qquad \cB_a=B(\cH_a)\otimes1.
\]
We suppress the identity on the complementary factor when no confusion can
arise. In particular, $\cB_a$ is a type I factor even when $a$ has infinitely
many sites. This is a feature of the specified bulk representation.

The encoding is an isometry $V\colon\cH_b\to\cH$ into a boundary Hilbert
space. A boundary region $A$ has a von Neumann algebra
$\cO_A\subset B(\cH)$ and an assigned bulk wedge $w=\EW(A)$. To say that
$A$ reconstructs $w$ means that we have a normal unital injective
homomorphism
\begin{equation}\label{eq:reconstruction}
 \iota_A\colon\cB_w\longrightarrow\cO_A,
 \qquad \iota_A(x)V=Vx.
\end{equation}
The intertwining identity describes the observable represented by
$\iota_A(x)$. On every encoded bulk vector, acting with this boundary
operator has exactly the same effect as first acting with $x$ in the bulk
and then encoding. We call $\iota_A$ a reconstruction choice because this
identity only fixes its action on $V\cH_b$.

Boundary locality means that the algebras of disjoint boundary regions
commute. Complementary recovery requires that $\EW(A^c)=w^c$ and that
there is also a reconstruction of $\cB_{w^c}$ in $\cO_{A^c}$. Thus each
side of the boundary partition reconstructs the corresponding side of the
bulk tensor decomposition. The regional observables commuting with the
chosen wedge algebra form its relative commutant
\[
 \cZ_A=\iota_A(\cB_w)'\cap\cO_A.
\]
This is the residual algebra.

We will also need to describe the encoding in the opposite direction, by
asking which bulk observable has the expectation values of a given boundary
observable on encoded states. For a normal bulk state $\rho$, the encoding
induces the boundary state $\omega_\rho(y)=\rho(V^*yV)$. If we view $y$
as the linear functional $\omega\mapsto\omega(y)$ on normal states,
composing it with the encoding of states gives the functional
$\rho\mapsto\rho(V^*yV)$. Thus the observable map
\[
 \alpha_A\colon\cO_A\longrightarrow B(\cH_b),
 \qquad \alpha_A(y)=V^*yV,
\]
is the Heisenberg pullback along the encoding
\cite{BKK2007}. As the dual of the
encoding of states, it satisfies
$\omega_\rho(y)=\rho(\alpha_A(y))$. The map $\alpha_A$ thus pulls regional boundary observables back to
the bulk; complementary recovery will place its image in the wedge algebra.

The type I property makes the relationship between these two algebras
particularly concrete. A normal representation of $B(\cH_w)$ acts as
$B(\cH_w)\otimes1$ on a Hilbert space $\cH_w\otimes\cL_A$ for a
multiplicity space $\cL_A$. An algebra containing that type I factor is
generated spatially by it and its relative commutant
\cite[Ch.~IV]{TakesakiI}. In these coordinates the residual algebra acts
on $\cL_A$, and
$\cO_A\cong\cB_w\bo\cZ_A$. This tensor decomposition follows from
the reconstructed type I factor. Complementary recovery will determine
how encoded states restrict to the second factor.

To see this, take $z\in\cZ_A$ and consider its pullback. This operator
commutes with the wedge because
\[
 xV^*zV=V^*\iota_A(x)zV
        =V^*z\iota_A(x)V=V^*zVx,
 \qquad x\in\cB_w.
\]
For $x'\in\cB_{w^c}$, reconstruction on $A^c$ and boundary locality
give the same calculation using $\iota_{A^c}(x')$. Thus $V^*zV$ also
commutes with $\cB_{w^c}$. Together $\cB_w$ and $\cB_{w^c}$ generate
$B(\cH_b)$, so $V^*zV$ must be scalar. Write
\[
 V^*zV=\chi_A(z)1.
\]
The pullback shows that $\chi_A$ is a normal state on $\cZ_A$. It need
not be faithful. We record the resulting regional structure in the form
used below.

\begin{lemma}[Regional tensor structure]\label[lemma]{prop:automatic}
Complementary type I reconstruction and boundary locality imply
\begin{equation}\label{eq:regionaltensor}
 \cO_A\cong\cB_w\bo\cZ_A,
 \qquad \alpha_A(\iota_A(x)z)=x\,\chi_A(z).
\end{equation}
In particular, $\alpha_A\colon\cO_A\to\cB_w$ is normal and
$\alpha_A(\cO_A)=\cB_w$.
\end{lemma}

\begin{proof}
The scalar pullback just established gives the displayed formula on products
of wedge and residual operators. Normality extends it to the spatial tensor
product. Its range is exactly $\cB_w$ because
$\alpha_A\iota_A=\id_{\cB_w}$.
\end{proof}

The lemma therefore determines the restriction of every encoded normal
state to the regional algebra as
\[
 \omega_\rho(\iota_A(x)z)=\rho(x)\chi_A(z),
 \qquad
 \omega_\rho|_{\cO_A}=\rho|_{\cB_w}\otimes\chi_A.
\]
The wedge state varies with the bulk input, while the residual state
remains fixed. The residual observables can still have a nontrivial
algebra and symmetry action. It is the relationship between this action
and the wedge symmetry that will describe neutral charge exchange.

Reconstruction also gives a conditional expectation onto the selected
wedge algebra,
\begin{equation}\label{eq:holographicexpectation}
 E_A=\iota_A\circ\alpha_A\colon\cO_A\longrightarrow\iota_A(\cB_w).
\end{equation}
Indeed $E_A$ fixes the reconstructed wedge and is bimodular over it. In
decoded coordinates the pullback is the normal slice
$\alpha_A=\id_{\cB_w}\bo\chi_A$, and the expectation is the same
slice followed by the inclusion of the wedge factor, so
\[
 E_A(x\otimes z)=\chi_A(z)x\otimes1.
\]
Thus the conditional expectation expresses both the recovery of wedge
observables and the fixed residual state. Under the standard complementary
recovery hypotheses of \cite[Theorem~2(a)]{Faulkner2020}, the composition
of pullback and reconstruction gives a faithful normal conditional
expectation. In the present setting the state $\chi_A$ need not be faithful, so neither need this
expectation be faithful. In particular, the expectation obtained from
physical reconstruction is not automatically one of the faithful
expectations used to define the Kosaki index of a subfactor. The index
calculations below will use separately specified faithful expectations.
For a single region one can instead assume the tensor structure and
state factorization directly, without assuming an entire boundary net.

\subsection{Nonuniqueness of reconstruction}\label{sec:codes:nonuniqueness}

The preceding construction began with a particular embedding $\iota_A$.
It is natural to ask how much of that embedding is fixed by the encoding.
If another reconstruction $\widetilde\iota_A$ satisfies the same
intertwining identity, then
\[
 \bigl(\iota_A(x)-\widetilde\iota_A(x)\bigr)V=0.
\]
The two boundary representatives agree on every code vector. Their
difference can nevertheless be a nonzero operator on the full boundary
Hilbert space, because the code need not explore all regional directions.

A finite example makes this freedom explicit. Let the regional Hilbert
space be $\cH_w\otimes\cK$, with both factors finite dimensional
and of dimension at least two, and encode by $V\psi=\psi\otimes\xi$ for a fixed unit vector
$\xi\in\cK$. Take $\cO_A=B(\cH_w\otimes\cK)$ and write
$q=\ket\xi\bra\xi$. The usual reconstruction is
\[
 \iota_A(x)=x\otimes1.
\]
The ancillary factor is always in the vector $\xi$ on the code. We may
therefore choose a different action on its orthogonal complement without
changing the encoded action. Choose a nonidentity automorphism $\gamma$
of $B(\cH_w)$ and define
\[
 \widetilde\iota_A(x)=x\otimes q+\gamma(x)\otimes(1-q).
\]
The two ancillary projections are orthogonal, so the two terms multiply
within their own blocks. Hence $\widetilde\iota_A$ is again a unital
injective homomorphism. On a code vector its second term vanishes and
\[
 \widetilde\iota_A(x)(\psi\otimes\xi)
       =x\psi\otimes\xi=\iota_A(x)(\psi\otimes\xi).
\]
On $\cH_w\otimes\xi^\perp$, however, the new reconstruction acts by
$\gamma(x)$ instead of $x$.

This changes more than a formula for one representative. If
$\gamma=\Ad u$, the unitary
$W=1\otimes q+u\otimes(1-q)$ fixes every code vector and satisfies
$\widetilde\iota_A=\Ad W\circ\iota_A$. The new residual algebra is
\[
 \widetilde\cZ_A=W\bigl(1\otimes B(\cK)\bigr)W^*.
\]
For nontrivial $\gamma$ the full reconstructed subalgebra and its residual
commutant differ from the original ones, although all encoded wedge
operations are unchanged. In particular, the freedom is not restricted to
changing ancillary observables. It can change the extension of a logical
operator away from the code.
This is consistent with exact quantum error correction
\cite{KnillLaflamme1997,Kribs2005}. The logical
action is fixed, while its extension to unused regional directions is
not. What remains to be determined is whether there is an intrinsic part
of the regional algebra on which this ambiguity disappears. Before
constructing it, we examine why the same ambiguity matters for symmetry.

\subsection{Symmetry and covariance of reconstruction}\label{sec:outer:axioms}

\Cref{sec:decoded} used a covariant finite reconstruction to separate the wedge symmetry
from the residual representation. In the present setting we must
distinguish covariance of that reconstruction from symmetry of the encoding
itself. Let $G$ be a finite group, and specify genuine unitary
representations $U$ on $\cH$ and $v$ on $\cH_b$ satisfying
\[
 U_gV=Vv_g.
\]
Encoding therefore commutes with the symmetry operation.
The boundary automorphism $\sigma_g=\Ad U_g$ is assumed to
preserve the boundary algebras under consideration. For each bulk region
used below, we also specify a genuine tensor factorization
$v_g=v_g^a\otimes v_g^{a^c}$.

A particular reconstruction is covariant when its boundary representatives
transform exactly as the bulk operators they represent. This requires
\begin{equation}\label{eq:covariantchoice}
 \sigma_g\bigl(\iota_A(x)\bigr)
       =\iota_A(v_g^w x v_g^{w*}).
\end{equation}
Unlike encoding covariance, this is an identity of operators on the whole
boundary Hilbert space. It therefore constrains the extension away from
the code as well.

To understand the distinction, start with any reconstruction and use the
symmetry to define
\[
 \iota_A^{(g)}(x)
   =\sigma_g\bigl(\iota_A(v_g^{w*}xv_g^w)\bigr).
\]
This normal unital embedding into the same regional algebra still
reconstructs $x$. Indeed, for any $\psi\in\cH_b$,
\[
 \begin{aligned}
 \iota_A^{(g)}(x)V\psi
   &=U_g\iota_A(v_g^{w*}xv_g^w)Vv_g^*\psi\\
   &=Vv_g(v_g^{w*}xv_g^w)v_g^*\psi
     =Vx\psi.
 \end{aligned}
\]
In the last equality the complementary bulk factor commutes with $x$.
Thus symmetry preserves the reconstruction problem. It need not preserve
the particular reconstruction chosen to solve it. Covariance of that
choice means precisely that $\iota_A^{(g)}=\iota_A$ for every $g$.

The nonuniqueness discussed above explains why encoding covariance alone
cannot force this equality. The two maps already agree on the code, but
they may differ elsewhere. Averaging them over the group does not
generally resolve the issue, since an average of homomorphisms need not
preserve products. Existence of a covariant full reconstruction remains
an assumption when such a reconstruction is used. Equivariant finite
decoding supplies it locally. An infinite network application also needs
the compatible equivariant limiting system described in \cref{def:decodedlimit}.

Once a full covariant reconstruction has been chosen, covariance preserves the wedge
subalgebra, so it preserves its relative commutant as well. We may then
restrict the regional symmetry action to this invariant algebra. Define
\[
 \theta_g^A:=\sigma_g|_{\cZ_A}\colon\cZ_A\longrightarrow\cZ_A.
\]
Each $\theta_g^A$ is an automorphism of the residual algebra, and these
automorphisms form an action of $G$. We call this induced action the
residual symmetry. It describes the symmetry on the observables that
remain after the wedge algebra has been identified by reconstruction.

\begin{proposition}[Residual symmetry]\label{prop:decomp}
For a covariant reconstruction, the regional symmetry action splits as
\begin{equation}\label{eq:diagonalaction}
 \sigma_g|_{\cO_A}=\Ad(v_g^w)\bo\theta_g^A,
 \qquad \chi_A\circ\theta_g^A=\chi_A.
\end{equation}
\end{proposition}

\begin{proof}
The restrictions to the wedge and residual factors determine the action
on their spatial tensor product. To check invariance of the residual
state, apply the pullback to a transformed residual observable:
\[
 \chi_A(\theta_g^A(z))1
    =V^*U_gzU_g^*V
    =v_g\bigl(V^*zV\bigr)v_g^*
    =\chi_A(z)1.
\]
\end{proof}

The residual symmetry therefore preserves the fixed state induced by the
encoding, independently of the bulk input.
In the finite reconstruction of \Cref{sec:decoded}, this action is implemented by the
residual representation $\delta_A(g)$. Here $\theta_g^A$ denotes the
automorphism itself. In an infinite system it can be outer, meaning that
no unitary in $\cZ_A$ implements it. Encoding covariance and the tensor
decomposition do not establish outerness. The product-cut outerness criterion in \cref{prop:infinitewall} addresses this separate question.

\subsection{Canonical support and automatic supported covariance}\label{sec:codes:support}

We can now return to the ambiguity in reconstruction. Two boundary
representatives may agree on the code and disagree elsewhere, but commutation
already forces them to agree on more vectors than those in the code
itself. If $a'\in\cO_A'$ commutes with every regional observable, then
\[
 \iota_A(x)a'V\psi=a'Vx\psi.
\]
The action on every vector obtained by applying the commutant to a code
vector is therefore determined by the encoded action. This observation
suggests the subspace on which to compare reconstruction choices.

Define the intrinsic support projection by
\begin{equation}\label{eq:canonicalsupport}
 p_A=[\overline{\cO_A'V\cH_b}].
\end{equation}
The brackets mean the orthogonal projection onto the closed linear span
of all vectors $a'V\psi$, with $a'\in\cO_A'$ and
$\psi\in\cH_b$. The commutant appears because regional operators
commute with its action, so knowing a regional operator on the code
determines it on this entire span. This span reduces $\cO_A'$, since
it is invariant under that algebra and its adjoints. Its projection
therefore belongs to $(\cO_A')'=\cO_A$.

The projection $p_A$ is the smallest projection in $\cO_A$ whose range
contains the code. It contains the code because $1\in\cO_A'$, and hence
$p_AV=V$. Conversely, if a projection $e\in\cO_A$ satisfies $eV=V$,
then $ea'V=a'eV=a'V$. Its range contains every generating vector of
the support subspace, so $p_A\le e$. The support is thus determined by
the regional algebra and the encoding, without choosing a reconstruction.

Its usefulness follows from the same commutation argument. If
$k\in\cO_A$ annihilates the code, then
\[
 kV=0
 \quad\Longrightarrow\quad
 ka'V=a'kV=0\quad(a'\in\cO_A')
 \quad\Longrightarrow\quad kp_A=0.
\]
Apply this to the difference of two reconstruction representatives. It
gives
\[
 \iota_A(x)p_A=\widetilde\iota_A(x)p_A.
\]
Thus every reconstruction has the same action on the intrinsic support.
Moreover, the support subspace is invariant under $\iota_A(x)$ and its
adjoint, by the intertwining identity above. Consequently $p_A$ commutes
with every reconstructed wedge operator.

We can therefore define the supported reconstruction as the map
\[
 \iota_A^{\mathrm s}\colon\cB_w\longrightarrow p_A\cO_Ap_A,
 \qquad \iota_A^{\mathrm s}(x)=\iota_A(x)p_A.
\]
Its value also equals $p_A\iota_A(x)p_A$, so this operation is compression
to the support corner. The commutation just proved ensures that it preserves
products and adjoints. This is distinct from the pullback
$\alpha_A(y)=V^*yV$. The pullback gives a bulk observable and evaluates
the residual algebra in the state $\chi_A$, whereas the map
$y\mapsto p_Ayp_A$ produces an operator in the supported boundary algebra
$p_A\cO_Ap_A$. The latter retains the residual observables that act on the
intrinsic support rather than evaluating them in a state.
The relative commutant of the supported wedge image inside
$p_A\cO_Ap_A$ will be called the supported residual algebra.
When complementary recovery determines the residual state $\chi_A$, write
$q_A=\supp\chi_A$ for its support in $\cZ_A$. These definitions allow
us to state the intrinsic properties of the supported reconstruction.

\begin{proposition}[Canonical supported reconstruction]\label{prop:canonicalsupport}
Assume normal type I reconstruction as in \cref{eq:reconstruction}, without
requiring the full reconstruction choice to be covariant. The intrinsic
support $p_A$ is the least projection in $\cO_A$ satisfying $p_AV=V$.
The supported reconstruction $\iota_A^{\mathrm s}$ is independent of
the reconstruction choice. It is a normal injective
homomorphism with unit $p_A$. If $U_gV=Vv_g$ and the boundary region
and bulk wedge algebras are invariant, then $\sigma_g(p_A)=p_A$ and
\[
 \sigma_g\bigl(\iota_A^{\mathrm s}(x)\bigr)
      =\iota_A^{\mathrm s}(v_g^w x v_g^{w*}).
\]
Under \cref{prop:automatic}, $p_A=1_w\otimes q_A$ and
\begin{equation}\label{eq:canonicalresidual}
 (\iota_A^{\mathrm s}(\cB_w))'\cap p_A\cO_Ap_A
        =q_A\cZ_Aq_A,
\end{equation}
using the regional tensor identification. The supported residual algebra
is therefore intrinsic and symmetry invariant.
\end{proposition}

\begin{proof}
The support and choice independence assertions were proved above.
Commutation with $p_A$ gives multiplicativity, and normality follows
from normality of the original embedding. The unit is
$\iota_A^{\mathrm s}(1)=p_A$. Injectivity follows from
$\iota_A^{\mathrm s}(x)V=Vx$, since $V$ is an isometry.

To establish covariance, first observe that $U_g$ carries the support
subspace onto itself, since
\[
 U_ga'V\psi=(U_ga'U_g^*)Vv_g\psi.
\]
The conjugated operator is again in $\cO_A'$ because the regional
algebra is invariant. Applying the same argument to $g^{-1}$ proves
equality of the subspaces, so $\sigma_g(p_A)=p_A$. Next, encoding
covariance implies that
\[
 k_g(x):=\sigma_g(\iota_A(x))
                    -\iota_A(v_g^w x v_g^{w*})
\]
annihilates the code. Both terms belong to $\cO_A$, so the support
property gives $k_g(x)p_A=0$. Using invariance of $p_A$, we obtain
\[
 \boxed{\displaystyle
 \sigma_g\bigl(\iota_A^{\mathrm s}(x)\bigr)
       =\iota_A^{\mathrm s}(v_g^w x v_g^{w*}).}
\]
This is the desired covariance identity on the supported corner.
Notice that no covariant reconstruction on the full regional algebra was
chosen in this argument. Symmetry carries any reconstruction to another
one, and their agreement on the intrinsic support is already sufficient.

It remains to identify the support in the regional tensor decomposition.
Since $p_A$ belongs to $\cO_A$ and commutes with the wedge factor, it has
the form $1_w\otimes r$ for a residual projection $r$. For a residual
projection $e$, the residual pullback formula implies
\[
 (1_w\otimes e)V=V
 \quad\Longleftrightarrow\quad \chi_A(e)=1.
\]
Here the reverse implication follows because a projection with
$V^*(1_w\otimes e)V=1$ has $(1-1_w\otimes e)V=0$. The least such
residual projection is the support of the normal state $\chi_A$. Thus
$r=q_A=\supp\chi_A$, and taking the relative commutant of the wedge
inside the corner proves \cref{eq:canonicalresidual}.
\end{proof}

The supported residual algebra in \cref{eq:canonicalresidual} is invariant
under $\sigma_g$ even without a covariant full choice. Denote the restricted
action by $\theta_g^{A,\mathrm s}$. In covariant full coordinates it is
$\theta_g^A|_{q_A\cZ_Aq_A}$. This notation applies to a general region;
flatness will identify the corner with the tracial RT factor.

We can see the support construction at work in the finite example of
\cref{sec:codes:nonuniqueness}. There the code vectors have the form
$\psi\otimes\xi$ and $\cO_A=B(\cH_w\otimes\cK)$, so its commutant
consists of scalars. The intrinsic support is therefore
$p_A=1_w\otimes q$, where $q=\ket\xi\bra\xi$. For the two
reconstructions considered there,
\[
 \iota_A(x)p_A
 =\widetilde\iota_A(x)p_A
 =x\otimes q.
\]
Their actions differ on $\cH_w\otimes\xi^\perp$, but that difference
has been removed without selecting one of the two reconstructions as
preferred. The same mechanism applies to a residual algebra with a
nontrivial supported part, where compression need not eliminate the
residual observables altogether.

The conclusion separates three issues that otherwise look similar.
Encoding covariance makes the symmetry carry reconstructions to
reconstructions. Covariance of a chosen full reconstruction asks that
this choice itself be preserved, including its action away from the
support. Supported covariance is automatic, even if no covariant full
reconstruction has been selected, because all these choices coincide on
the intrinsic support. Outerness of the residual action
requires a separate condition on that action. If $\chi_A$ is faithful,
then $p_A=1$, so the full reconstruction is unique and automatically
covariant under the stated symmetry hypotheses.

\subsection{Flat codes, RT support and ancillary algebras}\label{sec:codes:cut}

The support projection has a direct interpretation in the decoded
tensor network picture. In \Cref{sec:decoded} the residual state consisted of a
pure ancillary reference and a normalized tracial state on the cut.
The corresponding property in the present setting is flatness.

\begin{definition}[Flat regional structure]\label[definition]{def:flat}
A region is flat if its residual algebra and state admit a decomposition
\begin{equation}\label{eq:flatstructure}
 \cZ_A\cong\cF_A\bo\cR_A,
 \qquad \cF_A=B(\cK_A),
 \qquad \chi_A=\omega_{\xi_A}\otimes\tau_A,
\end{equation}
where $\xi_A$ is a unit vector and $\tau_A$ is the faithful normalized
trace of a type $\IIone$ cut factor $\cR_A$. For a finite decoded code,
$\cR_A$ is instead a full matrix algebra with its normalized trace.
\end{definition}

The factor $\cF_A$ is associated with ancillary observables, whose
encoded state is always $\omega_{\xi_A}$. The cut factor describes the
regional halves of entangled links across the RT surface. Finitely many
maximally entangled links give a matrix algebra in its normalized
tracial state. An infinite tracial product can instead give a type
$\IIone$ factor. Flatness concerns this residual state
\cite{Harlow2017,AkersRath2019}. The bulk wedge
state remains free to vary and need not be tracial or symmetry invariant.

The general support formula now becomes explicit. The vector state on
$B(\cK_A)$ has support $\ket{\xi_A}\bra{\xi_A}$, and faithfulness
of $\tau_A$ gives full support on the cut factor. Therefore
\[
 q_A=\supp\chi_A=\ket{\xi_A}\bra{\xi_A}\otimes1_{\cR_A}.
\]
This projection has residual expectation one. Within its corner the
residual state is the faithful trace on $\cR_A$, so no smaller
projection can have expectation one. The minimality characterization
of $p_A$ consequently gives
\[
 \boxed{\displaystyle
 p_A=1_w\otimes\ket{\xi_A}\bra{\xi_A}\otimes1_{\cR_A}.}
\]
All wedge directions remain in the support, as do all directions of the
tracial cut factor. Only the ancillary directions orthogonal to the
reference vector are removed.

For a flat region, the supported residual algebra is the intrinsic RT
corner. Denote it by
\[
 \cR_A^{\mathrm s}:=q_A\cZ_Aq_A.
\]

\begin{lemma}[Intrinsic supported RT algebra]\label[lemma]{lem:RTintrinsic}
For a flat region,
\[
 \cR_A^{\mathrm s}=q_A\cZ_Aq_A\cong p_A\cZ_Ap_A\cong\cR_A,
 \qquad
 p_A\cO_Ap_A\cong B(\cH_w)\bo\cR_A,
 \qquad p_AV=V.
\]
The residual state on $\cR_A^{\mathrm s}$ is its normalized trace.
Every $\chi_A$ preserving automorphism fixes $q_A$ and restricts to
this corner.
\end{lemma}

\begin{proof}
The residual corner is
$\C\ket{\xi_A}\bra{\xi_A}\bo\cR_A$, which proves the algebra and
state assertions. An automorphism preserving a normal state preserves
its support, so it acts on this corner. The identity $p_AV=V$ follows
from the intrinsic support construction, or directly from
$V^*p_AV=1$.
\end{proof}

In particular, the residual symmetry of a covariant full reconstruction
restricts to $\cR_A^{\mathrm s}$. Write
$\theta_g^{A,\mathrm s}:=\theta_g^A|_{\cR_A^{\mathrm s}}$ for the
induced automorphism of this corner. We call the resulting action the
supported residual symmetry.

The supported RT algebra is intrinsic, but a chosen unital tensor
subfactor $1_{\cF_A}\otimes\cR_A\subset\cZ_A$ need not be. To see
the distinction, let $q=\ket{\xi_A}\bra{\xi_A}$ and let $r$ be a
noncentral unitary in $\cR_A$. The controlled unitary
\[
 W=q\otimes1+(1-q)\otimes r
\]
acts identically on the support of $\chi_A$ and preserves that state.
Yet it sends $1\otimes z$ to
$q\otimes z+(1-q)\otimes rzr^*$, which need not belong to the
original unital copy of $\cR_A$. Hence the intrinsic corner does not
provide an invariant splitting of the full residual algebra into its
ancillary and cut factors. A splitting must therefore be chosen when needed. An infinite network supplies such a splitting when its finite decoded
embeddings respect the ancillary and cut factors in the limit.

Finally, when $\cH_w\otimes\cK_A$ is infinite dimensional, a flat
region has
$\cO_A\cong B(\cH_w\otimes\cK_A)\bo\cR_A$ of type $\IIinf$.
The trace convention used for code entropies is
$\Tr_{\cH_w\otimes\cK_A}\otimes\tau_A$, with $\tau_A(1)=1$.
Keeping the full ancillary algebra specifies this semifinite trace as
well as the smaller supported corner.

\subsection{Localizing the symmetry on a boundary region}\label{sec:outer:localization}

Suppose we wish to act by the symmetry on the wedge $w$. Its bulk
unitary $v_g^w$ belongs to $B(\cH_w)$, so reconstruction immediately
supplies a regional unitary $b_A(g)=\iota_A(v_g^w)$. It satisfies
\[
 b_A(g)V=V(v_g^w\otimes 1_{w^c}).
\]
In particular $b_A(g)$ preserves the code. Given a covariant full
reconstruction, conjugation by $b_A(g)$ agrees with $\sigma_g$ on the
wedge image. On $\cZ_A$, however, $b_A(g)$ acts trivially, while
$\sigma_g$ acts by $\theta_g^A$. Can we implement the symmetry on
\emph{every} regional observable and still preserve the code?

Fix $g\in G$. By a code-preserving regional implementation we mean a
unitary $a\in\cO_A$ satisfying both
\[
 aya^*=\sigma_g(y)\quad(y\in\cO_A),\qquad [a,VV^*]=0 .
\]
The commutation with $VV^*$ says that both $a$ and $a^*$ preserve the
code subspace. An implementation for a single group element is all we
require in what follows.

\begin{proposition}[Criterion for code-preserving localization]\label{prop:localcriterion}
Assume regional tensor recovery, a covariant full reconstruction and a
residual factor $\cZ_A$. A code-preserving regional implementation of
$\sigma_g$ exists if and only if $\theta_g^A$ acts identically on the
supported residual algebra $q_A\cZ_Aq_A$.
\end{proposition}

\begin{proof}
Suppose first that $a$ implements $\sigma_g$. Since $b_A(g)$ already
implements it on the wedge image, $u=b_A(g)^*a$ belongs to $\cZ_A$.
If $a$ preserves the code, then so does $u$. Its restriction to the
code is unitary, and its pullback is the scalar $V^*uV=\chi_A(u)1$ by
\cref{prop:automatic}. Thus $uV=\lambda V$ for a phase $\lambda$. As
in the proof of \cref{prop:canonicalsupport}, this forces
$up_A=\lambda p_A$. Conjugation by $u$ is therefore the identity on
the supported residual algebra. On that algebra it also agrees with
$\theta_g^A$.

Conversely, write $q=q_A$ and $\theta=\theta_g^A$. Suppose $\theta$
fixes $q\cZ_Aq$ pointwise. The projection $q$ is nonzero and has central
support one in the factor $\cZ_A$. By comparison of projections in a
factor, choose partial isometries $s_j\in\cZ_A$, starting with $s_0=q$,
with $s_j^*s_j\le q$ and mutually orthogonal range projections summing
to $1$. Then
\[
 u=\sum_j\theta(s_j)s_j^*
\]
is a unitary (the sum converges strongly) and $uq=q$. Indeed, $\theta$
fixes each initial projection $s_j^*s_j$, so the summands match the
two partitions of $1$ by the range projections and their images.
For $z\in\cZ_A$, each $s_j^*zs_k$ belongs to the fixed corner.
Expanding $uzu^*$ using these matrix entries gives $\theta(z)$.
Hence $b_A(g)u$ implements $\sigma_g$ on both regional factors.
Since $u$ fixes $q$ pointwise on its range and $p_A=1_w\otimes q$,
it fixes every code vector. Thus $b_A(g)u$ preserves the code.
\end{proof}

There is also a consequence for a partition of the entire boundary.
It explains when a global symmetry of the code can be ruled out as a
product of code-preserving operations on the individual pieces.

\begin{proposition}[Obstruction to simultaneous localization]\label{prop:kinematic}
Let the boundary be partitioned into finitely many pieces $R_i$ whose
commuting algebras generate $B(\cH)$. Suppose each piece has regional
tensor recovery as in \cref{prop:automatic}, with disjoint wedge factors
$\cB_{w_i}$ and a remaining bulk factor $\cB_c$, so that
$\cH_b=(\bigotimes_i\cH_{w_i})\otimes\cH_c$. Assume $U_gV=Vv_g$
and that $\Ad U_g$ preserves each regional algebra. If for this $g$
every restriction $\sigma_g|_{\cO_{R_i}}$ has a code-preserving
implementer in $\cO_{R_i}$, then $\Ad(v_g)|_{\cB_c}=\id$.
\end{proposition}

\begin{proof}
Let $a_i$ be the implementer on $R_i$. Commutation with $VV^*$ gives
$a_i V=V y_i$ for a unitary $y_i=V^*a_iV$. Regional recovery places
$y_i$ in $\cB_{w_i}$. On the boundary, $\prod_i a_i$ agrees with $U_g$
by conjugation on each piece, since implementers in the other pieces
commute with that algebra. The pieces generate $B(\cH)$, so
$U_g=\lambda\prod_i a_i$ for a phase $\lambda$. Restriction to the
code gives $v_g=\lambda\prod_i y_i$. Each $y_i$ commutes with $\cB_c$,
and the conclusion follows.
\end{proof}

Thus, if $g$ acts nontrivially on an observable outside all the
individual wedges, at least one piece lacks a code-preserving
implementation. The argument uses code preservation at the step that
turns each regional unitary into a logical unitary, as in the
localization argument in \cite[Sec.~4.2]{HO2019a}.
Under the hypotheses of \cref{prop:localcriterion} on each piece, at
least one supported residual action must then be nontrivial. Whether
it is outer is a further question about the action on the residual
factor. In \Cref{sec:charge} we use that outer action to identify the sector
inclusion selected by the wedge. \Cref{prop:infinitewall} gives a sufficient cut-link criterion for this hypothesis. The joint reconstruction of a gap under compatible regional choices is treated in \cref{sec:gap}.

\section{Wedge charge and its exchange in the neutral boundary algebra}
\label{sec:charge}

Suppose a boundary observer has access to a region $A$ and is allowed to
measure only observables invariant under a finite symmetry group $G$.
Since $A$ reconstructs its wedge $w$, the observer can ask which charge
is carried by the bulk system in $w$. In \Cref{sec:decoded} we saw that the answer
can differ from the total charge measured on $A$. We will now consider
a region for which the residual symmetry acts outerly. The neutral
regional algebra is then a factor. Where, in this algebra, is the
measurement of wedge charge? Once we have located it, we can ask a
second question. Which neutral operations on $A$ connect different
outcomes of that measurement?

\subsection{Measuring wedge charge}

Let $V:\cH_b\to\cH$ be the encoding isometry. We use the complementary
type~I recovery of \Cref{sec:codes}. In particular the pullback
$\alpha_A(y)=V^*yV$ of a regional observable belongs to
$\cB_w=B(\cH_w)$, with the identity on the complementary bulk factor
understood. The global symmetry preserves the code,
$U_gV=Vv_g$, and preserves the region and its wedge. The specified
unitary bulk action factors as $v_g^w\otimes v_g^{w^c}$.

We can do the calculation in either of two regional algebras. For a
chosen covariant full reconstruction, set
\[
  F=\cO_A,\qquad \iota=\iota_A,\qquad Z=\iota(\cB_w)'\cap F .
\]
For the intrinsic reconstruction, take $F=p_A\cO_Ap_A$ and
$\iota(x)=\iota_A(x)p_A$, where $p_A$ is the least regional projection
with $p_AV=V$. In these coordinates $Z=\iota(\cB_w)'\cap F$ is the
supported residual algebra. \Cref{sec:codes} shows that this choice of $\iota$
is covariant and independent of how the reconstruction acts off the
support. For a flat region, $Z$ is the supported RT factor. All the
formulas below use the unit of the chosen algebra $F$. In either case
the regional tensor decomposition and its symmetry action are
\begin{equation}
 F\cong B(\cH_w)\bo Z,\qquad
 \sigma_g=\Ad(v_g^w)\otimes\theta_g,\qquad \theta_g=\sigma_g|_Z .
 \label{eq:regional-action}
\end{equation}
We assume that $Z$ is a factor with separable predual and that
$\theta_g$ is outer for each $g\ne e$. These are assumptions on the
residual action. The decoded code in \cref{app:decoded-example} realizes these assumptions. Covariance alone supplies the factorization of the
action in \eqref{eq:regional-action} once the regional tensor structure
is given.

Write the genuine wedge representation in isotypic form,
\[
 \cH_w=\bigoplus_{\pi\in S_w}\cH_\pi\otimes V_\pi,\qquad
 v_g^w=\bigoplus_{\pi\in S_w}1_{\cH_\pi}\otimes\pi(g).
\]
Here $S_w\subset\Irr(G)$ consists of those labels with nonzero
multiplicity space $\cH_\pi$, and $V_\pi$ has dimension $d_\pi$.
Let $P_\pi$ project onto the indicated summand and put
$p_\pi=\iota(P_\pi)$. Covariance puts $p_\pi$ in the neutral algebra
$M=F^G$. By reconstruction,
\begin{equation}
 p_\pi V=VP_\pi .
 \label{eq:reconstructed-wedge-projection}
\end{equation}
Thus $p_\pi$ acts on the code as the bulk wedge-charge projection.
This identity holds before imposing outerness.

To locate this measurement, consider what the observer can build by
taking neutral observables separately in the wedge and in the
residual system. These generate
\[
 K=\iota(\cB_w^G)\vee Z^G\ \subset\ M .
\]
For example, $K$ contains every neutral operation on the wedge
multiplicity spaces. The larger algebra $M$ also allows a wedge
operator and a residual operator to carry compensating charges.

\begin{proposition}[The reconstructed charge algebra]
\label{prop:charge-algebra}
Under the hypotheses of \eqref{eq:regional-action}, including residual
outerness, $M$ is a factor and
\[
 K'\cap M=\spn\{p_\pi:\pi\in S_w\}.
\]
\end{proposition}
\begin{proof}
For the outer action on $Z$, the fixed-point inclusion is irreducible,
$(Z^G)'\cap Z=\C1$ \cite{ILP1998}. The diagonal action on $F$
is also outer for each $g\ne e$. Indeed, if a unitary in $F$ implemented
it, multiplying that unitary on the left by $v_g^{w*}\otimes1$ would
give an implementer commuting with $B(\cH_w)\otimes1$. It would lie
in $1\otimes Z$ and implement $\theta_g$ there. Thus the finite-group
fixed-point result applies to $F$ as well and $M$ is a factor.

Now let $y\in K'\cap M$. Since $p_\pi\in K$, $y$ is block diagonal.
On the $\pi$ block it commutes with $B(\cH_\pi)$, so it has the form
$1_{\cH_\pi}\otimes y_\pi$ with $y_\pi\in B(V_\pi)\otimes Z$.
Its entries in $Z$ commute with $Z^G$ and hence are scalar. Invariance
of $y$ then gives $y_\pi\in B(V_\pi)^G=\C1$ by Schur's lemma.
Conversely, each $p_\pi$ is invariant and commutes with both generators
of $K$.
\end{proof}

The boundary projections $p_\pi$ in \eqref{eq:reconstructed-wedge-projection} are therefore
distinguished inside the region by the two algebras with which they
commute. If several charges occur, each $p_\pi$ is a proper projection
and is noncentral in $M$. Passing to the intrinsic support singles out
the same measurement in every reconstruction, since every choice of
$\iota_A(P_\pi)$ agrees on $p_A$.

\subsection{The statistical sector selected by a wedge charge}

Fix $\pi\in S_w$ and suppose the wedge-charge measurement gives the
outcome $\pi$. The corresponding corners of the two neutral algebras
are
\begin{align*}
 p_\pi Kp_\pi &\cong B(\cH_\pi)\bo(1\otimes Z^G),\\
 p_\pi Mp_\pi &\cong B(\cH_\pi)\bo (B(V_\pi)\otimes Z)^G .
\end{align*}
The same multiplicity algebra acts on both sides. Removing that common
factor gives the inclusion
\begin{equation}
 1\otimes Z^G\ \subset\ (B(V_\pi)\otimes Z)^G ,
 \label{eq:internal}
\end{equation}
where the action on the right is $\Ad\pi\otimes\theta$.
This is a fixed-point inclusion of Wassermann type \cite{Wassermann}.
Here the choice of $V_\pi$ has a physical origin: it is the internal
representation space of an outcome of the reconstructed bulk measurement.

To compare \eqref{eq:internal} to the sector construction in \Cref{sec:decoded},
make the common stabilization
\[
 \widetilde Z=Z\bo B(\ell^2),\qquad
 \widetilde\theta=\theta\otimes\id,\qquad
 N=\widetilde Z^G= Z^G\bo B(\ell^2).
\]
It allows us to use charged isometries even when $Z$ is a finite
factor. Both algebras in \eqref{eq:internal} acquire the same tensor
factor with trivial group action.

\begin{theorem}[Sector inclusion of a wedge charge]\label{thm:sector}
For each $\pi\in S_w$, the stabilization of \eqref{eq:internal} is
isomorphic as an inclusion to $\rho_\pi(N)\subset N$, where $\rho_\pi$
is the sector endomorphism carried by a residual charge-$\pi$ multiplet.
In particular the original inclusion is irreducible and its minimal
index is $d_\pi^2$.
\end{theorem}

\begin{proof}
The outer fixed-point construction supplies isometries
$\psi_1,\ldots,\psi_{d_\pi}\in\widetilde Z$ satisfying
\[
 \psi_i^*\psi_j=\delta_{ij}1,\qquad
 \sum_i\psi_i\psi_i^*=1,\qquad
 \widetilde\theta_g(\psi_j)=\sum_i\psi_i\pi(g)_{ij}.
\]
These are the multiplets used to realize the irreducible sectors of $N$
with statistical dimensions $d_\pi$ \cite[pp.~48--49]{ILP1998}.
The general equivariant isomorphism is recorded in \cref{lem:cuntz}. Choose matrix units $e_{ij}$ on $V_\pi$. On the full matrix algebra
over $\widetilde Z$ define
\begin{equation}
 \Phi_\pi(e_{ij}\otimes z)=\psi_i z\psi_j^*.
 \label{eq:phi}
\end{equation}
The relations on the isometries give the matrix multiplication rule
and preserve adjoints. The inverse sends $z$ to the matrix
$(\psi_i^*z\psi_j)_{ij}$, so $\Phi_\pi$ is a normal isomorphism.
The transformation law of the two multiplet entries intertwines
$\Ad\pi\otimes\widetilde\theta$ with $\widetilde\theta$. Consequently
$\Phi_\pi$ takes the diagonal fixed-point algebra onto $N$.

It remains to follow its smaller algebra. For $n\in N$ we have
\[
 \Phi_\pi(1\otimes n)=\sum_i\psi_i n\psi_i^*=\rho_\pi(n).
\]
The same map has now identified both ends of the inclusion:
\begin{equation}
 \left(1\otimes N\ \subset\ (B(V_\pi)\otimes\widetilde Z)^G\right)
 \ \cong\ \left(\rho_\pi(N)\ \subset\ N\right).
 \label{eq:sector-inclusion}
\end{equation}
Irreducibility follows from irreducibility of the sector. The
index--statistics relation gives
$[N:\rho_\pi(N)]_0=d(\rho_\pi)^2=d_\pi^2$ \cite{Longo1989}.
Irreducibility and minimal index are unchanged on removing the common
type~I amplification. In particular the equivariant slice by the
normalized matrix trace on $B(V_\pi)$ restricts in
\eqref{eq:internal} to its unique normal conditional expectation.
\end{proof}

For example, suppose $G=S_3$. A wedge containing the two-dimensional
irreducible representation has a block of index four, independently of
how many copies of that representation the wedge contains. If the
wedge carries only the trivial and sign representations, both diagonal
inclusions have index one. The residual two-dimensional sector still
exists. It has no wedge-charge projection in that code except the zero
projection, so it supplies no measured block. Even in the two blocks
that occur, the index one by itself cannot tell the observer which
projection measures sign. The specified wedge action attaches the
labels to the projections.

How does the sector on the right of \eqref{eq:sector-inclusion} sit
inside the neutral algebra of the region? Put
$\widetilde F=B(\cH_w)\bo\widetilde Z$ and
$\widetilde M=\widetilde F^G=M\bo B(\ell^2)$. The same multiplet
answers this question.

Write $s_i=1_w\otimes\psi_i$. The regional endomorphism
$\widehat\rho_\pi(m)=\sum_i s_i m s_i^*$ on $\widetilde M$ satisfies
\begin{equation}
 \widehat\rho_\pi(1_w\otimes n)=1_w\otimes\rho_\pi(n),\qquad n\in N .
 \label{eq:restriction}
\end{equation}
The sum is invariant because the two multiplet indices are contracted.
Thus the endomorphism whose image appears in \eqref{eq:sector-inclusion}
is the restriction of a regional representative. This choice of
representative fixes each $p_\lambda$, since the $s_i$ act on the
residual factor. To understand how other representatives of the same
regional sector act on wedge charge, we first need the operators
between distinct blocks of $\widetilde M$.

\subsection{Charge exchange and the neutral algebra}\label{sec:wedge-exchange}

For incoming charge $\lambda$ and outgoing charge $\pi$, the relevant
operator space is $p_\pi Mp_\lambda$. Since the two projections are
invariant, we may take the corresponding block of $F$ first and then
take fixed points. Equation~\eqref{eq:regional-action} gives
\begin{equation}
 p_\pi Mp_\lambda\ \cong\
 B(\cH_\lambda,\cH_\pi)\bo
 \bigl(\Hom(V_\lambda,V_\pi)\otimes Z\bigr)^G .
 \label{eq:exchange}
\end{equation}
Here $\bo$ means the spatial completion inside the regional block,
also when the two multiplicity spaces are infinite dimensional.
The internal wedge matrices transform by
$T\mapsto\pi(g)T\lambda(g)^*$, that is, in
$\pi\otimes\bar\lambda$. If a residual coefficient belongs to a
multiplet of type $\tau$, a neutral contraction is possible exactly
when
\[
 \Hom_G(\mathbf1,\pi\otimes\bar\lambda\otimes\tau)\ne0,
 \qquad\text{equivalently}\qquad
 \tau\prec\bar\pi\otimes\lambda .
\]
One can see this by expanding an operator in a basis of internal
matrix multiplets. In each summand its residual coefficients must
transform in the dual representation in order for the contraction to
be invariant. For an abelian group the residual operator charge is the
single character $\bar\pi\lambda$. For a general finite group several
channels can occur. The label $\tau$ describes the transformation of
a residual \emph{operator}.

This also explains what happens to Schur's lemma. For inequivalent
$\pi$ and $\lambda$, a wedge matrix intertwining $\lambda$ and $\pi$
by itself must vanish. The observer, however, can act on the residual
system as well, and the invariant space in \eqref{eq:exchange} takes
both actions into account. In fact every pair of occurring wedge
charges has a nonzero neutral block. To see this directly, recall
that $M$ is a factor. If $p_\pi Mp_\lambda=0$, then $p_\pi$
annihilates the central support of $p_\lambda$. A nonzero projection
in a factor has central support one, which contradicts $p_\pi\ne0$.

Does such an operator implement a logical transition between charged
bulk states? Let $y\in p_\pi Mp_\lambda$ with $\pi\ne\lambda$.
Encoding covariance gives
$\alpha_A(\sigma_g(y))=v_g^w\alpha_A(y)v_g^{w*}$, since regional
recovery places $\alpha_A(y)$ in $\cB_w$. Thus $\alpha_A(y)$ is itself
a neutral wedge operator. Pulling back the two block projections gives
\begin{equation}
 V^*yV=P_\pi\,\alpha_A(y)\,P_\lambda=0 .
 \label{eq:zero-pullback}
\end{equation}
The equality holds on the supported regional algebra as well, since
$p_AV=V$. It says that all matrix elements of $y$ between encoded
vectors vanish. A nonzero off-diagonal corner describes charge exchange
in the regional algebra, while its action on an encoded vector, if
nonzero, lands orthogonally to the code. Regional support contains
the code and can be larger than the code subspace.

\subsection{Regional charged multiplets and wedge-charge transfer}

Work in the stabilized regional algebra $\widetilde F$ and fix a
regional charge $\tau\in\Irr(G)$. Choose a residual reference multiplet
$s_j^\tau=1_w\otimes\psi_j^\tau$ with the isometry relations used in
Theorem~\ref{thm:sector}. Let $X_1,\ldots,X_{d_\tau}$ be any regional
operator multiplet transforming in the same basis of $\tau$, so that
$\widetilde\sigma_g(X_j)=\sum_i X_i\tau(g)_{ij}$, where
$\widetilde\sigma=\sigma\otimes\id$. To compare the two multiplets,
contract their representation indices:
\begin{equation}
 m=\sum_i X_i(s_i^\tau)^*\in\widetilde M,\qquad X_j=m s_j^\tau .
 \label{eq:regional-multiplet}
\end{equation}
Unitarity of $\tau(g)$ gives the invariance of $m$, and the second
identity follows by multiplying the sum by $s_j^\tau$ on the right.
In particular, if the $X_j$ also form a Cuntz multiplet, their
orthogonality and completeness give $m^*m=mm^*=1$. The two multiplets
then define equivalent regional sector endomorphisms:
$\rho_X=\Ad(m)\circ\widehat\rho_\tau$. Equation~\eqref{eq:restriction}
describes the representative furnished by the residual multiplet.
Conjugating its image by $m$ need not preserve the embedded copy of $N$.

Now choose an incoming wedge label $\lambda$ and an outgoing wedge
label $\pi$. We use $p_\pi$ also for its amplification $p_\pi\otimes1$.
The residual reference multiplet commutes with these projections, so
\begin{equation}
 p_\pi X_jp_\lambda=(p_\pi m p_\lambda)s_j^\tau .
 \label{eq:charged-transfer}
\end{equation}
Thus the regional charge $\tau$ can be held fixed while the wedge
transition changes. Relative to the chosen residual multiplet, it is
the $(\pi,\lambda)$ block of a neutral operator that describes this
change. The labels $\pi$ and $\lambda$ both have to occur in the wedge.
The regional operator charge $\tau$ is available from the residual
action even if it is absent from the wedge spectrum.

There is a further test if the transition is to be visible on encoded
states. For a physical multiplet in the original regional algebra $F$,
the normal pullback is equivariant. Hence
\[
 e_j\longmapsto P_\pi\,V^*X_jV\,P_\lambda
\]
defines a $G$-intertwiner from $V_\tau$, with basis vectors $e_j$,
to the wedge operator block
\[
 B(\cH_\lambda,\cH_\pi)\bo\Hom(V_\lambda,V_\pi).
\]
The multiplicity
spaces carry trivial action. A nonzero logical matrix element therefore
requires $\tau\prec\pi\otimes\bar\lambda$. This is a necessary
condition, and a multiplet in an allowed channel may still annihilate
the code on compression. For neutral operators $\tau=\mathbf1$, the
condition recovers \eqref{eq:zero-pullback} for $\pi\ne\lambda$.
The stabilization used to choose a reference multiplet adds no
physical logical degrees of freedom.

\subsection{From the charge blocks to the regional algebra}

We can now put the charge blocks back together. The projections for
$\pi\in S_w$ sum to the regional unit, so every $m\in M$ has the
finite block expansion
\[
 m=\sum_{\pi,\lambda\in S_w}p_\pi m p_\lambda .
\]
With the multiplicity spaces restored, the diagonal corners in
Theorem~\ref{thm:sector} and the rectangular corners in
\eqref{eq:exchange} account for all of $M$ with its inherited matrix
multiplication. A label absent from the wedge never appears as a row
or column. A residual operator of that charge can still enter an
allowed channel.

There is one further sense in which we can return to the full algebra.
Suppose we retain the charged residual multiplets themselves.
After stabilization choose $s_i^\tau=1_w\otimes\psi_i^\tau$ for
\emph{every} $\tau\in\Irr(G)$, using the outer action on the residual
factor. We claim that
\begin{equation}
 \widetilde F=
 \bigl(\widetilde M\cup\{s_i^\tau:
             \tau\in\Irr(G),\ 1\le i\le d_\tau\}\bigr)'' .
 \label{eq:charged-algebra}
\end{equation}
To see this, decompose the span of the group orbit of a regional
operator into irreducible representations. The span is finite
dimensional because $G$ is finite. Equation~\eqref{eq:regional-multiplet}
writes each resulting component as a neutral operator times a member
of the appropriate residual multiplet. This proves
\eqref{eq:charged-algebra}.

The two constructions use different physical data. The wedge measurement
in \eqref{eq:reconstructed-wedge-projection} picks out the diagonal inclusions for
the charges actually carried by bulk states in $w$. To obtain the
charged regional algebra in \eqref{eq:charged-algebra}, we also used
charged fields with their multiplication in the given regional
realization. If we began in the intrinsic support, the resulting
algebra is the stabilization of $p_A\cO_Ap_A$. A choice extending the
reconstruction off that support enters when we describe the whole
boundary region on its original Hilbert space.

\subsection{Entropy of the wedge-charge sectors}\label{sec:wedge-entropy}

We can also see the statistical dimension in the entropy of an encoded
state. Let $D_w$ be the density operator of its normal wedge state,
with the ordinary Hilbert-space trace $\operatorname{Tr}$ on $\cH_w$.
For this calculation assume $[D_w,v_g^w]=0$ for all $g$. Set $r_\pi=\operatorname{Tr}(D_wP_\pi)$, the trace of the
$\pi$ block. Schur's lemma gives the block decomposition
\[
 D_w=\bigoplus_{\pi:r_\pi>0}
      r_\pi D_\pi^{\rm mult}\otimes\frac{1_{V_\pi}}{d_\pi},
\]
with zero density on the unoccupied blocks. Here $D_\pi^{\rm mult}$
is the normalized density on the corresponding multiplicity space. Taking the logarithm within each occupied block gives
\begin{equation}
 S(D_w)=
 \underbrace{H(r)+\sum_\pi r_\pi S(D_\pi^{\rm mult})}
             _{S_{\rm alg}(\omega;\cB_w^G)}
 +\sum_\pi r_\pi\log d_\pi,\qquad
 H(r)=-\sum_{\pi:r_\pi>0}r_\pi\log r_\pi .
 \label{eq:sector-entropy}
\end{equation}
Terms of weight zero are omitted. The direct-sum term $H(r)$ and the multiplicity-space entropies
give the entropy of the restriction to $\cB_w^G$
when each multiplicity algebra has its ordinary matrix or Hilbert-space
trace. The last term comes from the maximally mixed internal
representation space \cite{Donnelly2012,Harlow2017,CHMP2020}.

To compare with the entropy on the boundary, take a flat region as in
\Cref{sec:codes}. In full decoded coordinates choose the semifinite trace
$T_A=\operatorname{Tr}_{\cH_w\otimes\mathcal K_A}\otimes\tau_A$,
where $\tau_A$ is the cut trace normalized by $\tau_A(1)=1$. The
encoded density for this trace is
$D_w\otimes|\xi_A\rangle\langle\xi_A|\otimes1$. The pure ancilla and
the normalized tracial cut each contribute zero, so
$-T_A(D_{\omega_V}\log D_{\omega_V})=S(D_w)$. Compressing to the
regional support keeps the same entropy with the restricted trace.
At a finite cut of dimension $D_\gamma$, choosing the ordinary matrix
trace on the cut instead adds $\log D_\gamma$.

In particular the last term of \eqref{eq:sector-entropy} is the
expectation of the reconstructed observable
\[
 L_G=\sum_{\pi\in S_w}(\log d_\pi)\,p_\pi\ \in\ K'\cap M.
\]
For the outer residual action, Theorem~\ref{thm:sector} identifies
each $\log d_\pi$ with half the logarithm of the minimal index of its
measured diagonal inclusion. The entropy decomposition itself only
requires invariance of the wedge density. For an abelian group the
index contribution vanishes even if the wedge charge is uncertain.
For a finite group $L_G$ is bounded, so its expectation remains
well defined even when the multiplicity entropy is infinite.

\section{Synthesis}\label{sec:discussion}

In a finite code, the total regional representation acts on both the
wedge and the residual degrees of freedom. Its charge sectors follow
the fusion rules for these two representations. Reconstruction singles
out the projections onto the wedge sectors.

When the residual action is outer, the neutral regional algebra
$M_A=\mathcal O_A^G$ is a factor.  Reconstruction identified the subalgebra $K_A$ generated by
the separately neutral wedge and residual observables. We found that
\[
 K_A'\cap M_A
   =\operatorname{span}\{p_\pi : \pi\text{ occurs in the wedge}\}.
\]
Its minimal projections are the reconstructed wedge-charge projections.
We can make this statement
on the regional support, where all reconstructions agree. In a flat
code the residual algebra on that support is the tracial cut factor,
so it suffices to check outerness there.

Compress $K_A\subset M_A$ by $p_\pi$ and remove the multiplicity
factor common to both algebras. After stabilization, the resulting
inclusion is isomorphic to $\rho_\pi(N)\subset N$, where $N$ is the
neutral stabilized residual algebra. Under the isomorphism, a neutral
residual observable $1\otimes n$ is carried to $\rho_\pi(n)$.
The wedge-charge projection $p_\pi$ thus selects the inclusion for
the corresponding statistical sector. Its minimal index is $d_\pi^2$, where $d_\pi$ is the dimension of the
charge representation. The residual action supplies a sector for
every irreducible representation of $G$. The wedge representation
determines which of these sectors the observer can select by a bulk
charge measurement.

A regional charge also leaves room for different actions on the wedge. In general, once we choose a residual
reference multiplet for a charge, every regional multiplet of that
charge is obtained by multiplying the reference multiplet by a neutral
regional operator. Its off-diagonal blocks describe the change in
wedge charge. These neutral blocks have zero matrix elements between
encoded states, since their pullbacks would have to be neutral wedge
operators connecting inequivalent charges. Keeping the actual residual
multiplets for all charges also gives a way back to the charged algebra.
Together with the neutral regional algebra they generate the full
regional algebra after stabilization. On the regional support this
recovers the corresponding supported algebra.

The index has a direct interpretation in the entropy calculation.
For an invariant wedge density $D_w$, write $r_\pi=\operatorname{Tr}(D_wP_\pi)$.
The entropy of its restriction to the neutral wedge algebra is the
direct-sum entropy $H(r)$ plus the weighted sum of the multiplicity-space
entropies. Within each occupied block the representation space is
maximally mixed. With normalized cut trace in a flat code, these spaces
contribute $\sum_\pi r_\pi\log d_\pi$ to the regional entropy.
Here $\log d_\pi$ is half the logarithm of the minimal index of the
$\pi$ inclusion. For an abelian group each $d_\pi=1$, so this term vanishes.

The question for an infinite tensor network is whether the finite-cut
charge projections and their inclusions survive the limit together.
This requires compatible equivariant reconstruction for the region
and its complement, as well as an outer action on the relevant
residual factor. When these hypotheses hold, the reconstructed wedge-charge projections
select diagonal inclusions whose indices determine the statistical
dimensions of the corresponding sectors.

\section*{Acknowledgments}
\addcontentsline{toc}{section}{Acknowledgments}
The author is supported by the Office of High Energy Physics of the U.S.
Department of Energy under award no.~DE-SC0018407. The Institute for Quantum Information
and Matter (IQIM) is an NSF Physics Frontiers Center (PHY-2317110).
The author thanks
Marc Klinger for helpful discussions on the theory of inclusions.
The author acknowledges the use of ChatGPT Sol in developing examples for the appendices.

\appendix
\addtocontents{toc}{\protect\setcounter{tocdepth}{1}}
\crefalias{section}{appendix}
\crefname{appendix}{Appendix}{Appendices}
\Crefname{appendix}{Appendix}{Appendices}
\section{Outerness of symmetries on cut links}\label{app:outer-networks}
\subsection{Product cuts and outer residual actions}\label{sec:outer:products}

In a finite decoded code, a specified genuine regional representation
$U^A$ implements the symmetry. Removing the reconstructed wedge
action leaves a unitary in the residual algebra,
\begin{equation}\label{eq:finitewall}
 U_g^A=\iota_A(v_g^w)\delta_A(g),\qquad
 \delta_A(g)=\iota_A(v_g^w)^*U_g^A\in\cZ_A.
\end{equation}
The two factors commute. Their genuine representation laws imply
$\delta_A(gh)=\delta_A(g)\delta_A(h)$. As in \cref{sec:decoded}, the
full residual representation need not be the cut representation alone.
If it splits into genuine representations $f_A(g)\otimes w_A(g)$
with $f_A(g)\xi_A=\xi_A$, their charge projections agree on the
ancillary reference support but can differ elsewhere. The precise
finite comparison is in \cref{app:finitecomparison}.

Now consider a flat region with a covariant full reconstruction and
infinitely many entangled cut links. Each regional half of a link
contributes a matrix algebra $M_{q_b}$, and its maximally entangled
pair state restricts to the normalized trace. In the specified
matrix-product realization, these local algebras generate
\[
 (\cR_A^{\mathrm s},\tau_A)
   \cong\overline{\bigotimes}_{b\ge1}(M_{q_b},\tr)
\]
in the product-trace representation. Here weak convergence means convergence
in the weak operator topology. With infinitely many nontrivial
links, this is the hyperfinite type $\mathrm{II}_1$ factor
\cite{ArakiWoods1968}.
It is hyperfinite because it is the weak closure of an increasing
union of finite-dimensional matrix algebras. Among factors with
separable predual the hyperfinite
type $\mathrm{II}_1$ factor is unique up to isomorphism. The matrix product therefore realizes this factor.
Its symmetry action is determined by the link unitaries, which are
additional data beyond an isomorphism of factors
\cite{Jones1980}. Such an isomorphism
does not select a distinguished sitewise product action. Abstract flatness alone does
not require an arbitrary cut factor to be hyperfinite.

Suppose the action on this supported algebra is induced by specified
link unitaries $u_b(g)$ through
\[
 \theta_g^{A,\mathrm s}
   =\overline{\bigotimes}_{b\ge1}\Ad(u_b(g)),\qquad
 \delta_n(g)=u_1(g)\otimes\cdots\otimes u_n(g)\otimes1.
\]
The product notation denotes the normal action extending its action
on finite-link observables. Each truncation is implemented within
the cut algebra. Its adjoint action agrees with the product action
on any fixed finite set of links once $n$ is large enough. A
consistent transformation of all local observables therefore need
not come from an implementing unitary in the infinite algebra.
Write $\|x\|_{2,\tau_A}=\tau_A(x^*x)^{1/2}$. At this stage the
link unitaries need not form genuine representations of $G$.

\begin{proposition}[Product-action criterion]\label{prop:infinitewall}
In this flat covariant product realization, for each $g$,
$\Ad\delta_n(g)(x)\to\theta_g^{A,\mathrm s}(x)$ in the trace
$2$-norm for every $x\in\cR_A^{\mathrm s}$. If
\begin{equation}\label{eq:divergence}
 \sum_b\bigl(1-|\tr u_b(g)|\bigr)=\infty,
\end{equation}
then $\delta_n(g)\to0$ weakly and
$\theta_g^{A,\mathrm s}$ is outer. The residual automorphism
$\theta_g^A$ and the regional boundary automorphism
$\sigma_g|_{\cO_A}$ are then outer as well.
\end{proposition}

The normalized trace $\tr u_b(g)$ is the overlap of a fixed entangled
cut pair with its state after applying $u_b(g)$ to one half. Its
modulus is one precisely for a scalar link unitary. For a constant
nonscalar $u_b(g)=u(g)$, the modulus of
normalized trace is strictly less than one, so the deficits diverge.

\Cref{prop:traceless} treats the decay beyond each fixed prefix and
proves outerness by ruling out an implementing unitary.

The passage to the full residual and regional algebras also uses
the hypotheses. Flatness makes $\cZ_A$ a factor, and invariance of
$\chi_A$ makes $q_A$ an invariant nonzero projection. An inner
residual action would induce an inner supported action. Covariance
then identifies the regional action with
$\Ad(v_g^w)\bo\theta_g^A$. The invariant-corner and tensor-product
innerness results in \cref{lem:reduction,lem:tensorouter} give the stated outerness
conclusions without requiring an invariant unital RT subfactor of
the full residual algebra.

\begin{definition}[Outer group action on the residual algebra]\label{def:areaouter}
The residual symmetry is an \emph{outer group action}
when $\theta_g^A$ is outer for every $g\ne e$.
\end{definition}

The product construction satisfies this condition when
\cref{eq:divergence} holds for every nonidentity element. The
reconstruction theorems assume an outer group action locally and do
not require this sufficient construction. In particular, the
deep-gap argument does not establish divergence or outerness on
every piece.

The implementation question also has a geometric aspect. Under
Haag duality $\cO_A=\cO_{A^c}'$, no unitary on $\cH$ can implement
an outer regional action on $\cO_A$ while acting identically on
$\cO_{A^c}$, as stated in \cref{cor:nosharptwist}. Such a sharp
implementer would have to belong to $\cO_A$. The global symmetry
unitary still exists, but acts on the complement as well.

An implementation can become possible if a collar is allowed.
For $A\subset\widetilde A$, assume the stronger spatial split
implementation between $\cO_A$ and $\cO_{\widetilde A^c}$, given
by a unitary $W\colon\cH\to\cH\otimes\cH$ satisfying
\[
 W(xy)W^*=x\otimes y,\qquad
 x\in\cO_A,\quad y\in\cO_{\widetilde A^c}.
\]
Applying the global symmetry to the first factor gives a genuine
implementation on $A$ which fixes $\cO_{\widetilde A^c}$ pointwise.
Haag duality for $\widetilde A$ places it in
$\cO_{\widetilde A}$. Its freedom to act in the collar changes the
localization requirement, so this fattened implementation is
compatible with outerness on $\cO_A$. \cref{app:outerness} gives the
construction, following \cite{DL1984}. It requires the stated extra
split and duality assumptions and does not automatically preserve
the code or supply logical charge-changing operations.

\subsubsection{The product-cut charge limit}\label{sec:outer:chargelimit}

The same product model lets us compare charge measurements on
successively longer finite prefixes of the cut. Assume now that
every $u_b$ is a genuine representation of $G$, so that
$\delta_n$ is a genuine finite-cut representation. For an
irreducible representation $\phi$ with dimension $d_\phi$
and character $\chi_\phi$, define
\[
 Q_\phi^{(n)}=\frac{d_\phi}{|G|}\sum_{g\in G}
      \overline{\chi_\phi(g)}\,\delta_n(g).
\]
It measures the representation label of the first $n$ cut links.
Character orthogonality makes this sum the identity on the
$\phi$-isotypic summand and zero on the other irreducible
summands. It is therefore a projection, or zero if the label is
absent. An adjoint action alone would allow rephased or projective
implementers and would not guarantee this projection property.

\begin{proposition}[The product-cut charge limit]\label{prop:plancherel}
Assume in addition to the flat covariant product realization that every
$u_b$ is a genuine representation of $G$, and that
\cref{eq:divergence} holds for each $g\ne e$. The finite-cut
isotypic projections satisfy
\begin{equation}\label{eq:plancherel}
 Q_\phi^{(n)}\longrightarrow\frac{d_\phi^2}{|G|}q_A
 \quad\text{weakly}.
\end{equation}
\end{proposition}

\begin{proof}
In the character sum, the identity contributes
$d_\phi^2q_A/|G|$, since $\delta_n(e)=q_A$ and
$\chi_\phi(e)=d_\phi$. Every nonidentity term tends
weakly to zero by \cref{prop:infinitewall}. The sum is finite,
which proves the limit.
\end{proof}

The scalars $d_\phi^2/|G|$ sum to one by the dimension formula for
the regular representation. For $G=\Z_2$ with
$u_b(g)=Z$ on each link for the nonidentity element,
\[
 Q_\pm^{(n)}=\frac{q_A\pm Z^{\otimes n}\otimes1}{2}
      \longrightarrow\frac12q_A.
\]
Here each $Q_\pm^{(n)}$ is a projection, while its weak limit
$\tfrac12 q_A$ squares to $\tfrac14 q_A$.

Centrality also refers to a specified algebra. If $\cR_{A,n}$ is
the algebra of the first $n$ links, then $Q_\phi^{(n)}$ is
central in $\cR_{A,n}^G$. Its embedding need not remain central in
$(\cR_A^{\mathrm s})^G$, where neutral operators can change the
prefix charge while compensating in later links. These cut projections
are distinct from the
full residual and total regional charge projections of \cref{sec:decoded}.

The weak limit in \cref{eq:plancherel} is taken in the product-trace
representation. Convergence of the finite neutral inclusions or of
the shared-gap structures would require a separate argument.

\subsubsection{Proofs for product actions and invariant corners}\label{app:outerness}

We give the elementary proofs behind \cref{prop:infinitewall}. All
tensor products in this appendix are spatial. A finite group action
is called outer when $\eta_g$ is outer for every $g\ne e$.

We first compare automorphisms $\alpha\in\Aut(B)$ and
$\beta\in\Aut(C)$ with their product action on $B\bo C$.
The slice argument below is the factor form of the free-action
intertwiner criterion \cite{Kallman1969}; its proof is included.

\begin{lemma}[Tensor-product innerness]\label{lem:tensorouter}
If $B,C$ are factors, then $\alpha\otimes\beta$ on $B\bo C$ is
inner if and only if $\alpha$ and $\beta$ are inner.
\end{lemma}
\begin{proof}
The reverse implication is immediate. If $u\in B\bo C$ implements
$\alpha\otimes\beta$, its slices
$a_\varphi=(\id\otimes\varphi)(u)$ satisfy
$a_\varphi x=\alpha(x)a_\varphi$. Normal slices separate points,
so some $a_\varphi$ is nonzero. Then $a_\varphi^*a_\varphi$ commutes
with $B$ and $a_\varphi a_\varphi^*$ commutes with $\alpha(B)=B$.
Both are scalars, and the polar part of $a_\varphi$ is a unitary
implementing $\alpha$. Slicing over $B$ proves the assertion for
$\beta$.
\end{proof}

The next step compares an automorphism $\alpha$ of a factor $B$ with
its restriction to an invariant corner $pBp$.

\begin{lemma}[Invariant-corner reduction]\label{lem:reduction}
Let $B$ be a factor, $0\ne p\in B$ a projection, and
$\alpha(p)=p$. Then $\alpha$ is inner exactly when its restriction
to $pBp$ is inner.
\end{lemma}
\begin{proof}
An implementing unitary for $\alpha$ commutes with $p$ and compresses
to an implementing unitary in $pBp$. Conversely, extend a unitary
implementing the corner action by $1-p$ and compose its inverse
with $\alpha$. It remains to treat an automorphism $\alpha_0$ that
fixes $pBp$ pointwise. Since $p$ has central support one, choose
partial isometries $s_j$ with $s_0=p$, $s_j^*s_j\le p$, mutually
orthogonal ranges, and $\sum_js_js_j^*=1$. Such a family follows
from comparison of projections in a factor. The series
\[
 u=\sum_j\alpha_0(s_j)s_j^*
\]
converges strongly to a unitary. The summands have mutually
orthogonal initial projections $s_js_j^*$ and final projections
$\alpha_0(s_js_j^*)$, each summing to one. Since
$s_j^*xs_k\in pBp$ for every $x\in B$,
\[
 uxu^*=\sum_{j,k}\alpha_0(s_j)(s_j^*xs_k)\alpha_0(s_k)^*
       =\alpha_0(x).
\]
Finite partial sums, followed by strong convergence, justify the
display. Thus $\alpha_0$, and hence $\alpha$, is inner.
\end{proof}

In von Neumann's infinite tensor product construction
\cite{vonNeumann1939}, Connes's innerness criterion
\cite[Lemma~1.3.8(b), p.~154]{Connes1973} specializes in the tracial
case to convergence of $\sum_b(1-|\tr u_b|)$: the reference vector
state on each matrix factor is its normalized trace, and local
implementers are unique up to phase.

\begin{proposition}[Outerness from fixed-tail decay]\label{prop:traceless}
Let $(R,\tau)=\bigotimes_{b\ge1}(M_{q_b},\tr)$ and
$\alpha=\bigotimes_b\Ad(u_b)$. If
$\sum_b(1-|\tr u_b|)=\infty$, then $\alpha$ is outer and
$w_n=u_1\otimes\cdots\otimes u_n\otimes1$ tends weakly to
zero. Also $\Ad(w_n)(x)\to\alpha(x)$ in $\|\cdot\|_{2,\tau}$
for every $x\in R$.
\end{proposition}
\begin{proof}
For every fixed $m$ the divergence remains after deleting the first
$m$ summands, and
\begin{equation}\label{eq:taildecay}
 \prod_{j=m+1}^n|\tr u_j|\longrightarrow0.
\end{equation}
Indeed a zero factor makes the product vanish, and otherwise
$\prod t_j\le\exp(-\sum(1-t_j))$ for $0<t_j\le1$.
For $a$ supported on the first $m$ links,
\[
 |\tau(aw_n)|=|\tau(aw_m)|\prod_{j=m+1}^n|\tr u_j|
 \longrightarrow0.
\]
Approximation of any $a\in R$ by local elements in trace $2$-norm
extends this conclusion to all such $a$. Matrix elements on the
dense vectors $\widehat x,\widehat y\in L^2(R,\tau)$ satisfy
$\langle\widehat x,w_n\widehat y\rangle
=\tau(yx^*w_n)\to0$. Since $\|w_n\|=1$, approximation of arbitrary vectors in $L^2(R,\tau)$
by these dense vectors gives weak operator convergence to zero.
The same limit holds in any normal representation. Indeed, each of its
matrix coefficients is a normal functional on $R$, hence has the form
$\tau(a\,\cdot)$ for $a\in L^1(R,\tau)$. Approximation of $a$ in trace
norm by elements of $R$ gives the claim.

Write $R_{>n}$ for the tensor factor generated by links with index greater
than $n$. If $u\in R$ implemented $\alpha$, then $w_n^*u$ would commute with
the first $n$ matrix factors. Hence $u=w_nt_n$ for a tail unitary
$t_n\in R_{>n}$. For $a$ supported through $m$ and $n>m$,
\[
 |\tau(a^*u)|
 =|\tau(a^*w_m)|\prod_{j=m+1}^n|\tr u_j|\,|\tau(t_n)|
 \longrightarrow0.
\]
Thus $u$ is orthogonal in $L^2(R,\tau)$ to every local element,
forcing $u=0$, a contradiction.
Finally $\Ad(w_n)(x)=\alpha(x)$ for local $x$ and sufficiently
large $n$. Both maps preserve the trace $2$-norm, so local
approximation proves convergence for all $x$.
\end{proof}

Vanishing of the full product $\prod_{j\ge1}|\tr u_j|$ alone is
insufficient. One traceless $u_1$ followed by identity factors gives
an inner action. The needed conclusion is \cref{eq:taildecay} for
every fixed prefix. Weak convergence of the particular implementers
to zero likewise does not by itself rule out a different implementer.
The second part of the proof provides that independent argument.

Apply \cref{prop:traceless} to the identified supported RT algebra.
Since $\theta_g^A(q_A)=q_A$, \cref{lem:reduction} makes
$\theta_g^A$ outer whenever $\theta_g^{A,\mathrm s}$ is outer.
Then \cref{lem:tensorouter}, applied to
$\sigma_g=\Ad(v_g^w)\otimes\theta_g^A$, gives regional outerness.
This proves \cref{prop:infinitewall}.

\begin{corollary}[No sharp regional implementation]\label{cor:nosharptwist}
If $\cO_A=\cO_{A^c}'$ and $\sigma_g|_{\cO_A}$ is outer, there is
no unitary on $\cH$ implementing $\sigma_g$ on $\cO_A$ and the
identity on $\cO_{A^c}$.
\end{corollary}
\begin{proof}
Such a unitary would commute with $\cO_{A^c}$, hence belong to
$\cO_A$, contrary to outerness.
\end{proof}

Conversely, an inner regional automorphism has an implementing unitary
in $\cO_A$, which acts identically on the complementary algebra by
locality. With the displayed duality hypothesis, sharp implementation
is therefore equivalent to regional innerness.

For comparison, under the stronger spatial split implementation
$W(xy)W^*=x\otimes y$ for separated $A$ and $\widetilde A^c$,
the genuine representation
$\mu_g=W^*(U_g\otimes1)W$ implements the symmetry on $\cO_A$
and fixes $\cO_{\widetilde A^c}$ pointwise. Haag duality places it
in $\cO_{\widetilde A}$. This familiar fattened implementation
\cite{DL1984} is not an input to the charge reconstruction theorems.

\section{Code constructions and network realizations}\label{app:constructions}
\subsection{A decoded code with an outer cut action}\label{app:decoded-example}

Let \(G\) be a nontrivial finite group. Take two finite-dimensional bulk
factors with genuine representations \(v^w\) and \(v^{w^c}\). For example,
one can take \(v^w\) to be the regular representation, so that every
irreducible charge occurs in the wedge. Across the cut place countably
many pairs of copies of \(\ell^2(G)\), each with reference vector
\[
 \Phi=|G|^{-1/2}\sum_{h\in G}|h\rangle\otimes|h\rangle .
\]
Let \(\mathcal K\) be the incomplete tensor product of the pair spaces
relative to \(\Phi\), with product vector \(\Omega\). Encode the two
bulk factors by \(V\psi=\psi\otimes\Omega\). The regional algebra is
generated by \(B(\mathcal H_w)\) and the left halves of the pairs.
The complementary algebra is generated by \(B(\mathcal H_{w^c})\) and
the right halves. The embeddings \(x\mapsto x\otimes1\) on the respective
bulk factors give complementary recovery. On the left halves the vector
state is the product trace, whose weak closure is the tracial factor
of \cref{sec:outer:products}. Its trace is faithful, so the regional
support is the identity.

Write \(\lambda\) for the left regular representation.
The paired action \(\lambda_g\otimes\overline{\lambda_g}\) fixes
\(\Phi\), so its product defines a unitary on \(\mathcal K\) fixing
\(\Omega\). Together with \(v_g^w\otimes v_g^{w^c}\) this gives a
covariant encoding. For every \(g\ne e\), left translation has no fixed
basis vector, and hence \(\tr(\lambda_g)=0\). The series in
\cref{eq:divergence} thus diverges for every such \(g\). This realizes
the outer residual action in \cref{prop:charge-algebra,thm:sector}
for one region and its complement. The layered network construction
below requires additional compatibility of the finite decodings.

\subsection{Network realization and its hypothesis status}\label{app:networks}

The construction motivating the paper is the layered infinite tensor
network of \cite{CGJMS2025}, extending the perfect-tensor codes of
\cite{HaPPY2015}. We separate finite decoding, the representation
selected by its limit, and the additional requirements for using
several boundary regions. Local tensor calculations establish the finite
statements, while the limiting boundary algebras and their multi-region
properties require additional assumptions.

\subsubsection{Finite layers and decoded regions}\label{app:networks:layers}

\begin{definition}[Layered perfect-tensor network]\label{def:network}
A perfect tensor on $2m$ legs of dimension $q$ is a tensor whose map
from any at most $m$ legs to the others is proportional to an
isometry \cite{HaPPY2015,Helwig2012}. Place one tensor on each tile of a layered network, one
leg logical and the others contracted along edges or left as
boundary legs. We use networks for which the ring maps, including
the new logical legs, are isometries. With the new logical legs in
their reference vectors, they give isometric embeddings of the
layer Hilbert spaces. A region at a layer is \emph{decoded} when
its greedy wedge and the complementary greedy wedge cover the
layer, meaning that repeatedly adjoining a tensor with at least $m$ legs
already available reaches every tensor from one side or the other.
\end{definition}

This is a restriction on the regions to which the decoding argument
applies. No closure of all decoded regions under arbitrary unions
is assumed. Every piece, union and complement appearing in a
multi-region application must be among the specified admissible
regions.

For a decoded region $A$, write $w=\EW(A)$ and let $\gamma_A$ denote
its cut. The finite-layer encoding $V_n$ maps the bulk logical Hilbert space
into the boundary space at layer $n$. The following unitary identifications
separate those logical inputs from the fixed ancillary and cut states.

\begin{lemma}[Decoding a finite layer]\label{lem:decoding}
For a decoded region $A$ at a finite layer there are unitary maps
\[
 W_A\colon\cH_w\otimes\cK_A\otimes\cH_{\gamma_A}
        \longrightarrow\cH_A
\]
and its complementary counterpart, and fixed unit vectors
$\xi_A,\xi_{A^c}$, such that, after reordering factors,
\begin{equation}\label{eq:layerdecoding}
 V_n\psi=(W_A\otimes W_{A^c})
 (\psi\otimes\xi_A\otimes\Phi_{\gamma_A}\otimes\xi_{A^c}).
\end{equation}
Here $\Phi_{\gamma_A}$ is the product of normalized maximally
entangled pairs crossing the cut. If a greedy step has $k\ge m$
output legs, its ancilla dimension is $q^{2k-2m}$.
\end{lemma}
\begin{proof}
A step with $k=m$ is a unitary from the remaining $m$ tensor legs
to the available ones. For $k>m$, perfectness gives an isometry
from dimension $q^{2m-k}$ to dimension $q^k$. Complete this
isometry to a unitary with an ancilla of dimension
$q^k/q^{2m-k}=q^{2k-2m}$, in a fixed vector. Compose the unitaries
in the order of greedy decoding. Inputs not consumed by the next
step are precisely the logical legs, the step ancillas, and the
region-side cut legs. Performing the complementary decoding pairs
the latter with the other halves of the contracted bonds. The
covering hypothesis leaves no undecoded interior tensor. Bond
contraction gives the maximally entangled pairs in
\cref{eq:layerdecoding}. The same argument treats a cut meeting a
boundary leg by regarding the copy on the other side as an input
of the appropriate decoding step.
\end{proof}

The reconstruction is $\iota_A(x)=W_A(x\otimes1\otimes1)W_A^*$.
Equation \eqref{eq:layerdecoding} verifies reconstruction and gives
$\chi_A=\omega_{\xi_A}\otimes\tr_{\gamma_A}$ directly. There is
no assumption that the ancilla representation, introduced below,
is trivial; only its reference vector will be invariant.

\subsubsection{The decoded limit}\label{app:networks:limit}

The Hilbert-space inductive limit alone does not specify the limiting
regional algebra or its symmetry. The following sufficient hypothesis
requires compatible Hilbert-space and operator embeddings for the regions
used in an application. These conditions must be checked for the proposed
realization. At layer
$n$, the encoding is $V_n:\cH_{b,n}\to\cH_n$. The maps
$j_n:\cH_n\to\cH_{n+1}$ and $k_n:\cH_{b,n}\to\cH_{b,n+1}$
embed boundary and bulk Hilbert spaces, respectively. The definition requires
both these Hilbert-space maps and corresponding embeddings of operator
algebras to respect the encoding and the regional reconstructions.

\begin{definition}[Compatible equivariant decoded limit]\label{def:decodedlimit}
Fix a finite family $\mathfrak F$ of boundary regions containing the pieces,
unions and complements needed for the application. A compatible decoded
limit consists of the following data and conditions.
\begin{enumerate}[label=(L\arabic*)]
\item Finite boundary and bulk Hilbert spaces $\cH_n,\cH_{b,n}$,
encoding isometries $V_n$, and isometric embeddings $j_n,k_n$ with
\[
 j_nV_n=V_{n+1}k_n.
\]
The bulk embeddings append specified site-reference vectors. The limit
$\cH_b$ is the pure-reference product of Section~\ref{sec:codes:net};
$\cH=\varinjlim(\cH_n,j_n)$, and the limit encoding is $V$.
\item Normal unital injective operator embeddings
$\Phi_n:B(\cH_n)\to B(\cH_{n+1})$ and
$\kappa_n:B(\cH_{b,n})\to B(\cH_{b,n+1})$ satisfying
\[
 \Phi_n(x)j_n=j_nx,\qquad \kappa_n(b)k_n=k_nb.
\]
For $A\in\mathfrak F$, finite regional algebras
$\cO_{A,n}\subset B(\cH_n)$ are preserved by $\Phi_n$ and their
reconstructed wedge factors by $\kappa_n$. Writing $\pi_n$ for the
induced representations on $\cH$, define
$\cO_A=(\bigcup_n\pi_n(\cO_{A,n}))''$.
\item Decoding unitaries for $A$ and $A^c$ as in \cref{eq:layerdecoding}, jointly
written $W_{A,n}$ on the ordered logical, pure-ancilla, paired-cut,
complementary-ancilla and complementary-logical factors. After a specified
cofinal relabelling if needed, require
\[
 W_{A,n+1}^*j_nW_{A,n}
 =k_{w,n}\otimes a_{A,n}\otimes t_{\gamma,n}
       \otimes a_{A^c,n}\otimes k_{w^c,n}.
\]
Here $k$ and $a$ append fixed pure vectors and $t_{\gamma,n}$ appends
maximally entangled cut pairs. In the same coordinates, the restrictions
of $\Phi_n$ to the decoded left and right regional operator algebras
are their canonical tensor embeddings (tensoring operators with identity).
The decoded vectors $\xi_{A,n}$ and paired cut vectors are coherent.
The logical, ancilla and cut systems exhaust the displayed limit factors;
there is no additional unaccounted boundary factor. If endpoints are
reassigned, the chosen relabelling unitaries must make both the Hilbert
and operator diagrams commute, not just preserve vector overlaps.
\item Normal unital finite reconstructions $\iota_{A,n}$ obey
\[
 \Phi_n\iota_{A,n}(b)=\iota_{A,n+1}\kappa_n(b).
\]
Their decoded product form extends to normal reconstructions on the weak
closures. Within each required configuration, piece reconstructions are
restrictions of the union reconstruction on the same embedded bulk
factors. All regions use the same $\cH_n,j_n,\Phi_n,V_n$; they are not
independent abstract product representations. Locality and any required
union additivity are imposed on these represented regional algebras.
\end{enumerate}
For an \emph{equivariant} limit, also supply genuine $U_n,v_n$ with
$U_n(g)V_n=V_nv_n(g)$, invariant site-reference vectors, and
\begin{align*}
 U_{n+1}(g)j_n&=j_nU_n(g),&v_{n+1}(g)k_n&=k_nv_n(g),\\
 \Phi_n\Ad U_n(g)&=\Ad U_{n+1}(g)\Phi_n,&
 \kappa_n\Ad v_n(g)&=\Ad v_{n+1}(g)\kappa_n.
\end{align*}
Each $\iota_{A,n}$ is equivariant; the decoded symmetry actions respect
these diagrams, the ancilla reference vectors and the specified cut
representations. These conditions produce $U_gV=Vv_g$ and normal
covariant limiting reconstructions. Spatial split for separated regions
and the concrete ancilla condition \ref{Fp} are additional assumptions;
they are not consequences of this definition's single-region diagrams.
\end{definition}

Let $j_{m,\infty}$ be the canonical isometry from $\cH_m$ into the
inductive limit, and let $\Phi_{m\leftarrow n}$ denote the composition of
operator embeddings from layer $n$ through layer $m$. The intertwining
equations define operators on the dense inductive union by
$\pi_n(x)j_{m,\infty}\psi=j_{m,\infty}\Phi_{m\leftarrow n}(x)\psi$
for $m\ge n$. Unital injective $*$-maps preserve norms, so these extend
to bounded operators. Equivariance then extends from this union to the
weak closures. These are concrete sufficient data for the next
proposition; proving their existence for a region family is a separate
network task.

\begin{proposition}[Algebras in a compatible decoded limit]\label{prop:limitalgebras}
Suppose a region and its complement have a compatible decoded
limit in \cref{def:decodedlimit} and infinitely many cut links of
dimension $q\ge2$. Then
\begin{align}
 \cH&\cong\cH_w\otimes\cK_A\otimes
 L^2(\cR_A,\tau_A)\otimes\cK_{A^c}\otimes\cH_{w^c},
 \label{eq:networkhilbert}\\
 (\cR_A,\tau_A)&=\bigotimes_{b\in\gamma_A}(M_q,\tr),
 \qquad
 \cO_A\cong B(\cH_w\otimes\cK_A)\bo\cR_A.
 \label{eq:networkalgebra}
\end{align}
The complement acts by the right cut algebra and
$B(\cK_{A^c}\otimes\cH_{w^c})$. The residual state is
$\omega_{\xi_A}\otimes\tau_A$.
\end{proposition}
\begin{proof}
Compatibility identifies the directed system of decoded layer
spaces with the products of their logical, ancilla and cut
systems. The logical and ancilla embeddings append specified pure
vectors, giving incomplete tensor products. The local matrix
algebras in a pure-reference incomplete product have weak closure
$B(\cH_w)$ and $B(\cK_A)$, because the local reference projections
decrease strongly to the rank-one global reference projection,
and multiplying it by local operators gives rank-one operators
between a dense set of finite-excitation vectors.

One cut pair $\C^q\otimes\C^q$ with its maximally entangled
vector is the standard representation of $(M_q,\tr)$. Its halves
act by left and right multiplication on $L^2(M_q,\tr)$. The
incomplete product of these paired spaces is therefore
$L^2(\bigotimes_b(M_q,\tr))$. Left and right cut actions are
commutants, and the infinite tracial product is the hyperfinite
$\IIone$ factor \cite{ArakiWoods1968}. Taking the weak closures of the decoded layer
algebras gives \cref{eq:networkhilbert,eq:networkalgebra}.
Passing the fixed layer vectors through the same identifications
gives the residual state.
\end{proof}

This is the mechanism of the bulk/ancilla type I and cut type II
decomposition proved for the infinite-network construction in
\cite[Sec.~3.4, Theorems~1--3]{CGJMS2025}. When both wedge/ancilla sides are
identified as in \cref{eq:networkhilbert}, it also gives
$\cO_A'=\cO_{A^c}$. We apply this conclusion only to regions for
which these joint limiting identifications have been established
or explicitly assumed.

At endpoints grown together, a tile can receive fewer output legs
at one layer than at the preceding one; its ancillary and cut
assignments can change. Thus a literal increasing union of all
finite cut sets is not a substitute for compatibility of their
decoded operator systems. A proof for a region grown alone does
not by itself establish compatibility for every adjacent region
or multi-interval choice. Such endpoint and multi-region claims
remain additional model-verification requirements here.

\subsubsection{Equivariant decoding}\label{app:networks:pushing}

For definiteness, let $u$ be a genuine real unitary representation
of $G$ on $\C^q$, with
$u_g^{\otimes2m}\ket T=\ket T$. The real condition makes the
bond pair invariant under $u_g\otimes u_g$ and avoids alternating
complex-conjugate leg conventions. We do not claim a projective
generalization of the charge-projector statements.

\begin{lemma}[Equivariant tile extension]\label{lem:pushing}
For a split of the invariant perfect tensor into $2m-k$ input
and $k\ge m$ output legs, its normalized isometry $T_0$ satisfies
\[
 u_g^{\otimes k}T_0=T_0u_g^{\otimes(2m-k)}.
\]
There are a genuine representation $a$ on a space of dimension
$q^{2k-2m}$, an invariant unit vector $\xi$, and a unitary $W$
extending $T_0$ such that
\[
 T_0=W(\,\cdot\,\otimes\xi),
 \qquad
 u_g^{\otimes k}W=W(u_g^{\otimes(2m-k)}\otimes a_g).
\]
\end{lemma}
\begin{proof}
Viewing an invariant tensor as a map puts the conjugate
representation on the inputs. Here $u$ is real, giving the first
identity. Put $r=k-m$ and take $a=u^{\otimes2r}$. Its space has
the required dimension and contains an invariant unit vector
$\xi$, the product of $r$ Bell pairs (or the scalar vector if
$r=0$). The output representation is equivalent to
$u^{\otimes(2m-k)}\otimes a$. The image of $T_0$ is one copy of
$u^{\otimes(2m-k)}$, while the subspace
$\cH_{\rm in}\otimes\xi$ is another. Complete reducibility of
finite-group representations identifies their orthogonal
complements equivariantly, extending the prescribed map on that
subspace to the required unitary $W$.
\end{proof}

For the bulk reference construction, assume in addition that $u$ has a
unit invariant vector $\Omega_0$, and choose each bulk site reference in
that invariant subspace. This is an extra requirement on $u$, not a
consequence of invariance of the even-leg tensor.

For the on-site bulk realization, the specified representation can be
constructed from site representations satisfying
$u_s(g)\Omega_s=\Omega_s$. Their product defines
$v_g=\bigotimes_su_s(g)$ on the incomplete tensor product and fixes
every regional reference vector $\Omega_a$. For a finite set of bulk
sites $F$, write $\Omega_{F^c}=\bigotimes_{s\notin F}\Omega_s$ for the
reference vector on its complement. The finite products
$v_g^{(F)}=\bigotimes_{s\in F}u_s(g)\otimes1$ agree with $v_g$ on
a finite excitation vector once $F$ contains its support. They therefore
converge strongly to $v_g$ by density of the finite excitations and
uniform boundedness of the finite products. In particular the group average is the
singlet projection in $B(\cH_b)$, and
\begin{equation}\label{eq:bulksingletdense}
 \cH_b^G=\overline{\bigcup_{F\text{ finite}}
                 \cH_F^G\otimes\Omega_{F^c}}.
\end{equation}
Indeed, averaging the dense subspace of finite excitations gives a dense
subspace of invariant vectors. These are singlets in the chosen
representation. A global singlet can still have nontrivial regional
charge paired with its conjugate outside the region. Invariance of the
local reference vectors will be used where reconstruction requires a
specified invariant reference. It is not a restriction imposed on all
excited code states.

Composing the
equivariant tile maps gives a covariant finite-layer encoding and
greedy reconstruction. Their residual representation has the form
\begin{equation}\label{eq:networkresidual}
 \delta_A(g)=f_g\otimes\bigotimes_{b\in\gamma_A}u_b(g),
 \qquad f_g\xi_A=\xi_A,
\end{equation}
with genuine representations on every factor. In a compatible
equivariant decoded limit the pure-ancilla product defines a
unitary $f_g$ because its factors fix their reference vectors.
On the tracial cut it defines the product \emph{automorphism},
not generally an infinite product unitary in $\cR_A$. Thus
\[
 \theta_g^A=\Ad(f_g)\otimes
       \bigotimes_{b\in\gamma_A}\Ad(u_b(g)).
\]
Under the equivariant-limit hypotheses this is a factor-preserving
realization, stronger than
the intrinsic supported-corner statement of
\cref{lem:RTintrinsic}. If $u_g$ is nonscalar for every $g\ne e$
and the cut is infinite with this constant bond representation,
\cref{eq:divergence} holds and the regional action is outer.

\subsubsection{Several regions and conditional applications}\label{app:networks:status}\label{sec:outer:limits}

At a finite layer, compatible decodings for disjoint regions and
their union can be obtained by performing the pieces' greedy
steps first, using the same tile unitaries, and continuing with
the union's remaining steps. Greedy closure is order independent because
the set reached is the least set closed under the adjoining rule.
The resulting union reconstruction restricts to each piece's
reconstruction. The extra ancillas include those from additional greedy steps and
cut pairs or legs internalized by the union. A directly shared bond
whose two $q$-dimensional halves become internal contributes a fixed
pure Bell vector in a $q^2$-dimensional union ancilla space. Such a
contribution can occur even if no new bulk tile is decoded. All
dimension counts must refer to the same specified reconstruction unitaries. The equivariant extension lemma applies to all these
steps, so the choices can be simultaneously covariant.

To pass these identifications to an infinite configuration, one
still needs compatible embeddings for all relevant regions. In
particular, separated-region split is not a consequence merely
of finite-layer tensor factorization. A frequently used
sufficient route is that the simultaneous decoded representation
agrees, outside finitely many tensor factors, with the product
representation of the pieces. Then a finite-dimensional
modification does not change the normal tensor-product
representation. Finitely many directly shared cut bonds account
for one possible source of such a modification, but a gap may
also induce finite-network correlations. Both must be controlled
before using that route to split.

\begin{proposition}[Conditional network application]\label{prop:networkmodel}
Take a symmetric layered network with the invariant bulk site references
chosen above. For every region and complement used, assume the compatible
equivariant decoded limit of \cref{def:decodedlimit} and its resulting flat
regional reconstruction. For a region $A$, if \cref{eq:divergence} holds on its
specified product cut for every $g\ne e$, then
\cref{prop:charge-algebra,thm:sector} apply to $A$.

For separated pieces $R_i$ and their union $R$, assume the configuration
hypotheses (i)--(iii) of \cref{sec:gap:shared}, including spatial split,
additivity and compatible covariant full reconstructions, and the embedded
ancillary condition \ref{Fp}. Then \cref{prop:gapdecomp} gives the gap
and supported RT decompositions and finite $D,K$. If the union residual
symmetry $\theta^R$ is an outer group action, \cref{thm:gap} applies, and
\cref{prop:pointedrecovery} uses the known invariant reference
$\Omega_c=\bigotimes_{s\in c}\Omega_s$. A sufficient condition for this
union outerness is divergence for every $g\ne e$ on the union's product
cut; alternatively, for each $g\ne e$ it suffices on at least one piece's
product cut. All cuts and actions in these conditions are those identified
by the compatible equivariant limits.
\end{proposition}
\begin{proof}
The compatible paired-cut decomposition gives regional tensor recovery
and flatness, with its infinite-cut form described in
\cref{prop:limitalgebras}.
\Cref{lem:pushing} establishes finite covariance, and
\cref{def:decodedlimit} passes it to the limiting reconstruction. Under
the stated divergence condition, \cref{prop:infinitewall} gives supported,
full residual and regional outerness, supplying the hypotheses of
\cref{prop:charge-algebra,thm:sector}.

For the separated configuration, \cref{prop:gapdecomp} uses (i)--(iii)
and \ref{Fp} to identify the joint residual algebra and prove finiteness.
Divergence on the union's cut gives outerness of $\theta^R$ directly.
For the alternative sufficient condition, the tensor product of the piece
residual actions is outer for each $g\ne e$ by \cref{lem:tensorouter}.
The factorization \cref{eq:gap-action} then forces $\theta_g^R$ to be
outer as well. The hypotheses of \cref{thm:gap} are therefore satisfied.
The product of the
chosen invariant site vectors gives the local reference normalization in
\cref{prop:pointedrecovery}.
\end{proof}

The hypotheses of the conditional application have three sources. At
finite level, perfectness and the covering condition prove the decoding
and ancillary-dimension statements of \cref{lem:decoding}. Covariance and
invariance of the ancillary reference are proved locally by
\cref{lem:pushing}.
\phantomsection\label{para:networkstatus}

Passing to the limit requires the compatible decoded embeddings for the
chosen region. Under those identifications, the pure bulk and ancillary
limits and the tracial cut limit follow by \cref{prop:limitalgebras}, using
the mechanism of \cite{CGJMS2025}. Equivariance of the embeddings preserves
the local covariance and invariant references. Outerness is a further
conclusion only for the specified product action when its cut is infinite
and the trace deficits diverge as in \cref{prop:infinitewall}; finite
covariance alone does not supply it.

For several regions, the family and endpoint conventions must be specified
at once. Only the stated admissible pieces, unions and complements are
used, without asserting general closure or endpoint compatibility.
Multi-interval additivity and duality require simultaneous limiting
algebra identifications, which finite-layer identities alone do not prove.
Spatial split is assumed for the separated configurations where it is
used. A proposed proof based on finitely many shared bonds must also
control the other nonproduct decoded correlations; the bond count alone
is insufficient.

Finally, the reconstruction choices and ancillary factors must be embedded
compatibly. Coordinated finite decodings include bonds internalized by the
union, and their passage to the limit needs simultaneous compatible
embeddings, beyond separate regional constructions. Under flatness,
spatial split and this ancillary compatibility, finite-factor compression
proves finiteness of separated gaps. Finiteness of deep gaps in adjacent
partitions instead requires its own geometric condition; separated split
does not imply it. Finite-level calculations thus establish the local
building blocks, while the simultaneous infinite configuration remains
conditional on these additional identifications. In particular, they do
not establish convergence of finite neutral gap inclusions to an infinite
one.

\subsubsection{An affine Reed--Solomon tensor}\label{app:examples:RS}

The construction of perfect tensors from classical maximum-distance
separable codes is standard \cite[Secs.~3--4]{Raissi2017}. We use
that construction and verify the affine symmetry and representation data
needed for an explicit local nonabelian example. They do not prove the simultaneous
infinite-limit and split hypotheses.

\begin{proposition}[An affine symmetry of a Reed--Solomon tensor]\label{prop:RS}
Let $q\ge7$ be a prime power and $z_1,\ldots,z_6$ distinct points of
$\F_q$. For the evaluation code
\[
 \cC=\{(f(z_1),\ldots,f(z_6)):\deg f<3\},\qquad
 \ket T=q^{-3/2}\sum_{a\in\cC}\ket a,
\]
the tensor $T\in(\C^q)^{\otimes6}$ is perfect and invariant under
$u_g^{\otimes6}$, where
\[
 G=\mathrm{AGL}(1,q),\qquad
 u_{(a,b)}\ket x=\ket{ax+b}\quad(a\ne0).
\]
The real genuine representation $u$ fixes
$\Omega_0=q^{-1/2}\sum_x\ket x$ and decomposes as
$u=\mathbf1\oplus V$, with $V$ irreducible of dimension $q-1$.
The irreducibles of $G$ are $V$ and the $q-1$ characters $\lambda$
pulled back from $\F_q^\times$. Their relevant fusion rule is
\begin{equation}\label{eq:AGLfusion}
 V\otimes V\cong\bigoplus_\lambda\lambda\ \oplus\ (q-2)V.
\end{equation}
For every $g\ne e$, $|\tr u_g|\le1/q$.
\end{proposition}
\begin{proof}
Evaluation on any three positions is a bijection from degree-less-than-three
polynomials to $\F_q^3$. Both halves of any three/three split therefore
label the same $q^3$ codewords bijectively, so the reduced density on
either half is $q^{-3}1$. This proves perfectness. The map $f\mapsto af+b$
permutes the polynomials, proving tensor invariance. The matrices $u_g$
are permutations and fix $\Omega_0$.

The affine action on $\F_q$ is two-transitive. Its commutant on the
permutation representation has dimension two, since an invariant matrix
has one value on the diagonal and one off it. The trivial representation
occurs once, so its orthogonal complement $V$ is irreducible.
The quotient $G/(\F_q,+)$ supplies $q-1$ inequivalent characters;
their squared dimensions together with $\dim(V)^2$ sum to
$(q-1)+(q-1)^2=|G|$, exhausting the irreducibles.

The permutation character is the number of fixed points. Thus
$\chi_V(e)=q-1$, $\chi_V(a,b)=0$ for $a\ne1$, and
$\chi_V(1,b)=-1$ for $b\ne0$. Every $\lambda$ is trivial on translations,
so
\[
 \langle\chi_V^2,\chi_\lambda\rangle
 =\frac{(q-1)^2+(q-1)}{q(q-1)}=1.
\]
The remaining dimension is $(q-1)(q-2)$, proving
\eqref{eq:AGLfusion}. A nonidentity affine map has at most one fixed
point, giving the normalized trace bound.
\end{proof}

On an infinite cut carrying $u$ or $\bar u=u$ on every link, the bound
in \cref{prop:RS} verifies the product-outerness divergence condition.
The reference product over any collection of bulk sites is locally
invariant. Thus these two symmetry requirements have explicit local
realizations; the remaining network hypotheses have the separate
status described in \cref{app:networks}.

For a wedge charge $V$, \cref{thm:sector} gives a diagonal inclusion
of index $(q-1)^2$. The corresponding entropy coefficient is
$\log(q-1)$. For instance, the invariant unit vector in
$V\otimes\bar V$ on two bulk sites on opposite sides of a wedge cut,
with all other sites in $\Omega_0$, has this contribution. This is an
invariant vector in the chosen incomplete-product sector, not a claim
about arbitrary invariant states in other representations.

\begin{example}[One and two gap sites]\label{ex:AGLgap}
Suppose a configuration satisfying the gap hypotheses has exactly $k$
gap sites with representation $v^c=u^{\otimes k}$. For $k=1$,
\[
 v^c=\mathbf1\oplus V,\qquad N'\cap M=\C\oplus\C,
 \qquad\Ind(E_c^0)=q^2.
\]
For $k=2$, \eqref{eq:AGLfusion} gives
\[
 u^{\otimes2}=2\cdot\mathbf1\oplus
       \bigoplus_{\lambda\ne\mathbf1}\lambda\oplus qV,
\]
and hence
\begin{equation}\label{eq:AGLgapcomm}
 N'\cap M\cong M_2(\C)\oplus\C^{q-2}\oplus M_q(\C),
 \qquad\Ind(E_c^0)=q^4.
\end{equation}
Every minimal projection of a character block reduces the inclusion
to index $1$, while every minimal projection of $M_q(\C)$ gives
index $(q-1)^2$. Matrix sizes record multiplicities, not representation
dimensions. The $M_q$ block has multiplicity $q$ and internal dimension
$q-1$.

The reference $\Omega_0^{\otimes k}$ is a known invariant vector and
therefore supplies the reference calibration in \cref{prop:pointedrecovery}.
Without that normalization, replacing $v^c$ by $\lambda_0v^c$ leaves
its adjoint action unchanged. For $k=2$ it moves the multiplicity-two
block from the trivial character to $\lambda_0$; the unlabelled matrix
algebra in \eqref{eq:AGLgapcomm} cannot detect this change.
These charge calculations apply to configurations satisfying the gap
hypotheses.
\end{example}

\subsection{Finite charge reconstruction and comparison with the infinite case}\label{app:finitecomparison}

This appendix gives finite-dimensional statements used in the comparison.
They do not assume, or prove, convergence of finite network inclusions to
the infinite inclusions of \cref{thm:sector,thm:gap}.

\subsubsection{The decoded region and its three charge families}

Fix a finite decoded region, with
$\cH_A\cong\cH_w\otimes\cK_A\otimes\cH_{\gamma_A}$ through a unitary
$W_A$, and $\iota_A(x)=W_A(x\otimes1\otimes1)W_A^*$.
Write $\cL_A=\cK_A\otimes\cH_{\gamma_A}$ and
$\cZ_A=B(\cL_A)$, suppressing $W_A$ in decoded formulas.
For each encoded state, write $D_A$ and $D_w$ for the ordinary-trace
densities of its restrictions to the region and wedge. We assume
\begin{equation}\label{eq:finitecodedensity}
 D_A=D_w\otimes\ket{\xi_A}\bra{\xi_A}
                   \otimes D_\gamma^{-1}1,
 \qquad D_\gamma=\dim\cH_{\gamma_A}.
\end{equation}
In particular, ordinary finite-dimensional entropy is
$S(D_A)=S(D_w)+\log D_\gamma$; the finite cut contribution is
explicit here rather than absorbed into a trace normalization.
The symmetry is a genuine finite-group representation with an on-site
boundary factorization, so $U_g^A\in B(\cH_A)$ is a genuine representation.
The specified wedge representation $v^w$ is genuine, and the chosen
reconstruction is covariant.

To isolate the residual symmetry, remove the reconstructed wedge action
from the regional symmetry unitary and define
$\delta_A(g):=\iota_A(v_g^w)^*U_g^A$. The next lemma shows that this
operator belongs to $\cZ_A$. In the residual coordinates on $\cL_A$, its
unitary representative is denoted $\ell_g^A$.

\begin{lemma}[The finite domain wall]\label{lem:finitewall}
The operators $\delta_A(g)=\iota_A(v_g^w)^*U_g^A$ form a genuine unitary
representation in $\cZ_A$, and
\[
 U_g^A=\iota_A(v_g^w)\delta_A(g),\qquad
 \delta_A(g)=1\otimes\ell_g^A
\]
in decoded coordinates. The two factors commute. If, additionally,
$\ell_g^A=f_g\otimes w_A(g)$, with genuine representations $f,w_A$ and
$f_g\xi_A=\xi_A$, then
\[
 V^*\delta_A(g)V=\tr(w_A(g))1.
\]
\end{lemma}
\begin{proof}
Covariance says that $\iota_A(v_g^w)^*U_g^A$ commutes with
$\iota_A(B(\cH_w))$. Hence $U_g^A=v_g^w\otimes\ell_g^A$ in decoded coordinates.
The representation laws for $U^A$ and $v^w$ give the law for $\ell^A$.
The last identity follows by evaluating the residual state in
\eqref{eq:finitecodedensity}.
\end{proof}

When a complementary reconstruction supplies genuine cut representations
$w_A,w_{A^c}$ and an invariant bond vector $\Phi_\gamma$, we can compare
their cut charges. Write $Q_\phi$ and $Q_{\bar\phi}^{A^c}$ for the
isotypic projections on the two sides, and $r_\phi=\Tr(Q_\phi)/D_\gamma$
for the normalized trace weight on the $A$ side. The next lemma relates this
weight to the pullback of a wall and to code preservation.

\begin{lemma}[Cut pairing and wall overlap]\label{lem:finitecutstats}
For complementary reconstructions with genuine cut representations $w_A,w_{A^c}$
and invariant bond vector $\Phi_\gamma$, let $Q_\phi$ be the cut
isotypic projections and $r_\phi=\Tr(Q_\phi)/D_\gamma$. Then
\[
 (Q_\phi\otimes1)\Phi_\gamma
       =(1\otimes Q_{\bar\phi}^{A^c})\Phi_\gamma.
\]
For the split wall in \cref{lem:finitewall},
\[
 V^*\delta_A(g)V
 =\sum_\phi r_\phi\frac{\chi_\phi(g)}{d_\phi}\,1
 =\prod_{b\in\gamma_A}\tr u_b(g)\,1
\]
when $w_A=\bigotimes_bu_b$. This wall preserves the code subspace exactly
when $w_A(g)$ is scalar; for a product wall this is equivalent to every
$u_b(g)$ being scalar.
\end{lemma}
\begin{proof}
In Schmidt coordinates, $(x\otimes1)\Phi_\gamma=(1\otimes x^T)\Phi_\gamma$
and invariance gives $w_{A^c}(g)=\overline{w_A(g)}$. Character averaging
then pairs conjugate isotypic components. The overlap follows from the
normalized trace, first decomposed by irreducibles and then factorized
by links. If the wall preserves the code, its pullback is the displayed
scalar times the identity and must preserve norms, so $|\tr w_A(g)|=1$.
For a unitary matrix this holds exactly when it is scalar. Conversely a
scalar cut action and fixed ancilla vector preserve every code vector.
For a tensor product the modulus of this trace is a product of numbers
at most one, so equality forces scalarity on every link.
\end{proof}

Let $P_\tau^A$ be the isotypic projections of $U^A$, $P_\pi$ those of
$v^w$, and $\widehat Q_\rho$ those of the \emph{whole wall} $\ell^A$.
When the extra split $\ell^A=f\otimes w_A$ is supplied, let $Q_\phi$ be
the cut isotypic projections of $w_A$, and $F_\alpha$ the ancilla
isotypic projections of $f$. Only $P_\tau^A$ is automatically central
in the full neutral regional algebra $\cO_A^G$. Write
$\cH_{\gamma_A}=\bigoplus_\phi\cL_\phi^\gamma\otimes V_\phi$ for
the cut decomposition, with normalized ranks
$r_\phi=\dim(\cL_\phi^\gamma)d_\phi/D_\gamma$.

\begin{proposition}[Finite fusion and compression to the code]\label{prop:finiteflux}
Under the additional split above,
\[
 P_\tau^A\iota_A(P_\pi)F_\alpha Q_\phi=0
 \quad\hbox{unless }\tau\prec\pi\otimes\alpha\otimes\phi.
\]
On code vectors $F_{\mathbf1}V=V$ and
$\widehat Q_\phi V=Q_\phi V$, so on the code the product vanishes unless $\tau\prec\pi\otimes\phi$. In the trivial regional sector
this requires $\phi=\bar\pi$. With
$N_{\pi\phi}^\tau=\dim\Hom_G(V_\tau,V_\pi\otimes V_\phi)$,
the bulk compression is
\begin{equation}\label{eq:finite-fusion-compression}
 V^*P_\tau^A\iota_A(P_\pi)Q_\phi V
 =r_\phi\frac{N_{\pi\phi}^\tau d_\tau}{d_\pi d_\phi}\,P_\pi .
\end{equation}
\end{proposition}
\begin{proof}
The regional representation is $v^w\otimes f\otimes w_A$, so its
isotypic decomposition gives the selection rule. The fixed ancilla reference gives the two code-support identities.
Compression evaluates the cut factor in its normalized trace.
On $V_\pi\otimes V_\phi$ the partial trace over $V_\phi$ of the
$\tau$-isotypic projection commutes with $\pi(G)$, so it is scalar
by Schur's lemma. Its trace is the rank $N_{\pi\phi}^\tau d_\tau$,
giving the scalar $N_{\pi\phi}^\tau d_\tau/d_\pi$. The normalized
trace on the cut supplies the remaining factor $r_\phi/d_\phi$.
\end{proof}

\begin{corollary}[Plancherel weights and total charge]\label{cor:finiteforgetting}
If $r_\phi=d_\phi^2/|G|$ for every $\phi$, the regional charge
projections have scalar bulk compressions,
\[
 V^*P_\tau^A V=\frac{d_\tau^2}{|G|}\,1.
\]
\end{corollary}
\begin{proof}
Sum \eqref{eq:finite-fusion-compression} over $\pi$ and $\phi$, using $\sum_\pi P_\pi=1$ and Frobenius reciprocity,
$\sum_\phi N_{\pi\phi}^\tau d_\phi
=\sum_\phi N_{\bar\pi\tau}^\phi d_\phi=d_\pi d_\tau$.
\end{proof}
For a $\Z_2$ cut with an $X$-carrying maximally mixed link,
both regional parity projections compress to $\tfrac12 1$.
The reconstructed wedge projections satisfy $\iota_A(P_\pi)V=VP_\pi$.

There is also an exact finite centrality test. Write
$\cL_A=\bigoplus_\rho\cL_\rho\otimes V_\rho$ for the whole-wall
representation, so $\cL_\rho$ is its multiplicity space; the wedge
multiplicity spaces $\cH_\pi$ are as in \cref{sec:charge}. The total-charge
multiplicity space for $\tau$ is
\[
 \cH_{A,\tau}\cong\bigoplus_{\pi,\rho}
 \cH_\pi\otimes\cL_\rho\otimes\Hom_G(V_\tau,V_\pi\otimes V_\rho).
\]
Since $\cO_A^G=\bigoplus_\tau B(\cH_{A,\tau})\otimes1_{V_\tau}$,
$\iota_A(P_\pi)$ is central precisely when, for each $\tau$, either
all nonzero summands carry that wedge label or none does. This is a
scalar-on-each-multiplicity-space criterion, not a criterion that tensor
products of irreducibles be irreducible. The two-qubit example in the
main text already distinguishes these assertions.

For a constant cut representation $u$ with
$\eta=\max_{g\ne e}|\tr u_g|<1$, the finite character formula gives
\begin{equation}\label{eq:finiteplanrate}
 \left|r_\phi(n)-\frac{d_\phi^2}{|G|}\right|
 \le\frac{d_\phi^2(|G|-1)}{|G|}\eta^n.
\end{equation}
Indeed $r_\phi(n)=d_\phi|G|^{-1}\sum_g\overline{\chi_\phi(g)}
(\tr u_g)^n$ and $|\chi_\phi(g)|\le d_\phi$. This estimates the normalized ranks of the finite-cut projections.
The weak operator limit in
\cref{prop:plancherel} takes place in its specified product algebra.

\subsubsection{The finite relative commutant}

\begin{proposition}[The finite relative commutant]\label{prop:finiterelcomm}
Decompose $\cL_A=\bigoplus_\rho\cL_\rho\otimes V_\rho$ under
$\ell^A$. Then, omitting zero multiplicities,
\begin{equation}\label{eq:finiterelcomm}
 X_A:=\big(\iota_A(\cB_w^G)\vee\cZ_A^G\big)'\cap\cO_A^G
 \cong\bigoplus_{\pi:\cH_\pi\ne0}
       \bigoplus_{\rho:\cL_\rho\ne0}\ \bigoplus_\tau
           M_{N_{\pi\rho}^\tau}(\C).
\end{equation}
Its centre is generated by the nonzero products
$\iota_A(P_\pi)\widehat Q_\rho P_\tau^A$.
\end{proposition}
\begin{proof}
Commutation with the neutral wedge algebra removes its multiplicity
spaces. Commutation with $\cZ_A^G=\ell^A(G)'$ then restricts the
residual coefficients to $\ell^A(G)''$.
In the $(\pi,\rho)$ block this leaves $B(V_\pi\otimes V_\rho)$.
Its invariant algebra is the commutant of $\pi\otimes\rho$,
namely $\bigoplus_\tau M_{N_{\pi\rho}^\tau}(\C)\otimes1_{V_\tau}$.
The displayed products select its central blocks.
\end{proof}

The contrast with \cref{prop:charge-algebra} occurs at one step of the proof.
Here commutation with $\cZ_A^G$ leaves $\ell^A(G)''$, whereas an outer
residual action leaves only scalars. The finite relative commutant can
therefore retain wall and total-charge information in addition to wedge
charge.

Consequently $X_A$ contains whole-wall charge, not necessarily cut charge.
For a specified $\phi$, the exact criterion is
\begin{equation}\label{eq:fluxmembership}
 Q_\phi\in X_A
 \quad\Longleftrightarrow\quad
 \widehat Q_\rho Q_\phi\in\{0,\widehat Q_\rho\}
 \quad\hbox{for every occurring }\rho.
\end{equation}
Indeed $Q_\phi$ is neutral and commutes with the wedge, so membership
means $Q_\phi\in\ell^A(G)''$. Since it also commutes with $\ell^A(G)$,
it must be a sum of whole-wall central projections. Charged ancillas
can violate this criterion. For example, if $f(s)=X\otimes X$ and
$w_A(s)=X$, either wall-parity block contains both cut parities.
Nevertheless $Q_\phi q_A=\widehat Q_\phi q_A$ on the residual-state
support.

For a wedge charge $\pi$, the smaller algebra of the finite diagonal inclusion is
$\bigoplus_\rho B(\cL_\rho)$ and its larger algebra is
\[
 \bigoplus_\tau B\left(
       \bigoplus_\rho\cL_\rho\otimes\C^{N_{\pi\rho}^\tau}
                         \right).
\]
Its inclusion matrix is the fusion matrix
$(N_{\pi\rho}^\tau)$ restricted to occurring residual inputs.
These algebras generally have centres; this is not the irreducible
factor inclusion in \cref{thm:sector}. Likewise the finite analogue of
the gap relative commutant is
\[
 (B(\cL_A)^G\otimes1)'\cap
       (B(\cL_A)\otimes B(\cH_c))^G
 =\big(\ell^A(G)''\otimes B(\cH_c)\big)^G.
\]
For residual and gap representations both $\mathbf1\oplus\mathrm{sgn}$
of $\Z_2$, this is $\C^4$, whereas an outer residual action gives
$B(\cH_c)^G=\C^2$. A finite-dimensional gap alone does not make these
relative commutants unchanged in an infinite model.

The finite inclusion matrix lets us compare its size with the internal
charge dimension $d_\pi$. For fixed $\pi$, let
$\Lambda_{\rho\tau}=N_{\pi\rho}^{\tau}$, with rows restricted to the
whole-wall charges that occur. The norm below is the operator norm between
the Euclidean coefficient spaces for these row and column labels.

\begin{proposition}[Finite fusion-matrix estimate]\label{prop:finitefusionnorm}
Let $\Lambda_{\rho\tau}=N_{\pi\rho}^{\tau}$, with rows restricted to
occurring whole-wall charges. Its operator norm on Euclidean coefficient
spaces is at most $d_\pi$. Equality holds if every irreducible occurs
as a wall charge; full occurrence is sufficient, not necessary.
\end{proposition}
\begin{proof}
For the full nonnegative matrix, dimension counting and Frobenius
reciprocity give $\Lambda d=d_\pi d$ and
$\Lambda^T d=d_\pi d$, with $d=(d_\rho)_\rho>0$.
Weighted Cauchy--Schwarz yields
\[
 \sum_\rho\left|\sum_\tau\Lambda_{\rho\tau}x_\tau\right|^2
 \le\sum_\rho d_\pi d_\rho
              \sum_\tau\Lambda_{\rho\tau}\frac{|x_\tau|^2}{d_\tau}
 =d_\pi^2\sum_\tau|x_\tau|^2.
\]
Equality on the positive dimension vector proves the full norm formula.
Deleting rows and zero output columns cannot increase norm.
\end{proof}

For $S_3$, wedge charge $\pi=\mathbf2$ and wall charges
$\{\mathbf1,\mathbf2\}$, the restricted matrix is
$\left(\begin{smallmatrix}0&0&1\\1&1&1\end{smallmatrix}\right)$,
with columns $\mathbf1,\mathrm{sgn},\mathbf2$. Its norm is
$\sqrt{2+\sqrt2}<2$. Missing a charge need not always make the norm
strictly smaller. For a one-dimensional $\pi$, a nonempty restriction
of the permutation fusion matrix still has norm $1$. These finite
multi-matrix algebras have centres; the estimate is not an identification
with a specified infinite-factor expectation index.

\subsubsection{Two different charge contributions to entropy}

The cut multiplicities determine an entropy decomposition fixed by the code.
Write $n_\phi=\dim\cL_\phi^\gamma$ and retain the tracial weights
$r_\phi=n_\phi d_\phi/D_\gamma$, omitting blocks of zero multiplicity.
We compare this fixed cut contribution with the state-dependent wedge
contribution.

\begin{proposition}[Finite cut and wedge entropy]\label{prop:finiteentropy}
Let $n_\phi=\dim\cL_\phi^\gamma$ and
$r_\phi=n_\phi d_\phi/D_\gamma$, omitting zero blocks. Then
\begin{equation}\label{eq:finitecutentropy}
 \log D_\gamma
 =H(r)+\sum_\phi r_\phi\log d_\phi
       +\sum_\phi r_\phi\log n_\phi.
\end{equation}
For an invariant wedge density $D_w$, set $t_\pi=\Tr(D_wP_\pi)$.
The ordinary boundary entropy is
\[
 S(D_A)=S_{\alg}(D_w;\cB_w^G)
           +\sum_\pi t_\pi\log d_\pi+\log D_\gamma.
\]
\end{proposition}
\begin{proof}
The maximally mixed cut density has blocks
$r_\phi(1_{n_\phi}/n_\phi)\otimes(1_{d_\phi}/d_\phi)$.
The entropy of this direct sum gives \cref{eq:finitecutentropy}.
Regional reconstruction gives $S(D_A)=S(D_w)+\log D_\gamma$, and the invariant-density decomposition in \cref{sec:wedge-entropy} gives the second identity.
\end{proof}

The three terms are the direct-sum entropy $H(r)$, the internal
representation contribution, and the entropy within its multiplicity
spaces. The cut weights $r_\phi$ and all three terms in
\cref{eq:finitecutentropy} are fixed by the code. In contrast,
$\sum_\pi t_\pi\log d_\pi$ depends on the bulk state. Their common
representation-theoretic form does not identify the two charges.
The trace-normalized infinite formula retains the wedge term; we make
no regulator-independent subtraction claim for the cut term.

\subsection{Worked finite examples}\label{app:examples}

The following examples distinguish reconstructed wedge charge, cut
charge and total regional charge in finite codes.

\subsubsection{Reconstruction in a two-tile \texorpdfstring{$\Z_2$}{Z2} code}\label{app:examples:Z2}

\begin{example}[Two perfect tiles with one shared bond]\label{ex:twotile}
Take two six-leg perfect tensors obtained from the $[[5,1,3]]$ code,
with the logical convention $\ket{1_L}=X^{\otimes5}\ket{0_L}$.
Their purified tensors are invariant under $X^{\otimes6}$. Joining
one leg from each leaves two bulk qubits and eight boundary qubits.
Let $A$ consist of the four boundary legs of the first tile.
Perfectness and \cref{lem:pushing} give
\[
 W_A:\C^2_{b_1}\otimes\C^4_{\mathrm{anc}}\otimes\C^2_{\mathrm{cut}}
       \longrightarrow(\C^2)^{\otimes4},\qquad
 X^{\otimes4}W_A=W_A(X\otimes(X\otimes X)\otimes X).
\]
Choose a Bell vector $\xi_A$ in the four-dimensional ancilla space.
It is invariant, but the ancilla representation has both parities.
The corresponding formulas are
\[
 \delta_A(s)=W_A(1\otimes X\otimes X\otimes X)W_A^*,\qquad
 Q_\pm=W_A(1\otimes1_4\otimes(1\pm X)/2)W_A^*.
\]
Here \cref{cor:finiteforgetting} gives $V^*P_\pm^A V=\tfrac12 1$
for the regional parity projections. The reconstructed wedge parity
acts on the code as $X_{b_1}$.

The whole-wall representation has both parities. Since all $\Z_2$
fusion multiplicities equal one, \cref{prop:finiterelcomm} gives
$X_A\cong\C^4$, indexed by wedge and wall parity. The cut projection
$Q_+$ is not in this relative commutant. Either wall-parity block contains
both cut parities because the ancilla can compensate. On reference
support cut and whole-wall projections agree. The neutral boundary
operator $W_A(Z_{b_1}\otimes1_4\otimes Z_{\mathrm{cut}})W_A^*$ changes
wedge and cut parity together but has zero bulk pullback, illustrating
\cref{eq:zero-pullback}. Finally $S(D_A)=S(D_{b_1})+\log2$.
These conclusions follow directly from the reconstruction.
\end{example}

On an identified infinite cut carrying $X$ on every link,
$\tr X=0$ verifies \cref{eq:divergence}, and
$Q_\pm^{(n)}\to\tfrac12q_A$ weakly. This supplies the product
outer-action input, not a complete infinite two-region realization.

\subsubsection{\texorpdfstring{$S_3$}{S3} cut multiplicities and fusion}

\begin{example}[Permutation cut links]\label{ex:S3cut}
Let each link carry the permutation representation
$u=\mathbf1\oplus\mathbf2$ of $S_3$ on $\C^3$.
Its character on the identity, transpositions and three-cycles is
$(3,1,0)$, with class sizes $(1,3,2)$. Character inner products for
$n\ge1$ give the multiplicities
\[
 n_{\mathbf1}=\frac{3^n+3}{6},\qquad
 n_{\mathrm{sgn}}=\frac{3^n-3}{6},\qquad
 n_{\mathbf2}=3^{n-1}.
\]
At one link the cut contains $\mathbf1$ and $\mathbf2$, each with
multiplicity one. Fusing this cut with a wedge carrying $\mathbf2$
gives $\mathbf2\otimes(\mathbf1\oplus\mathbf2)
\cong\mathbf1\oplus\mathrm{sgn}\oplus2\,\mathbf2$.
At two links the sign representation first appears in the cut itself.
The restricted fusion norm in \cref{prop:finitefusionnorm} quantifies
the missing sign block at that length. This is finite representation
arithmetic for the specified cut representation.
\end{example}

\section{Aspects of charge reconstruction for multiple regions}\label{sec:gap}

We will now compare the recovery of separate
boundary regions with recovery of their union. Two separated boundary regions may individually
recover a wedge near the boundary, while their union recovers a larger bulk region containing the initial wedges along with a shared gap accessible only to the union. Operators in the bulk gap algebra commute with the operators reconstructed from the individual wedges.

The question addressed here is how this extra jointly accessible system within the union appears in the boundary algebras already associated with the separate regions. Each individual region contains observables corresponding to its wedge reconstruction. Along with the residual observables, these generate the full algebra for the individual region. We will show, under the assumption of a compatible recovery and a spatial split property, that the joint
residual algebra contains the logical gap algebra as a tensor factor.

A central idea of this paper has been the structure of charged operators encoded in the boundary. An observer with access to the joint reconstruction can measure the charge of the gap region by reconstructing its bulk charge projections. Taking neutral observables associated to this gap region selects an inclusion which records the gap's representation multiplicities and representation (internal) dimensions. We can then identify the actual charge values with the group action on charged operators.

We first establish that selected inclusion, then identify the gap
representations using the charged data and a reference of known charge.
Finally, we relate the gap inclusion to the mutual information between
the boundary regions. Throughout, split, compatible full
reconstructions, symmetry and ancillary embeddings are local assumptions
about the particular configuration. Single-region recovery, flatness and
the product-cut criterion of \cref{prop:infinitewall} do not supply them automatically.

\subsection{The gap inside the residual algebras}\label{sec:gap:shared}

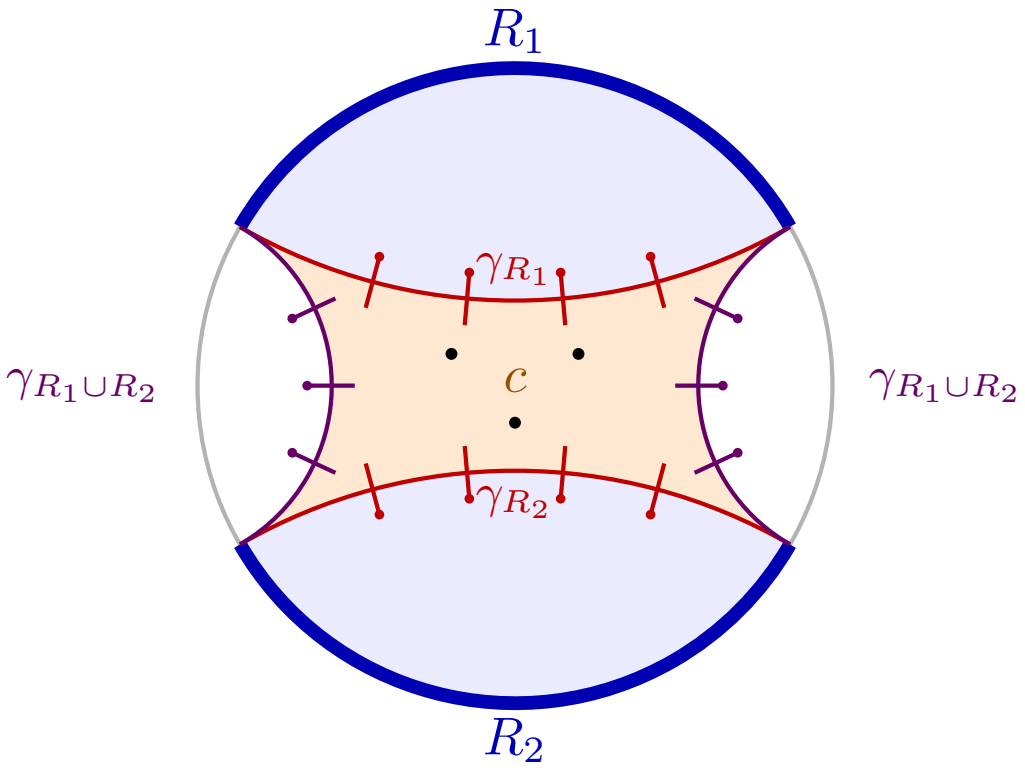
\begin{figure}[htbp]
\centering
\begin{tikzpicture}[scale=0.70,>=Stealth,font=\small]
  \fill[blue!8] (2.598,1.5) arc (30:150:3) arc (-120:-60:5.196) -- cycle;
  \fill[blue!8] (-2.598,-1.5) arc (210:330:3) arc (60:120:5.196) -- cycle;
  \fill[orange!18] (2.598,1.5) arc (-60:-120:5.196) arc (60:-60:1.732) arc (120:60:5.196) arc (240:120:1.732) -- cycle;
  \draw[thick,gray!60] (0,0) circle (3);
  \draw[line width=2.6pt,blue!70!black] (2.598,1.5) arc (30:150:3);
  \draw[line width=2.6pt,blue!70!black] (-2.598,-1.5) arc (210:330:3);
  \node[blue!70!black] at (0,3.35) {$R_1$};
  \node[blue!70!black] at (0,-3.35) {$R_2$};
  \draw[thick,red!75!black] (2.598,1.5) arc (-60:-120:5.196);
  \draw[thick,red!75!black] (-2.598,-1.5) arc (120:60:5.196);
  \node[red!75!black,font=\footnotesize] at (0,1.1) {$\gamma_{R_1}$};
  \node[red!75!black,font=\footnotesize] at (0,-1.1) {$\gamma_{R_2}$};
  \draw[thick,violet!80!black] (-2.598,1.5) arc (60:-60:1.732);
  \draw[thick,violet!80!black] (2.598,-1.5) arc (240:120:1.732);
  \node[violet!80!black,font=\footnotesize,align=center,anchor=east] at (-3.15,0) {$\gamma_{R_1\cup R_2}$};
  \node[violet!80!black,font=\footnotesize,align=center,anchor=west] at (3.15,0) {$\gamma_{R_1\cup R_2}$};
  \foreach \t in {-75,-85,-95,-105} {
    \draw[red!75!black,thick] ([shift={(0,6)}]\t:4.95) -- ([shift={(0,6)}]\t:5.45);
    \fill[red!75!black] ([shift={(0,6)}]\t:4.95) circle (1.3pt);
  }
  \foreach \t in {75,85,95,105} {
    \draw[red!75!black,thick] ([shift={(0,-6)}]\t:4.95) -- ([shift={(0,-6)}]\t:5.45);
    \fill[red!75!black] ([shift={(0,-6)}]\t:4.95) circle (1.3pt);
  }
  \foreach \t in {-25,0,25} {
    \draw[violet!80!black,thick] ([shift={(-3.464,0)}]\t:1.5) -- ([shift={(-3.464,0)}]\t:1.95);
    \fill[violet!80!black] ([shift={(-3.464,0)}]\t:1.5) circle (1.3pt);
    \draw[violet!80!black,thick] ([shift={(3.464,0)}]\t+180:1.5) -- ([shift={(3.464,0)}]\t+180:1.95);
    \fill[violet!80!black] ([shift={(3.464,0)}]\t+180:1.5) circle (1.3pt);
  }
  \foreach \p in {(-0.6,0.3),(0.6,0.3),(0,-0.35)} { \fill[black] \p circle (1.6pt); }
  \node[orange!60!black] at (0,0.05) {$c$};
\end{tikzpicture}
\caption{A schematic connected configuration. The union of the boundary
pieces $R_1,R_2$ reconstructs their individual wedges (blue) and an
additional bulk gap $c$ (orange). The cut of the union (violet) differs
from the cuts of the pieces (red). Under the configuration assumptions,
\cref{prop:gapdecomp} identifies the gap algebra inside the joint residual
algebra. The picture illustrates the region relation; admissibility and
split for a specified network are separate hypotheses.}
\label{fig:twointerval}
\end{figure}

Consider two separated boundary intervals whose union has a larger
entanglement wedge than the union of their individual wedges, as in
\cref{fig:twointerval}. Reconstructing from the intervals together can
expose bulk operators inaccessible to either piece separately. More generally, fix
finitely many pairwise separated pieces $R_1,\ldots,R_n$, and write
$R=\bigcup_iR_i$, $w_i=\EW(R_i)$ and $w=\EW(R)$. The additional
bulk region is their jointly accessible gap.

\begin{definition}[Jointly accessible gap]\label{def:gap}
The gap of the configuration is
\[
 c=\EW(R)\setminus\bigcup_i\EW(R_i).
\]
An empty gap has the trivial Hilbert space $\cH_c=\C$. We call the
configuration connected when the gap is nonempty. For a partition of the
entire boundary the remaining region is called a deep gap.
\end{definition}

To interpret this set difference as an additional logical subsystem, the
individual wedges must be disjoint subsets of the union wedge. In the
pure-reference representation of \cref{sec:codes:net}, the sitewise tensor
product then gives the factorization below. It associates the type I logical algebra
$\cB_c=B(\cH_c)$ with the gap, with identities on the other bulk
factors understood. \Cref{app:gap-support} treats adjacent
full-boundary partitions, for which the separated split hypothesis need
not hold.

Each piece and the union have the regional tensor structure and
factorizing encoded states of \cref{sec:codes}. These local recovery data
are supplemented by three assumptions about their relative placement.
\begin{enumerate}[label=(\roman*)]
\item The pieces are spatially split and additive on the union:
\[
 \cO_R=\bigvee_i\cO_{R_i}\cong\bo_i\cO_{R_i},
\]
where multiplication of commuting operators induces the identification.
This permits us to treat the observables available on separate pieces as
a spatial tensor product. Local commutativity alone does not give this
normal tensor-product identification, particularly for adjacent pieces.
\item The reconstructed wedges $w_i$ are pairwise disjoint subsets of $w$.
The pure-reference representation then gives
\[
 \cH_w=\Big(\bigotimes_i\cH_{w_i}\Big)\otimes\cH_c.
\]
This isolates the logical subsystem on which gap observables act without
acting on the individual wedges. The configuration assumption concerns how
the piece wedges lie inside the union wedge and remain disjoint from one another.
\item The full reconstruction choices agree on each piece's wedge, meaning that
$\iota_R|_{\cB_{w_i}}=\iota_{R_i}$. When symmetry is used, the
choices are covariant and the specified genuine bulk representations
factor over $w_1,\ldots,w_n,c$.
Thus recovering a wedge operator through its piece or through the union
gives the same full boundary representative. This agreement permits a
common commutant calculation and separates the gap action from the wedge
actions; agreement only on the code or on separate supports would not
suffice.
\end{enumerate}
These are configuration assumptions. Their conditional realization in an
infinite network is described in \cref{app:networks}.

The union's reconstruction embeds the logical gap in the boundary,
while the compatible piece reconstructions identify a common image
of their wedges. Write
\[
 \cL_c:=\iota_R(\cB_c)\cong B(\cH_c),
 \qquad F:=\bigvee_i\iota_{R_i}(\cB_{w_i}).
\]
The letter $\cL$ emphasizes that this is a logical algebra; ancillary
algebras will retain the letter $\cF$. For an empty gap $\cL_c=\C$.
To ask where this extra logical system sits, collect the residual
observables commuting with the individually reconstructed wedges,
\[
 \cD_c:=\bigvee_i\cZ_{R_i}\cong\bo_i\cZ_{R_i}.
\]
This is a concrete joint algebra in $\cO_R$, not a new choice of
abstract factor. Each $\cZ_{R_i}$ commutes with its own wedge by
definition and with the other wedges by boundary locality. Their joint algebra
therefore describes the degrees of freedom outside the individually
reconstructed wedges. Since the union recovers more than those wedges,
its logical gap should be visible in this joint residual algebra.

There are two ways to test that expectation. Reconstructing piece by piece,
the operators commuting with all of $F$ are the joint residual
observables. Reconstructing the union instead, the same commutation condition
leaves both its logical gap and its residual algebra $\cZ_R$. The
proposition below compares these descriptions, first for the full residual
algebras and then for their RT supports. For a normal bulk state $\rho$,
write $\rho_c:=\rho|_{\cB_c}$, and use the same symbol for its transport
to $\cL_c$ by $\iota_R$. The state $\rho_c$ can vary with the bulk input, whereas the union
residual state $\chi_R$ remains fixed by the code.
Here and below a state restriction is a normal linear functional; it is
represented by a density operator only after a trace convention has been
chosen.

To compare the same recovery on the RT factors, recall
flatness from \cref{def:flat}. For each relevant region $X$ a specified
flat realization has
\[
 \cZ_X\cong\cF_X\bo\cR_X,\qquad
 \cF_X=B(\cK_X),\qquad
 \chi_X=\omega_{\xi_X}\otimes\tau_X,\qquad
 \cR_X^{\mathrm s}=q_X\cZ_Xq_X,
 \quad q_X=\supp\chi_X.
\]
The ancillary vector $\xi_X$ is pure and fixed. The normalized trace
$\tau_X$ describes the regional halves of maximally entangled cut
pairs. It is a normalized matrix trace for a finite cut and the normalized
trace of the type $\IIone$ RT factor in the infinite setting. Compression
to $q_X$ fixes the ancillary reference vector and retains the tracial
RT algebra, as in \cref{lem:RTintrinsic}.

Flatness of all the regions separately still does not tell us how their
chosen ancillary factors embed into that of the union. We require the
following additional compatibility of the embedded decompositions.
\begin{enumerate}[label=(F$'$),leftmargin=3em]
\item\label{Fp} The ancillary factors $\cF_{R_i}\subset\cF_R$ are
commuting embedded tensor factors, and
\[
 \cF_R=\Big(\bo_i\cF_{R_i}\Big)\bo\cF_\gap,
 \qquad
 \xi_R=\Big(\bigotimes_i\xi_{R_i}\Big)\otimes\xi_\gap,
\]
where $\cF_\gap=B(\cK_\gap)$ and $\xi_\gap$ is a unit vector.
\end{enumerate}
The additional $\cF_\gap$ describes pure ancillary directions in the
union's reconstruction. It is distinct from $\cL_c$, whose state is the
freely variable logical gap state. Abstract isomorphisms of RT factors
do not establish (F$'$), which concerns their chosen embeddings and
reference vectors.

Let $Q:=\prod_iq_{R_i}$, and write $D:=\dim\cH_c$ and
$K:=\dim\cK_\gap$. The projections in this product commute in
$\cD_c$. Compression by $Q$ fixes the piece reference vectors, but
leaves every direction of the extra gap ancilla. Compression by the
union support $q_R$ also fixes $\xi_\gap$; these are different
operations. When $D$ and $K$ are finite, $\tr_c$ and $\tr_\gap$ denote the
normalized matrix traces on the logical gap and extra ancillary factors,
respectively. The next proposition proves their finiteness under these
hypotheses.

\begin{proposition}[Gap decomposition]\label{prop:gapdecomp}
Under the three configuration assumptions and regional tensor recovery,
the concrete joint residual algebra satisfies
\begin{equation}\label{eq:gap-residual}
 \cD_c=\cL_c\vee\cZ_R\cong\cZ_R\bo\cL_c.
\end{equation}
Every normal code state restricts to this algebra as
$\chi_R\otimes\rho_c$, with $\rho_c$ as defined above.

If the regions are flat and \ref{Fp} holds, compression by $Q$ gives
a trace-preserving isomorphism
\begin{equation}\label{eq:gap-RT}
 \bo_i(\cR_{R_i}^{\mathrm s},\tau_{R_i})
 \cong(\cL_c,\tr_c)\bo(\cF_\gap,\tr_\gap)\bo(\cR_R,\tau_R).
\end{equation}
In particular $D$ and $K$ are finite. The rightmost factor is the RT
factor of the specified flat realization, with the support-corner
interpretation just described.
\end{proposition}
\begin{proof}
Compute $F'\cap\cO_R$ in two ways. Split and regional recovery give
\[
 \cO_R\cong\bo_i\big(\cB_{w_i}\bo\cZ_{R_i}\big),
 \qquad F'\cap\cO_R=\bo_i\cZ_{R_i}.
\]
Compatibility with the reconstruction on the union instead gives
$\iota_R(\cB_w)=F\bo\cL_c$ and
$\cO_R=F\bo\cL_c\bo\cZ_R$. Its relative commutant of $F$ is
$\cL_c\bo\cZ_R$. The state assertion is the factorizing pullback of
$R$, restricted to this relative commutant.

For the second assertion let $Q=\prod_iq_{R_i}$. The product is defined in
the joint residual algebra, since its factors commute. By the support-corner
identification of \cref{lem:RTintrinsic},
\[
 Q\cD_cQ\cong\bo_i\cR_{R_i}^{\mathrm s}.
\]
On the other side of \cref{eq:gap-residual}, condition \ref{Fp} identifies
$Q$ with the product rank-one support on $\bo_i\cF_{R_i}$, tensored with
the identity on $\cL_c\bo\cF_\gap\bo\cR_R$. Hence
\[
 Q\cD_cQ\cong\cL_c\bo\cF_\gap\bo\cR_R.
\]
The left side is a finite factor. A unital type I subfactor of a finite
algebra cannot contain a nonunitary isometry; thus both displayed type I
factors are finite dimensional. The unique normalized trace is then
$\tr_c\otimes\tr_\gap\otimes\tau_R$, proving \cref{eq:gap-RT}.
\end{proof}

The first identity locates an actual reconstructed bulk algebra in the
joint residual algebra without using flatness. In the two-region picture,
observables of the gap $c$ (orange) commute with the two reconstructed
wedges (blue) and remain accessible to the union. The state formula shows that the gap state varies with the bulk input,
whereas $\chi_R$ is fixed.

The supported RT decomposition has three factors: the logical gap, the
ancillary directions left after fixing the piece references, and the
union's RT cut. Its units are the appropriate support projections, so it
is an isomorphism of compressed algebras, not an equality of differently
unital corners. The normalized traces describe these finite factors; the
physical state on $\cF_\gap$ is instead the pure state
$\omega_{\xi_\gap}$.

The finiteness argument uses the
finite joint supported RT algebra. A unital infinite type I factor would contain
a nonunitary isometry, which a finite factor cannot admit. Thus this is
a conditional conclusion about $D$ and $K$ under split, compatible
recovery, flatness and \ref{Fp}, rather than a general bound on geometric
gaps. Adjacent deep gaps do not fall under this argument.

Under a covariant compatible choice the symmetry preserves $\cL_c$ and
$\cZ_R$, so
\begin{equation}\label{eq:gap-action}
 \sigma_g|_{\cD_c}=\theta^R_g\otimes\Ad(v_g^c).
\end{equation}
The first action in this tensor product transforms union residual
observables; the second conjugates the reconstructed logical gap
operators by their specified bulk symmetry. This describes one joint
action on $\cD_c$. It does not supply independently available unitary
implementers on sharp boundary pieces.

To apply outer fixed-point theory, we need a further condition on the
residual symmetry.
Assume also that the residual algebras $\cZ_{R_i}$ are factors
(as flatness ensures). If they carry outer group actions, the union action
$\theta^R$ is also an outer group action. Indeed the action on
$\cD_c=\bo_i\cZ_{R_i}$ is their tensor
product and is outer for $g\ne e$ by \cref{lem:tensorouter}; were
$\theta^R_g$ inner, the right side of \cref{eq:gap-action} would be inner.
The tensor product and \cref{eq:gap-residual} also imply that
$\cZ_R$ is a factor. Thus the union's residual outerness follows from that of the pieces in
this configuration, even when the union is not a single boundary interval.

\subsection{The neutral inclusion and its charge blocks}\label{sec:gap:charged}

We have located the gap before imposing neutrality. We now ask what its
presence changes for an observer who compares neutral residual
observables. Assume $1\le D<\infty$, let $G$ be finite, and use
\cref{eq:gap-action} with $\cZ_R$ a factor, an outer group action
$\theta^R$, and the specified genuine unitary representation $v^c$.
The next theorem uses these algebraic hypotheses. Flatness with
\ref{Fp} establishes finiteness, but is not otherwise required.
All algebras have separable predual, as in \cref{sec:decoded}.

There are two different neutral residual algebras to compare:
\[
 N:=\cZ_R^G\otimes1,\qquad M:=\cD_c^G,
 \qquad N\subset M\subset\cD_c.
\]
The algebra $N$ consists of neutral residual observables after the
union has decoded its entire wedge, including the gap. The algebra $M$
consists of jointly neutral residual observables commuting with the
individually reconstructed wedges. It can include a gap transformation contracted with a
compensating residual transformation, even when neither is separately
neutral. The encoding and compatible recovery select this inclusion by
identifying the concrete gap and residual factors. An arbitrary pair of
abstract factors would not specify that physical comparison.

Decompose the gap representation into its isotypic summands:
\[
 \cH_c=\bigoplus_{\pi\in\Irr(G)}\C^{m_\pi}\otimes V_\pi,
 \qquad d_\pi=\dim V_\pi,\qquad D=\sum_\pi m_\pi d_\pi.
\]
The number $m_\pi$ counts copies of charge $\pi$; $d_\pi$ is its
internal dimension. Let $P_{\pi,\mathrm{bulk}}^c$ project onto that
bulk summand, and set
$P_\pi^c:=\iota_R(P_{\pi,\mathrm{bulk}}^c)\in\cL_c$.
Reconstruction gives the action of this projection on the code,
\begin{equation}\label{eq:reconstructed-gap-projection}
 P_\pi^c V=V P_{\pi,\mathrm{bulk}}^c .
\end{equation}
Covariance makes $P_\pi^c$ neutral. Both statements hold before
imposing outerness.

To isolate the gap's neutral structure within this inclusion, consider
$N'\cap M$, whose elements are the jointly neutral operators commuting with every
neutral union-residual observable. Outer fixed-point irreducibility will
force their residual component to be scalar. The remaining operators
act on the gap, where Schur's lemma leaves the multiplicity matrices
$\bigoplus_\pi M_{m_\pi}(\C)$. The relative-commutant calculation in the theorem will identify this
multiplicity algebra and its centre.

The index calculation compares how much matrix information is removed
by averaging over the gap. Define the normalized matrix slice and its
neutral restriction by
\[
 \begin{aligned}
 T&:=\id\otimes\tr_c:\cD_c\longrightarrow\cZ_R,
 &T(z\otimes a)&=z\,\tr_c(a),\\
 E_c^0&:=T|_M:M\longrightarrow N.
 \end{aligned}
\]
We identify $\cZ_R$ with $\cZ_R\otimes1$ when viewing these as
conditional expectations. Equivariance of the trace makes the restricted
range lie in $N$. This faithful expectation traces out the logical gap;
it uses no bulk state. The regional pullback of \cref{eq:regionaltensor}
instead sends \(z\otimes a\) to \(\chi_R(z)a\) on the logical gap.
The proof below compares the matrix trace with group averaging to
compute the index of \(E_c^0\).

For each occurring $\pi$, a minimal projection of its multiplicity
block is
$e=\ket\eta\bra\eta\otimes1_{V_\pi}$ with
$\eta\in\C^{m_\pi}$ a unit vector. Selecting it retains one copy
of the charge representation and removes the repeated-copy redundancy.
The reduced inclusion $Ne\subset eMe$, with $x\mapsto xe$
identifying $N$ with $Ne$, is therefore the gap counterpart of the
diagonal internal-space inclusion in \cref{thm:sector}. The next result gives both its
index and the total index before reduction.

\begin{theorem}[The neutral gap inclusion]\label{thm:gap}
In the encoding-selected setup of \cref{eq:gap-residual,eq:gap-action}, let $G$ be finite and let the
compatible reconstruction identify
$\cD_c=\cZ_R\bo\cL_c$, with $1\le D<\infty$ and action
$\sigma_g|_{\cD_c}=\theta_g^R\otimes\Ad(v_g^c)$.
Assume $\cZ_R$ is a factor with separable predual,
$\theta_g^R$ is outer for every $g\ne e$, and $v^c$ is a genuine
unitary representation on $\cH_c$. Write
$N=\cZ_R^G\otimes1$, $M=\cD_c^G$ and
$E_c^0=(\id\otimes\tr_c)|_M:M\to N$, where $\tr_c$ is the normalized
matrix trace. Decompose $\cH_c=\bigoplus_\pi\C^{m_\pi}\otimes V_\pi$,
with $d_\pi=\dim V_\pi$, and let $P_\pi^c\in\cL_c$ be the reconstructed
projection onto that bulk charge summand. Then:
\begin{enumerate}[label=(\alph*)]
\item\label{claim:gapcomm}
$N$ and $M$ are factors and
\[
 N'\cap M=1\otimes\cL_c^G
 \cong\bigoplus_{\pi:m_\pi>0}M_{m_\pi}(\C).
\]
The gap-charge projections $P_\pi^c$ are central in $N'\cap M$.
\item\label{claim:gapindex}
The expectation $E_c^0:M\to N$ has
$\Ind(E_c^0)=[M:N]_0=D^2$ and is the unique minimal faithful normal
expectation. For a minimal projection $e$ in a $\pi$ block of
$N'\cap M$, the reduced inclusion $Ne\subset eMe$, identifying
$Ne$ with $N$, is the irreducible diagonal internal-space inclusion
of index $d_\pi^2$, with its unique expectation.
Consequently the bare inclusion determines, block by block, unlabelled
pairs $(m_\pi,d_\pi)$.
\end{enumerate}
\end{theorem}

\begin{proof}
The action on $\cD_c$ is outer by \cref{lem:tensorouter}, since its
residual tensor factor is outer.
The standard fixed-point result \cref{prop:fixedpointfacts} makes $N$ and
$M$ factors. Its irreducibility statement for $\cZ_R^G\subset\cZ_R$ gives
\[
 N'\cap\cD_c
 =\big((\cZ_R^G)'\cap\cZ_R\big)\bo\cL_c
 =1\otimes\cL_c.
\]
Intersecting with $M$ takes the invariant part of this matrix factor.
Schur's lemma gives part~\ref{claim:gapcomm}, including the centre generated
by the $P_\pi^c$.

The matrix slice $T$ is $G$-equivariant and has index $D^2$.
Let $E_G^{\cD_c}:\cD_c\to M$ and
$E_G^{\cZ_R}:\cZ_R\to\cZ_R^G$ denote group averaging on the
indicated algebras, each of index $|G|$. The two
expectations from $\cD_c$ onto $N$ coincide:
\[
 E_c^0\circ E_G^{\cD_c}=E_G^{\cZ_R}\circ T.
\]
Multiplicativity through the intermediate factors
\cite{GiorgettiLongo2018} therefore gives $\Ind(E_c^0)|G|=|G|D^2$. This computes the index of the specified faithful normal expectation.
Minimality requires the additional argument below.

The projection $e$ specified before the theorem commutes with $N$; the map
$x\mapsto xe$ is a faithful identification of the factor $N$ with $Ne$.
Compression before taking fixed points gives
\[
 eMe\cong\big(\cZ_R\otimes B(V_\pi)\big)^G.
\]
The calculation in \cref{thm:sector} applies to the outer action
on $\cZ_R$ and the irreducible internal space $V_\pi$, so the inclusion is
irreducible with its unique expectation of index $d_\pi^2$. The abstract
matrix size of the relative-commutant block gives $m_\pi$, and the square
root of the reduced index gives $d_\pi$.

To establish minimality, choose a family of minimal projections
$e_{\pi,a}$, $1\le a\le m_\pi$, in $N'\cap M$ summing to $1$.
The inclusions $Ne_{\pi,a}\subset e_{\pi,a}Me_{\pi,a}$ are irreducible,
so their computed indices are minimal. For a finite-index inclusion of
sigma-finite factors, dimension additivity under such a relative-commutant
partition gives
\begin{equation}\label{eq:gapminimal}
 [M:N]_0^{1/2}
 =\sum_{\pi,a}[e_{\pi,a}Me_{\pi,a}:Ne_{\pi,a}]_0^{1/2}
 =\sum_\pi m_\pi d_\pi=D.
\end{equation}
This is the factor case of the additivity formula for matrix dimension in \cite{GiorgettiLongo2018},
where matrix dimension is scalar square-root minimal index; that proof
attributes the subfactor additivity to \cite[Theorem~5.5]{Longo1989}.
Here $N,M$ are factors with separable predual, the computed expectation
has finite index, and all reduced maps $N\to Ne_{\pi,a}$ are faithful.
Thus the hypotheses hold. Since $E_c^0$ attains $D^2$, it is the unique
minimal expectation by \cite[Theorem~1]{Hiai1988}. Its weights
$E_c^0(e_{\pi,a})=d_\pi/D$ agree with this conclusion.
\end{proof}

The total minimal index $D^2=(\sum_\pi m_\pi d_\pi)^2$ measures
the size of the entire gap matrix system. On its own it does not record
how the gap representation decomposes. The relative-commutant matrix
sizes $m_\pi$ and the reduced indices $d_\pi^2$ retain that
multiplicity and internal-dimension structure block by block, although
these numbers still do not name the charges. For example, fix an outer
$\Z_2$ action on the same residual factor and a two-dimensional gap. The
representations
\[
 v^c(s)=1_2,
 \qquad v^c(s)=\begin{pmatrix}1&0\\0&-1\end{pmatrix}
\]
both give index $4$. Their relative commutants are respectively
$M_2(\C)$ and $\C\oplus\C$. This compares the algebraic information retained by the two inclusions.
A full two-qubit gap has dimension $4$ and total index $16$ instead.
A nonabelian example with distinct reduced dimensions is given in
\cref{ex:AGLgap}.

These unlabelled pairs are invariants of the inclusion, rather than a
complete classification. Its standard invariant, including the higher relative commutants of the
associated inclusion tower, may contain further information. Also the centrality of $P_\pi^c$ here is
centrality in $N'\cap M$. Because $M$ is a factor, its proper nonzero
charge projections are not central in $M$.

\subsection{Identification of the gap representations}\label{sec:gap:labels}

The preceding theorem allows us to determine the multiplicities and dimensions
of the irreducible representations appearing in the gap from the neutral
inclusion $N\subset M$. Each minimal central projection of the relative
commutant $N'\cap M$ corresponds to a distinct irreducible representation
of $G$. There remains, however, the question of identifying these
representations. Two inequivalent representations can have the same
dimension, and knowledge of the reduced index alone is therefore
insufficient to distinguish them.

Recall from \cref{sec:wedge-exchange} that neutral boundary operators can have components
which are charged under the actions on the reconstructed bulk algebra and
the residual algebra separately. The charges of these components must
compensate one another so that the operator as a whole is neutral. We used
this observation to determine the possible residual operator charges
associated with a pair of wedge-charge sectors. We will now use the same
observation in the opposite direction, identifying a bulk charge sector
through the transformation properties of the residual operators associated
with it.

To do this, we consider the joint residual algebra before taking fixed
points, together with its symmetry action. In addition to the neutral
inclusion, we therefore have the extension
\[
 N\subset M\subset\cD_c
\]
and the specified labelled action $g\mapsto\sigma_g$ on $\cD_c$. Recall from
\cref{eq:gap-residual,eq:gap-action} that
\[
 \cD_c\cong\cZ_R\bo\cL_c,
 \qquad
 \sigma_g|_{\cD_c}=\theta_g^R\otimes\Ad(v_g^c).
\]
The calculation used in the proof of \cref{thm:gap} identifies the full
reconstructed gap algebra as
\[
 \cL_c=N'\cap\cD_c.
\]
Its relative commutant in $\cD_c$ is the residual algebra $\cZ_R$. Both
algebras are preserved by the symmetry, so the specified action on
$\cD_c$ determines their respective symmetry actions. In particular, we
have access to the transformation properties of operators in $\cZ_R$,
including those which are not neutral under $\theta^R$.

Suppose for the moment that we have identified a minimal projection $e_{\mathbf1}$
in the trivial-charge block of $N'\cap M$. Let $e$ be a minimal projection
in another block, whose associated irreducible representation we wish to
determine. Denote this as yet unidentified representation by $\pi$. In
the gap Hilbert space, $e_{\mathbf1}$ projects onto a one-dimensional subspace
carrying the trivial representation, while $e$ selects a single copy of
$V_\pi$.

Consider the neutral operator space $e_{\mathbf1}Me$. The gap components of its
operators map the representation space $V_\pi$ into the trivial
representation space. The symmetry acts on these components according to
the conjugate representation $\overline\pi$. More explicitly,
\[
 e_{\mathbf1}Me\cong
 \bigl(\cZ_R\otimes B(V_\pi,\C)\bigr)^G.
\]
Choose a unit vector $\Omega_c$ spanning the range of $e_{\mathbf1}$ and an
orthonormal basis $\{\eta_j\}_{j=1}^{d_\pi}$ for the range of $e$.
An operator $y\in e_{\mathbf1}Me$ can then be written as
\[
 y=\sum_{j=1}^{d_\pi}z_j\otimes
 \ket{\Omega_c}\bra{\eta_j},
 \qquad z_j\in\cZ_R.
\]
As in \cref{sec:wedge-exchange}, we refer to the operators $z_j$ as the residual
coefficients of $y$. They are the operators in the residual algebra
multiplying the individual matrix components on the gap factor. They are
uniquely determined by $y$ once the matrix basis is chosen. Although $y$
is neutral under the joint symmetry action, its residual coefficients
need not be neutral under the residual symmetry.

Since $\Omega_c$ transforms trivially and the vectors $\eta_j$ transform
according to $\pi$, we have
\[
 \Ad(v_g^c)\bigl(\ket{\Omega_c}\bra{\eta_j}\bigr)
 =\sum_k\overline{\pi(g)_{kj}}
 \ket{\Omega_c}\bra{\eta_k}.
\]
The neutrality of $y$ consequently requires
\[
 \sum_{j,k}\theta_g^R(z_j)\overline{\pi(g)_{kj}}
 \otimes\ket{\Omega_c}\bra{\eta_k}
 =\sum_k z_k\otimes\ket{\Omega_c}\bra{\eta_k}.
\]
Equating the residual coefficients and using the unitarity of $\pi(g)$,
we obtain
\[
 \theta_g^R(z_j)=\sum_k z_k\pi(g)_{kj}.
\]
The residual coefficients therefore form a multiplet transforming in
precisely the irreducible representation $\pi$ that we wish to identify.

Equivalently, upon identifying the range of $e$ with $V_\pi$, the linear map
\[
 T_y\colon V_\pi\longrightarrow\cZ_R,
 \qquad T_y(\eta_j)=z_j,
\]
intertwines $\pi$ and the residual action $\theta^R$. This gives the
identification
\[
 e_{\mathbf1}Me\cong\operatorname{Hom}_G(V_\pi,\cZ_R),
\]
where the right-hand side is the space of linear intertwiners from
$V_\pi$ to $\cZ_R$ equipped with the action $\theta^R$.
The outerness of the residual action ensures that every irreducible
representation of $G$ occurs in its operator spectral decomposition
(\cref{prop:fixedpointfacts}), so this space is nonzero. For a nonzero $y$, the corresponding intertwiner
$T_y$ is nonzero and hence injective by irreducibility of $\pi$. The span of
its residual coefficients thus carries a copy of $\pi$.

We can consequently identify the charge associated with the projection
$e$ by choosing a nonzero operator in $e_{\mathbf1}Me$, extracting its residual
coefficients and determining how their span transforms under the specified
residual symmetry. The representation obtained in this way is independent,
up to equivalence, of the choice of nonzero operator and matrix basis.

To implement this procedure we need to identify a projection $e_{\mathbf1}$ in the
trivial-charge block. Suppose a supplied reference state restricts to
$\cL_c$ as the vector state of a unit vector $\Omega_c$ known to carry
trivial gap charge, so that $v_g^c\Omega_c=\Omega_c$ for every $g\in G$.
We use $e_{\mathbf1}$ for the support of this state restricted to $N'\cap M$.
For each other occurring charge block, let $e_\pi$ denote a minimal
projection in that block.

\begin{proposition}[Identification of the gap representations]\label{prop:pointedrecovery}
Under the hypotheses of \cref{thm:gap}, suppose the charged extension
$N\subset M\subset\cD_c$ and its labelled action $g\mapsto\sigma_g$ are supplied,
together with a reference state on $\cD_c$ whose restriction to $\cL_c$ is the
vector state of a unit vector $\Omega_c$ known to satisfy
$v_g^c\Omega_c=\Omega_c$ for every $g\in G$.
Then $e_{\mathbf1}$ is a minimal projection in the trivial-charge block of
$N'\cap M$. For every minimal projection $e_\pi$ in another occurring
charge block,
\[
 e_{\mathbf1}Me_\pi\cong\operatorname{Hom}_G(V_\pi,\cZ_R).
\]
The residual coefficients of any nonzero operator in this space carry a
representation equivalent to $\pi$. Together with the multiplicities
determined in \cref{thm:gap}, this identifies the gap representation $v^c$
up to unitary equivalence.
\end{proposition}

\begin{proof}
The identification of $\cL_c$ and $\cZ_R$ follows from the relative
commutant calculation above. Since $\Omega_c$ is fixed by the gap
representation, it lies in the trivial isotypic component of $\cH_c$.
Its rank-one projection belongs to $\cL_c^G=N'\cap M$ and is minimal
there. It is therefore the support $e_{\mathbf1}$ of the restriction of the
reference state to this algebra.

A minimal projection $e_\pi$ in the $\pi$ block selects a single copy of
$V_\pi$. The space $e_{\mathbf1}\cL_c e_\pi$ is consequently equivalent to
$V_\pi^*$ as a representation of $G$. Taking fixed points in the
corresponding operator space of $\cD_c$ gives
\[
 e_{\mathbf1}Me_\pi
 \cong(\cZ_R\otimes V_\pi^*)^G
 \cong\operatorname{Hom}_G(V_\pi,\cZ_R).
\]
The preceding coefficient calculation establishes the transformation law
of the residual coefficients. Spectral completeness of the outer residual
action ensures the existence of a nonzero intertwiner, and irreducibility
ensures that every such intertwiner identifies a copy of $\pi$.

Repeating the procedure for each nontrivial block of $N'\cap M$, and using
the matrix sizes of all the blocks to determine their multiplicities
$m_\pi$, identifies the representation
\[
 v^c\simeq\bigoplus_{\pi:m_\pi>0}m_\pi\pi.
\]
\end{proof}

The role of the reference in this argument is to identify a sector of
known charge. Without such a sector, the transformation properties of the
residual coefficients describe the relationship between two gap charges
rather than either charge individually. For example, for a general pair
of gap charges $\pi$ and $\lambda$, the residual coefficients of an
operator in $e_\pi Me_\lambda$ transform, in representation-adapted
multiplets, in representations occurring in $\overline\pi\otimes\lambda$.
When the outgoing charge is trivial, this product reduces to $\lambda$,
allowing us to identify the incoming charge directly. As in \cref{sec:wedge-exchange},
these are neutral operators in the boundary algebra and need not preserve
the code subspace.

The availability of a reference also has a simple representation-theoretic
interpretation. The specified action on the full matrix algebra $\cL_c$
determines its genuine implementing unitary representation up to
multiplication by a one-dimensional character. Indeed, two genuine
unitary representations implementing the same action must differ by
scalar unitaries, and their representation laws require these scalars to
form a character of $G$. Requiring both representations to fix the same
nonzero reference vector removes this freedom. For groups without
nontrivial one-dimensional characters, the action on $\cL_c$ already
determines the implementing representation up to equivalence. Even if
nontrivial characters exist, some twists can give equivalent
representations.

In the tensor-network setting considered here, the reference is supplied
naturally by the bulk reference vectors. When the reference vector at
each bulk site is fixed by the symmetry, the gap reference
\[
 \Omega_c=\bigotimes_{s\in c}\Omega_s
\]
is also fixed by $v^c$. It therefore identifies the trivial-charge block
required in \cref{prop:pointedrecovery}. Global invariance alone would
allow opposite regional characters on the gap and its complement, and
would not supply this local normalization.

It is important here that the reference is known to carry trivial charge,
rather than merely being invariant as a state. An invariant density
operator can have support in several charge sectors, and even a pure
state carrying a nontrivial one-dimensional representation is invariant
under the adjoint action. More generally, the argument of
\cref{prop:pointedrecovery} applies if the supplied reference density is
known to be supported entirely in the trivial isotypic component. In
that case we choose a minimal projection below its support on $N'\cap M$
as $e_{\mathbf1}$. No such restriction is imposed on the excited bulk states whose
charges we wish to measure.

We have thus obtained two kinds of information about the gap
representation. The neutral inclusion determines its charge blocks,
their multiplicities and their representation dimensions. The
transformation properties of the residual operators, together with the
identification of a trivial-charge sector, associate these blocks with
particular irreducible representations of $G$. For each compatible
covariant reconstruction choice, this procedure recovers the same bulk
representation up to equivalence, although its concrete boundary
representatives may depend on that choice.

We next examine how
the gap contributes to the mutual information between the boundary regions.

\subsection{Mutual information and the gap inclusion}\label{sec:gap:information}

Recall that the restriction of an encoded state to the residual algebra
of each individual boundary region is fixed by the code, independently
of the bulk state. \cref{prop:gapdecomp} establishes, however, that the
join of these residual algebras contains the reconstructed gap algebra.
Information about the gap is therefore encoded in the correlations
between the residual algebras of the pieces. We can now ask how the mutual
information between two separated boundary regions depends on the bulk
state and how it relates to the index of the gap inclusion.

Let $\rho$ be the restriction of a normal bulk state to
$\cB_{w_1w_2c}$, with restrictions $\rho_{w_1}$ and
$\rho_{w_2}$. Write $S_{\mathrm{rel}}(\rho\|\sigma)$ for Araki
relative entropy, including its extension to nonfaithful normal states
and extended nonnegative values \cite{Araki1976,Araki1977}. In state
expressions, $1_c/D$ denotes the tracial gap state, whose density is
$1_c/D$ with respect to ordinary matrix trace. Define
\[
 I(R_1:R_2):=S_{\mathrm{rel}}\!\left(
 \omega_\rho|_{\cO_R}\middle\|
 (\omega_\rho|_{\cO_{R_1}})\otimes
 (\omega_\rho|_{\cO_{R_2}})\right).
\]
The product state is defined by the separated split identification.
For the entropy form below, $I_\rho(w_1:w_2)$ denotes the bulk
mutual information of the wedge restrictions, and
$S_\rho(c\mid w_1w_2):=S(\rho_{w_1w_2c})-S(\rho_{w_1w_2})$
when these entropies are finite. Densities, when needed, carry explicit
subscripts, such as $D_{w_1w_2c}$; the bare symbols $D,K$ always
denote dimensions.

\begin{proposition}[Index and mutual information]\label{prop:MIproduct}
Under the two-piece configuration assumptions, flatness and \ref{Fp},
the bulk state $\rho$ defined above satisfies
\begin{equation}\label{eq:gap-MIrelative}
 I(R_1:R_2)
 =S_{\mathrm{rel}}\!\left(\rho_{w_1w_2c}\middle\|
       \rho_{w_1}\otimes\rho_{w_2}\otimes\frac{1_c}{D}\right)+\log K.
\end{equation}
The formula holds with extended values. If the bulk entropies appearing
below are finite, it can be written as
\begin{equation}\label{eq:gap-MIentropy}
 I(R_1:R_2)=I_\rho(w_1:w_2)+\log D-S_\rho(c\mid w_1w_2)+\log K.
\end{equation}
For a bulk state pure and product over $w_1,w_2,c$,
\begin{equation}\label{eq:gap-MIindex}
 I(R_1:R_2)=\log D+\log K
 =\tfrac12\log\big[\bo_i\cR_{R_i}^{\mathrm s}:\cR_R\big],
\end{equation}
where the last inclusion is the matrix-amplification inclusion in
\cref{eq:gap-RT}, of Jones index $(DK)^2$.
At the residual level the expectation that traces $\cL_c$ has Kosaki
index $D^2$.
\end{proposition}
\begin{proof}
Using the compatible decomposition of the union, its code state is
$\rho_{w_1w_2c}\otimes\chi_R$. The product of the two piece state restrictions is
$\rho_{w_1}\otimes\rho_{w_2}\otimes\chi_{R_1}\otimes\chi_{R_2}$.
Both states have the same pure supports on the piece ancillas. Removing
these identical factors and using \cref{eq:gap-RT}, the two densities, with respect to ordinary traces on the logical and
remaining ancillary type I factors and $\tau_R$ on $\cR_R$, are
respectively
\[
 \begin{aligned}
 &D_{w_1w_2c}\otimes\ket{\xi_\gap}\bra{\xi_\gap}\otimes1_{\cR_R},\\
 &D_{w_1}\otimes D_{w_2}\otimes\frac{1_c}{D}
       \otimes\frac{1_\gap}{K}\otimes1_{\cR_R}.
 \end{aligned}
\]
The RT identity is the density of its normalized tracial state relative
to $\tau_R$; it is not an ordinary-trace density on an infinite
Hilbert space.
Relative entropy is invariant under the identifications and additive on
these tensor factors; the pure gap ancilla contributes $\log K$ and the
common tracial RT state contributes zero. This proves
\cref{eq:gap-MIrelative}. With finite bulk entropies, expanding the first
relative entropy gives
$S(\rho_{w_1})+S(\rho_{w_2})-S(\rho_{w_1w_2c})+\log D$ and hence
\cref{eq:gap-MIentropy}. For a pure bulk state that is product over $w_1,w_2,c$, these entropies
vanish. The indices follow from the normalized matrix-trace expectations
for the inclusions $\cZ_R\subset B(\cH_c)\bo\cZ_R$ and
$\cR_R\subset B(\cH_c\otimes\cK_\gap)\bo\cR_R$.
\end{proof}

In \cref{eq:gap-MIentropy}, $\log D$ is the finite logical-gap contribution
from comparison with its tracial state. Bulk wedge correlations contribute
$I_\rho(w_1:w_2)$, while the conditional entropy subtracts the gap
uncertainty remaining in that particular joint bulk state. Quantum
conditional entropy can be negative when the gap is entangled with the
wedges. The extra
$\log K$ has a different origin. The union's gap ancilla is pure in
the encoded state, but tracial in the product of the two piece states
after their supports are fixed. It contributes correlations without
being an additional logical subsystem. For a bulk state pure and product over $w_1,w_2,c$,
the result is $\log D+\log K$, related to the supported
RT amplification index $(DK)^2$. This is a different inclusion from
the neutral gap inclusion of index $D^2$. The relative-entropy identity
imposes no symmetry-invariance condition on the input state; its
product-pure specialization uses only that state's product structure and
purity, not the reference calibration needed for charge labels.

For a product bulk state, when the entropy form is applicable, the gap
contribution is $\log D-S(\rho_c)$.
For correlated states it is the conditional-entropy term in
\cref{eq:gap-MIentropy}; it can reach $2\log D$ when the gap is maximally
entangled with a subsystem of the wedges. An empty gap gives
$I(R_1:R_2)=I_\rho(w_1:w_2)+\log K$. The mutual information thus
depends on the encoded state and is not determined by the index alone.
The relation of shared information to an
index has a precedent in \cite{FNO2017}; here the matrix factor is the
reconstructed bulk region and the neutral inclusion additionally records
its charge organization.

\subsection{Reconstruction choices and kinematic locality}\label{app:choices}

\subsubsection{Faithfulness, off-support freedom and intersections}

We first collect the consequences of the intrinsic support for reconstruction
choices. As in \cref{sec:codes}, $p_A$ is the least projection in $\cO_A$ fixing
the code, and $q_A=\supp\chi_A$ is the residual-state support. Faithfulness
of that state removes the unused directions on which reconstructions could
otherwise differ.

\begin{corollary}[Faithful residual state]\label{lem:unique}
In \cref{prop:automatic}, if $\chi_A$ is faithful, then $kV=0$ for
$k\in\cO_A$ implies $k=0$, and the reconstruction is unique.
\end{corollary}
\begin{proof}
By \cref{prop:canonicalsupport}, $p_A=1$ and $kp_A=0$.
\end{proof}

\begin{proposition}[Freedom off the code support]\label{prop:choices}
Every two reconstructions on $A$ agree on $p_A$. A unitary $u\in\cO_A$
fixes $V$ pointwise if and only if $u=p_A+u'$ with $u'$ unitary in
$(1-p_A)\cO_A(1-p_A)$. Such a unitary conjugates any reconstruction to
another one. In a flat region with $q_A\ne1$ and $\dim\cH_w\ge2$,
reconstruction is not unique.
\end{proposition}
\begin{proof}
The first assertion is \cref{prop:canonicalsupport}.
If $uV=V$, then $(u-1)p_A=0$. Unitarity gives $p_Au=p_A$ as well,
so $u$ has the indicated block form; the converse is immediate.
Also $u\iota_A(x)u^*V=Vx$. For explicit nonuniqueness choose a
nonidentity automorphism $\gamma$ of $B(\cH_w)$. In decoded coordinates,
\[
 x\longmapsto x\otimes q_A+\gamma(x)\otimes(1-q_A)
\]
is a normal unital embedding and reconstructs $x$. Orthogonality of the
two residual projections proves multiplicativity. This freedom is off
support, not freedom acting only on ancilla operators.
\end{proof}

\begin{lemma}[Conditional intersection constraint]\label{lem:overlap}
Suppose $A,A'\subset B$ are regions with isotonic boundary algebras,
$\cO_A\cap\cO_{A'}=\cO_{A\cap A'}$, and isotonic bulk wedges. Suppose
regional tensor recovery holds for all these regions and $\chi_B$ is
faithful. Then
\[
 \cB_{\EW(A)}\cap\cB_{\EW(A')}=\cB_{\EW(A\cap A')}.
\]
\end{lemma}
\begin{proof}
A bulk operator in the left side has two representatives in $\cO_B$.
Their difference annihilates $V$, so faithfulness makes them equal.
The common representative belongs to $\cO_{A\cap A'}$; its pullback
belongs to $\cB_{\EW(A\cap A')}$ by \cref{prop:automatic}.
Isotony gives the reverse inclusion. The boundary intersection identity
can, for example, follow from Haag duality and the appropriate
complementary additivity; it is an explicit hypothesis here.
\end{proof}

Under the lemma's other hypotheses, failure of the wedge-intersection
identity therefore forces $\chi_B$ to be nonfaithful. In a flat region
with a nontrivial wedge, \cref{prop:choices} then exhibits the corresponding
freedom off the code support.

\begin{proposition}[No globally identical representatives]\label{prop:noglobal}
Let three commuting piece algebras $\cO_{R_i}$ generate $B(\cH)$.
Assume locality for each piece against its complementary pair region.
If a type I bulk algebra $\cB_c$ with $\dim\cH_c\ge2$ is reconstructable
in each of the three pair regions, no injective homomorphism
$B(\cH_b)\to B(\cH)$ can agree with all these regional reconstructions.
\end{proposition}
\begin{proof}
An identical representative of $x\in\cB_c$ would lie in all pair
algebras and hence commute with every piece. Generation makes it scalar,
contradicting injectivity on $\cB_c$.
\end{proof}

\subsubsection{Code-preserving implementation}\label{app:code-preserving}

We next ask which regional unitaries act within the code. Commutation with
the code projection $VV^*$ requires both a unitary and its inverse to
preserve the code subspace. This permits a unitary logical pullback and
relates code preservation to the supported residual action.

\begin{lemma}[Action on the supported residual algebra]\label{lem:codepreserving}
Under regional tensor recovery, a unitary $a\in\cO_A$ commuting with
$VV^*$ satisfies $aV=Vy$ for a unitary $y\in\cB_w$, and
$a=\iota_A(y)u$ where $uV=V$. Thus $a$ acts on $p_A\cO_Ap_A$ as
$\Ad y\otimes\id$ in the supported tensor coordinates.
For a covariant reconstruction with factor $\cZ_A$ and invariant support,
a code-preserving unitary implementing $\sigma_g$ on $\cO_A$ exists
if and only if $\theta_g^{A,\mathrm s}=\id$.
\end{lemma}
\begin{proof}
Set $y=V^*aV$. Commutation with $VV^*$ shows $y$ is unitary and
$aV=Vy$; \cref{prop:automatic} puts it in $\cB_w$.
Then $u=\iota_A(y)^*a$ fixes $V$ and acts identically on $p_A$
by \cref{prop:choices}. This proves the supported action assertion and
the necessity in the last claim. Conversely, if the residual corner
action is the identity, the construction in \cref{lem:reduction}
provides an implementer $u_0\in\cZ_A$ with $u_0q_A=q_A$.
(The partial-isometry construction there has its first summand $q_A$.)
Then $\iota_A(v_g^w)u_0$ implements $\sigma_g$ and sends $V$ to
$Vv_g^w$, so preserves the code. This is an assertion for a fixed $g$,
not a choice of a genuine localized representation for all $g$.
\end{proof}

\begin{corollary}[Nontrivial gap action requires residual action]\label{cor:kinematic}
Under the partition hypotheses of \cref{prop:kinematic}, suppose also that the regional choices
are covariant and their residual algebras are factors. If
$\Ad(v_g)|_{\cB_c}\ne\id$, at least one supported residual action
$\theta_g^{R_i,\mathrm s}$ is nontrivial. In flat regions this is an
action on the intrinsic RT corner.
\end{corollary}
\begin{proof}
If all those actions were trivial, \cref{lem:codepreserving} would supply
the implementers excluded by \cref{prop:kinematic}.
\end{proof}

The related localization argument uses boundary splittability, entanglement-wedge
reconstruction and preservation of a suitable semiclassical code subspace
by the localized operations \cite[Section~4.2]{HO2019a}. Our argument
isolates the code-preservation requirement at the algebraic level. A
covariant encoding by itself need not admit those code-preserving regional
operations; an outer regional action has no sharp internal implementer at
all. We do not infer a restriction on arbitrary covariant codes from the
AdS/CFT conclusion of that argument.

Nontriviality is weaker than outerness. A finite cut already admits
nontrivial inner residual actions whose regional implementers fail to
preserve the code. A fixed entangled cut pair gives a simple example.
For $Z=\operatorname{diag}(1,-1)$,
\[
 \ket{\Phi_+}=\frac{\ket{00}+\ket{11}}{\sqrt2},\qquad
 (Z\otimes1)\ket{\Phi_+}
    =\frac{\ket{00}-\ket{11}}{\sqrt2}=\ket{\Phi_-}.
\]
The unilateral operation changes the fixed cut vector to an
orthogonal one and hence takes a decoded code vector outside the
code. Yet each cut half still has density $1_2/2$. Preserving the
regional residual state alone does not preserve the code, whereas
the paired action $Z\otimes Z$ fixes $\ket{\Phi_+}$. This local
illustration explains how the global symmetry can preserve the code
while its regional factors do not. Infinite cuts offer the further
possibility that the regional action has no internal implementer.

\subsection{Adjacent partitions and the joint symmetry}\label{app:gap-support}\label{sec:gap:adjacent}

A partition of the entire boundary has adjacent pieces, so it is not a
configuration to which the separated split assumption applies. There is
nevertheless a short algebraic gluing statement. It concerns one joint
normal action on a joint residual algebra; it does not construct independent sharp
implementations of the pieces' outer actions.

Suppose $R_1,\ldots,R_n$ partition the boundary, their wedges $w_i$ are
disjoint, and $c$ is their complementary bulk region. Assume locality and
$\bigvee_i\cO_{R_i}=B(\cH)$, regional tensor recovery, and a normal
unital reconstruction
$\iota_P:B(\cH_b)\to B(\cH)$ compatible with the regional choices.
Write $F=\bigvee_i\iota_{R_i}(\cB_{w_i})$ for the algebra generated by
the reconstructed wedge factors, and
$\cZ_P:=\iota_P(B(\cH_b))'$ for the full reconstruction's residual
algebra. The type I representation in the next proposition introduces a
multiplicity space $\cK_\partial$ and a fixed vector $\xi_0$ on it.

\begin{proposition}[The joint residual algebra of a partition]\label{prop:partition}
Under these assumptions,
\[
 \bigvee_i\cZ_{R_i}=F'
 =\iota_P(\cB_c)\vee\cZ_P,
 \qquad \cZ_P:=\iota_P(B(\cH_b))'.
\]
There is a unitary identification
$\cH\cong\cH_b\otimes\cK_\partial$ in which
$\iota_P(x)=x\otimes1$, $V\psi=\psi\otimes\xi_0$ for a fixed unit
vector $\xi_0$, and
\[
 F'=1_{\bigotimes_i\cH_{w_i}}\otimes
       B(\cH_c)\bo B(\cK_\partial).
\]
In particular the joint residual algebra is type I.
\end{proposition}
\begin{proof}
Regional recovery and additivity give
$B(\cH)=F\vee\bigvee_i\cZ_{R_i}$. Locality implies that each piece's
residual algebra commutes with all reconstructed wedge factors, so the
joint residual algebra lies in $F'$. Because $F$ is a type I factor, write
$F=B(\cL)\otimes1$ on $\cH=\cL\otimes\cL'$. Its commuting joint residual
algebra is $1\otimes\cA_\partial$ for a von Neumann algebra
$\cA_\partial\subset B(\cL')$. The fact that together they generate
$B(\cH)$ forces $\cA_\partial=B(\cL')$, proving
the first equality.

Every normal unital representation of $B(\cH_b)$ is a multiple of its
identity representation. Applying this to $\iota_P$ gives the asserted
identification with $\cH_b\otimes\cK_\partial$. Compatibility then
identifies $F$ with the full algebra of the wedge factors, whose commutant
is the displayed algebra of $c$ and $\cK_\partial$.
Finally $\iota_P(x)V=Vx$ says that $V$ intertwines the identity
representation with its multiple; such an isometry is
$\psi\mapsto\psi\otimes\xi_0$.
\end{proof}

\begin{proposition}[Joint action around a deep gap]\label{prop:gluing}
Assume in addition a genuine symmetry $(U,v)$, encoding covariance, a
covariant compatible $\iota_P$, and bulk factorization over the wedges
and $c$. Then
\[
 U_g=v_g\otimes W_g^\partial,
 \qquad W_g^\partial\xi_0=\xi_0,
\]
for a genuine representation $W^\partial$, and the joint restriction
$\sigma_g|_{\bigvee_i\cZ_{R_i}}$ is inner, implemented in this type I
algebra by $v_g^c\otimes W_g^\partial$. Its restriction to each generator
$\cZ_{R_i}$ is $\theta_g^{R_i}$, which can individually be outer.
\end{proposition}
\begin{proof}
Covariance gives
$U_g(x\otimes1)U_g^*=v_gxv_g^*\otimes1$. Thus
$(v_g^*\otimes1)U_g$ commutes with $B(\cH_b)\otimes1$ and is
$1\otimes W_g^\partial$. Since $U$ and $v$ are genuine
representations, so is $W^\partial$. Encoding covariance on
$V\psi=\psi\otimes\xi_0$ gives $W_g^\partial\xi_0=\xi_0$.
Restricting $\Ad U_g$ to the joint residual algebra in \cref{prop:partition}
removes the wedge factors and leaves precisely
$\Ad(v_g^c\otimes W_g^\partial)$.
\end{proof}

No finite-dimensionality of the deep gap is needed for these two
statements. Any claim about a finite deep gap or its finite index requires
that additional geometric hypothesis; it does not follow from the
separated-configuration argument of \cref{prop:gapdecomp}.

Here we use the joint normal action already defined on the residual algebra.
An outer automorphism of one of the commuting factors need not extend
normally to the generated algebra while acting identically on the others. For example,
let a factor $L$ and its commutant act on $L^2(L)$. They generate
$B(L^2(L))$. A normal extension of an outer automorphism of $L$ fixing
$L'$ pointwise would be implemented by a unitary commuting with $L'$
and hence lying in $L$, a contradiction. Accordingly the joint action
above must not be read as a composition of independently available
normal localized actions. In symmetric networks its implementer has the
familiar picture of conjugate bond actions paired across neighbouring
cuts, together with the deep-gap bulk action; the rigorous assertion is
the joint restriction just proved.

\subsubsection{What fused walls recover}

The wall of a finite boundary piece $R_i$ is its residual symmetry operator
$\delta_{R_i}(g)$ from \cref{eq:finitewall}. For a full boundary partition,
we can ask what remains when the wedge
actions are removed from the product of all regional symmetry operations.
The next proposition uses a specified full-boundary reconstruction
$\iota_P:B(\cH_b)\to B(\cH)$ compatible with the pieces and a genuine
bulk representation factored over their wedges and the deep gap.

\begin{proposition}[Finite partition walls]\label{prop:finitegapwalls}
Let a finite boundary partition $R_1,\ldots,R_n$ have disjoint wedges
$w_i$ and deep gap $c$. Assume genuine on-site symmetry and a covariant
full-boundary reconstruction $\iota_P$ compatible with the pieces.
Assume the genuine bulk factorization
$v_g=(\bigotimes_i v_g^{w_i})\otimes v_g^c$.
Then
\[
 \prod_i\delta_{R_i}(g)V=Vv_g^c.
\]
The isotypic projections of the joint representation
$g\mapsto\prod_i\delta_{R_i}(g)$ therefore reconstruct $P_\pi^c$ on
code vectors.
\end{proposition}
\begin{proof}
Operators on different pieces commute, and compatibility gives
\[
 \prod_i\delta_{R_i}(g)
 =\iota_P\left(\bigotimes_i v_g^{w_i}\right)^*U_g.
\]
Apply encoding covariance $U_gV=Vv_g$, reconstruction, and the genuine
bulk factorization $v_g=(\bigotimes_i v_g^{w_i})\otimes v_g^c$.
Linearity yields the projection identity.
\end{proof}

For a decoded proper union $R_S=\bigcup_{i\in S}R_i$ with compatible
choices and genuine factorization
$v_g^{\EW(R_S)}=(\bigotimes_{i\in S}v_g^{w_i})\otimes v_g^{c_S}$,
the same calculation instead gives
\[
 \prod_{i\in S}\delta_{R_i}(g)
   =\iota_{R_S}(v_g^{c_S})\delta_{R_S}(g),\qquad
 c_S=\EW(R_S)\setminus\bigcup_{i\in S}w_i.
\]
The extra factor $\delta_{R_S}(g)$ is the residual symmetry of the
union. If its bulk pullback vanishes, the product of the piece walls
also has zero pullback, even though the union reconstructs $v_g^{c_S}$.
For nonabelian $G$, the joint representation and its
isotypic projections retain fusion-channel information; the separately
measured irreducible labels of the walls alone do not specify them.

\subsubsection{Wall secrecy and quantum access in the five-qubit code}

\begin{example}[Different access structures]\label{ex:fivequbit}
Use the $[[5,1,3]]$ stabilizer convention
\[
 S_1=XZZXI,\quad S_2=IXZZX,\quad
 S_3=XIXZZ,\quad S_4=ZXIXZ,
\]
with code projection $P=\prod_{j=1}^4(1+S_j)/2$ and logical
$\bar X=XXXXX$. Partition the five boundary legs into
$R_1=\{1,2\}$, $R_2=\{3,4\}$ and $R_3=\{5\}$.
Each piece has trivial logical wedge; their full union reconstructs the
one-qubit gap. The walls are
$W_1=XXIII$, $W_2=IIXXI$, $W_3=IIIIX$.
Each nonempty proper product of these walls anticommutes with a stabilizer.
The generator $S_1$ anticommutes with $W_1$, $W_2$, $W_1W_3$ and
$W_2W_3$. The remaining two products, $W_3$ and $W_1W_2$, anticommute
with $S_3$. These witnesses cover all six nonempty proper subsets of the
three walls.
Hence $PWP=0$ for all six products, while $W_1W_2W_3P=\bar XP$.
Every element of the algebra generated by a proper subset of walls
is a linear combination of the identity and these proper products.
Its compression to the code is therefore scalar. The full wall
algebra contains a representative of logical $\bar X$.

Any two pieces contain at least three physical qubits and
recover the logical qubit, since the distance-three code corrects erasure of
any two qubits \cite{KnillLaflamme1997}. One can check this condition directly by enumerating
weight-at-most-two Paulis. None is a nontrivial element of the stabilizer
normalizer, so their pullbacks to the logical code are scalar. On $R_1\cup R_2$ an
explicit representative is
\[
 XIYYI\,P=-\bar X P,
\]
since $XIYYI\,\bar X=-S_2$. Thus all three walls are needed to reconstruct $\bar X$ using wall
operators alone, while the full observable algebra of any two pieces
recovers the logical qubit \cite{Gottesman2000}.
\end{example}

\section{Charged multiplets and sectors}\label{app:fixedpoints}
\subsection{The equivariant Cuntz isomorphism}\label{app:cuntz-sectors}

We give the explicit map used for the sector interpretation of the
diagonal inclusion. The existence of charge multiplets and their
sector dimensions follows from \cref{prop:fixedpointfacts}. The calculation
below identifies the corresponding sector inclusion with the inclusion
selected by reconstruction.

For the irreducible space $V_\pi$, write $e_{ij}$ for its matrix units.
The next lemma shows how these matrix units and a charged Cuntz multiplet
combine to identify the diagonal fixed-point inclusion with a sector
inclusion.

\begin{lemma}[Cuntz isomorphism]\label{lem:cuntz}
Let $\theta$ be an outer action of a finite group $G$ on a properly
infinite factor $\cZ$, and put $N=\cZ^G$. Choose a Cuntz multiplet
$(\psi_i)_{i=1}^{d_\pi}$ of charge $\pi$:
\[
 \theta_g(\psi_j)=\sum_i\psi_i\pi(g)_{ij},
 \qquad \psi_i^*\psi_j=\delta_{ij}1,
 \qquad\sum_i\psi_i\psi_i^*=1.
\]
Set $\rho_\pi(x)=\sum_i\psi_ix\psi_i^*$ on $\cZ$. Then
\[
 \Phi:B(V_\pi)\otimes\cZ\longrightarrow\cZ,
 \qquad
 \Phi\left(\sum_{ij}e_{ij}\otimes x_{ij}\right)
     =\sum_{ij}\psi_ix_{ij}\psi_j^*
\]
is a normal equivariant $*$-isomorphism for
$\Ad\pi\otimes\theta$ and $\theta$, and
$\Phi(1\otimes x)=\rho_\pi(x)$. It identifies
\[
 \big(1\otimes N\subset(B(V_\pi)\otimes\cZ)^G\big)
 \cong\big(\rho_\pi(N)\subset N\big).
\]
\end{lemma}
\begin{proof}
The Cuntz relations give
\[
 (\psi_ix\psi_j^*)(\psi_ky\psi_l^*)
   =\delta_{jk}\psi_ixy\psi_l^*,
 \qquad
 (\psi_ix\psi_j^*)^*=\psi_jx^*\psi_i^*.
\]
Thus $\Phi$ is a unital normal $*$-homomorphism. Its inverse is
$y\mapsto\sum_{ij}e_{ij}\otimes\psi_i^*y\psi_j$, since insertion
of $\sum_i\psi_i\psi_i^*=1$ recovers $y$, and the Cuntz
orthogonality recovers every coefficient $x_{ij}$. Equivariance is
checked on elementary tensors by
\[
 \begin{split}
 \theta_g(\psi_ix\psi_j^*)
 &=\sum_{k,l}\psi_k\pi(g)_{ki}\theta_g(x)
                         \overline{\pi(g)_{lj}}\psi_l^*\\
 &=\Phi\big(\pi(g)e_{ij}\pi(g)^*\otimes\theta_g(x)\big).
 \end{split}
\]
Hence $\Phi$ maps fixed points onto fixed points and maps
$1\otimes N$ onto $\rho_\pi(N)$.
\end{proof}

In the wedge application, use \cref{lem:cuntz} with
$\cZ=\widetilde{\cZ}_A=\cZ_A\bo B(\ell^2)$, $\theta=\theta^A\otimes\id$,
and $N=\widetilde N=\cZ_A^G\bo B(\ell^2)$. The stabilized action is outer
by \cref{lem:tensorouter}. The charged-multiplet statement in part (ii) of
\cref{prop:fixedpointfacts} assumes an outer group action of a finite group on a factor and includes
common stabilization when needed. Equivalently in this finite-group setting, the action is
faithful and the fixed-point inclusion is irreducible. It supplies
such multiplets for every $\pi$, and
$\rho_\pi|_N$ is irreducible with statistical dimension $d_\pi$;
the sectors compose according to $\Rep G$ \cite[pp.~48--49, discussion preceding Theorem~3.15]{ILP1998}; see also \cite{Longo1989}.
For finite $\cZ$, this is the common stabilization to
$\cZ\bo B(\ell^2)$ with action $\theta\otimes\id$.
The stabilization is essential. A Cuntz family of $d>1$ isometries
cannot exist in a finite factor, since tracing its range projections
would give $d=1$. Indices are unchanged by the common type I
amplification.

For representations $\pi,\lambda,\tau$, write
$N_{\pi\lambda}^{\tau}=\dim\Hom_G(V_\tau,V_\pi\otimes V_\lambda)$.
The composition of charged sectors has these same multiplicities.
Under the identification in \cref{lem:cuntz}, the inclusion morphism
is $\rho_\pi:N\to N$. Its conjugate-composite is
$\bar\rho_\pi\rho_\pi$, whose decomposition is
$\bigoplus_\tau N^\tau_{\bar\pi\pi}\rho_\tau$. This identifies
the standard sector associated with the specified charge action on
$\cZ$. It does not distinguish character-twisted implementations
from the bare isomorphism class of the diagonal inclusion.

\subsection{Singlet vectors and the entropy interpretation}

We now distinguish a singlet vector from a density operator invariant under
conjugation. In a global singlet, regional representation spaces must pair
with their conjugates. The next lemma isolates this pairing and its entropy
contribution while leaving the multiplicity degrees of freedom explicit.

\begin{lemma}[Neutral vectors across a bipartition]\label{lem:neutral-singlet-blocks}
Let $v=v^w\otimes v^{w^c}$ be a tensor product of genuine representations
of a finite group, with decompositions
\[
 \cH_w=\bigoplus_\pi\cH_\pi\otimes V_\pi,
 \qquad
 \cH_{w^c}=\bigoplus_\sigma\cH_{w^c,\sigma}\otimes V_\sigma.
\]
The invariant subspace is
\[
 (\cH_w\otimes\cH_{w^c})^G
 \cong\bigoplus_{\pi:\cH_\pi\ne0,\,
                        \cH_{w^c,\bar\pi}\ne0}
       \cH_\pi\otimes\cH_{w^c,\bar\pi}\otimes\C s_\pi,
\]
where $s_\pi$ is the normalized singlet in
$V_\pi\otimes V_{\bar\pi}$. On this subspace the restrictions of
$\cB_w^G$ and $\cB_{w^c}^G$ are mutual commutants; their common
centre is the algebra of the paired charge blocks. For a normalized
singlet vector with definite wedge charge $\pi$, its wedge entropy
is at least $\log d_\pi$.
\end{lemma}
\begin{proof}
Schur's lemma gives
$\dim(V_\pi\otimes V_\sigma)^G=\delta_{\sigma,\bar\pi}$.
This gives the direct sum. Its wedge neutral algebra acts as the
full algebra on $\cH_\pi$ and the identity on the other two factors
in each nonzero block. Its commutant is therefore the direct sum of
the full algebras on $\cH_{w^c,\bar\pi}$, which is the
restricted complementary neutral algebra. In a definite-charge
singlet vector the representation factors are in the fixed maximally
entangled vector $s_\pi$. Taking the complementary partial trace
therefore yields $D_\pi^{\mathrm{mult}}\otimes1_{V_\pi}/d_\pi$ on the wedge,
where $D_\pi^{\mathrm{mult}}$ is the reduced density on the wedge multiplicity space.
Its entropy is $S(D_\pi^{\mathrm{mult}})+\log d_\pi\ge\log d_\pi$.
\end{proof}

The same singlet representation factor is present for densities
supported on the global invariant-vector subspace. It is not forced
by invariance under conjugation alone. This distinction separates the
neutral-vector code, whose paired-block structure is the familiar
operator-algebra error-correction decomposition \cite{Harlow2017},
from the larger class of invariant density operators used in the
block entropy identity. The local invariant reference used for gap
labelling is a calibration condition; it imposes no singlet support
on restrictions of general excited states to the gap.

\subsection{The abstract basic construction}\label{app:background}

For a faithful normal expectation $E:M\to N$ between factors,
Kosaki's index is the scalar $\Ind(E)=E^{-1}(1)$, where
$E^{-1}:N'\to M'$ is the dual operator-valued weight
\cite{Kosaki1986,Connes1980,Haagerup1979}.

Let $\eta:G\to\Aut(B)$ be an outer group action on a factor and $N=B^G$.
Write $E_G:B\to N$ for the group-average expectation. In the crossed
product $B\rtimes_\eta G$, let $\lambda_g$ be its
canonical implementing unitaries \cite{TakesakiII}, so
$\lambda_g b\lambda_g^*=\eta_g(b)$. The projection
$e_G=|G|^{-1}\sum_g\lambda_g$ satisfies
$e_G b e_G=E_G(b)e_G$, and the standard finite-group basic-construction
identification realizes $N\subset B\subset B\rtimes_\eta G$
\cite{Jones1983,Kosaki1986,ILP1998,JonesSunder1997}.

\begin{proposition}[First tower relative commutant]\label{prop:towercommutant}
In this abstract tower,
\[
 N'\cap(B\rtimes_\eta G)=\spn\{\lambda_g:g\in G\}
 \cong\C[G]\cong\bigoplus_{\pi\in\Irr G}B(V_\pi).
\]
Its central character projections are
\[
 z_\pi=\frac{d_\pi}{|G|}\sum_g\overline{\chi_\pi(g)}\lambda_g.
\]
\end{proposition}
\begin{proof}
Every element has a unique finite Fourier expansion
$\sum_g b_g\lambda_g$. Since $\eta_g(n)=n$ for $n\in N$, commutation
with $N$ says $b_g\in N'\cap B=\C1$ for every $g$.
Conversely the $\lambda_g$ commute with $N$. Their linear independence
and multiplication law identify the group algebra. Finite-group
Fourier decomposition gives its matrix blocks and the displayed
central idempotents.
\end{proof}

The $z_\pi$ belong to a higher algebra in the tower. They are not the
$\iota_A(P_\pi)$ of \cref{prop:charge-algebra}, nor weak limits of finite
cut projections, whose limit in \cref{prop:plancherel} is scalar.
To realize this abstract tower on a particular boundary Hilbert space
using its given $U_g$, extra representation data are needed. For example,
an invariant cyclic and separating vector for $B$ identifies that
representation with the standard representation associated with its
faithful invariant state; the corresponding canonical implementers
realize the basic construction there. A code reference is not assumed
cyclic and separating for the full regional algebra, so this additional
realization is not used in our network conclusions.

\subsection{Localized sectors and the index--statistics relation}\label{app:dhr-sectors}

A superselection sector is, in the first instance, a representation of the observable algebra. To see why this is an appropriate notion of charge, consider an observer who can perform only gauge-invariant measurements. A charged state and the vacuum need not belong to the same irreducible representation of those observables. In particular, the charge cannot necessarily be created from the vacuum by an observable acting within the vacuum representation. Different superselection sectors instead describe inequivalent representations of the same observable algebra.

Doplicher, Haag and Roberts showed \cite{DHR1971} that, under an appropriate localization criterion, one can describe a charged representation using an endomorphism of the observable algebra in its vacuum representation. Let $\fA$ denote the quasilocal observable algebra of a local net $\cO\mapsto\fA(\cO)$, and let $\pi_0$ be the vacuum representation. The DHR selection criterion says, roughly, that a charged representation $\pi$ is indistinguishable from the vacuum on observables localized outside a bounded region $\cO$, in the sense that
\[
  \pi\big|_{\fA(\cO')}\simeq
  \pi_0\big|_{\fA(\cO')}.
\]
Here $\cO'$ denotes the spacelike complement, and the equivalence is an equivalence of representations on the indicated algebra. Under the usual duality assumptions, we may choose a representative of the sector in the form
\[
  \pi\simeq\pi_0\circ\rho,\qquad
  \rho(a)=a\quad(a\in\fA(\cO')),
\]
where $\rho$ is a localized, transportable endomorphism of the observable algebra in the vacuum representation. Transportability means that the same sector can be localized in another suitable bounded region, with an equivalent endomorphism. The endomorphism does not identify the charged representation with the vacuum representation; rather, it realizes the charged representation as a new action of the observables on the vacuum Hilbert space. This is why endomorphisms are a useful language for sectors even when the representations they describe are disjoint from the vacuum representation in the superselection sense.

The advantage is that endomorphisms can be composed. If $\rho$ and $\sigma$ describe two charges, their composite $\rho\sigma$ describes the charge content obtained by combining them. Intertwiners between these endomorphisms form the space
\[
  (\rho,\sigma)
  =\{t:\ t\rho(a)=\sigma(a)t\text{ for every }a\in\fA\}.
\]
Direct sums, subobjects and conjugate sectors then allow one to discuss reducible charges, charge conjugation and fusion entirely in terms of observable algebras. For irreducible finite-statistics sectors one may write
\[
  \rho\sigma\simeq\bigoplus_{\tau}N_{\rho\sigma}^{\tau}\,\tau.
\]
These multiplicities play the same structural role as the tensor-product multiplicities of ordinary group representations. Notice that we have arrived at a description of charge without asking for central projections in a fixed local factor.

Having described localized charges and their composition, we can ask why
a symmetry group reappears. The resemblance to representations of a group
is not accidental. In the ordinary four-dimensional DHR setting, locality gives a symmetric exchange structure for the localized sectors. With the appropriate finite-statistics, conjugate and completeness hypotheses, the Doplicher--Roberts reconstruction theorem identifies this symmetric tensor category with the finite-dimensional representation category of a compact group,
\[
  \Delta_{\mathrm{DHR}}\simeq\Rep_{\mathrm{fd}}(G).
\]
More precisely, the theorem recovers the compact gauge group, together with a suitable field-algebra extension on which $G$ acts and whose fixed points are the observables. The group is therefore reconstructed from the observable sector structure rather than assumed at the outset \cite{DR1989,DR1990}. This statement needs the symmetric tensor-category hypotheses. In low-dimensional theories, where exchange can be braided rather than symmetric, the sector category need not be the representation category of an ordinary group.

The link to inclusions comes from the image of a sector endomorphism. For a localized finite-statistics sector represented on a suitable local factor $N$, one can form the inclusion $\rho(N)\subset N$. Longo's index--statistics relation identifies its minimal index with the square of the statistical dimension,
\begin{equation}
  [N:\rho(N)]_0=d(\rho)^2.
  \label{eq:finite_dhr_dimension_index}
\end{equation}
Here the subscript $0$ denotes the minimal index. Thus the relative size of two factors records a property of the charge even when the centre of each factor is trivial \cite{Longo1989}.

\subsection{Sectors and Q-systems}

After common stabilization when needed, a finite-index inclusion
$\iota:N\to M$ of properly infinite factors has a conjugate morphism
$\bar\iota:M\to N$. Its dual canonical endomorphism is
$\vartheta=\bar\iota\iota$. The Q-system associated with the inclusion
also includes a unit in $\Hom(\id_N,\vartheta)$ and multiplication in
$\Hom(\vartheta^2,\vartheta)$, satisfying the unit, associativity,
Frobenius and normalization relations. These intertwiners encode the
extension's product; its sector decomposition alone does not
\cite{Longo1994,LongoRehren1995,Muger2003,BKLR2015}. In the outer fixed-point case the underlying object
contains the sectors $\rho_\pi$ with multiplicities $d_\pi$
\cite[pp.~48--49, discussion preceding Theorem~3.15]{ILP1998}. These are prior mathematical structures.

For the diagonal inclusion selected by a wedge charge, the underlying
dual canonical endomorphism is instead $\bar\rho_\pi\rho_\pi$ as in
\cref{thm:sector}; the full Q-system contains more information
than that sum or its index. The explicit Cuntz identification is given
in \cref{app:fixedpoints}. The tensor-network application uses these algebraic
sector structures without assuming a complete DHR observable net.

\bibliographystyle{amsplainappearance}
\bibliography{refs}
\end{document}